\documentclass[aps,prx,reprint,nofootinbib,superscriptaddress]{revtex4-2}
\usepackage{amsmath,amssymb,amsfonts,amsthm}
\usepackage{graphicx}
\usepackage{hyperref}
\usepackage{braket}
\newcommand{\ketbra}[2]{\ket{#1}\!\bra{#2}}
\usepackage{bm}
\usepackage{enumerate}
\usepackage[dvipsnames]{xcolor}
\usepackage[percent]{overpic}
\usepackage{tikz}

\usepackage{booktabs}
\usepackage{makecell}
\usepackage{circuitikz}
\usetikzlibrary{patterns}
\usetikzlibrary{through,hobby}
\usetikzlibrary{decorations.markings}
\usetikzlibrary{fadings,shadings}
\usetikzlibrary{plotmarks}
\usetikzlibrary{positioning}
\usetikzlibrary{decorations,arrows}
\usetikzlibrary{decorations.pathreplacing}
\usetikzlibrary{chains, scopes, positioning, backgrounds, shapes, fit, shadows, calc, arrows.meta}
\usetikzlibrary{decorations.pathmorphing,calc,arrows.meta}
\definecolor{qblue}{RGB}{70,120,215}
\definecolor{xshade}{RGB}{232,130,130}
\definecolor{zshade}{RGB}{110,185,125}
\definecolor{xlab}{RGB}{190,45,45}
\definecolor{zlab}{RGB}{25,110,60}
\tikzset{
  lat/.style={black,line width=0.9pt},
  qbit/.style={circle,fill=qblue,draw=black,line width=0.4pt,inner sep=0pt,minimum size=8pt},
  vtx/.style={circle,fill=black,inner sep=0pt,minimum size=3.4pt},
  xstab/.style={xshade,line width=10pt,line cap=round,line join=round,opacity=0.55},
  zstab/.style={zshade,line width=10pt,line cap=round,line join=round,opacity=0.55},
  guide/.style={gray!55,dashed,line width=0.6pt},
}

\definecolor{sheetT}{RGB}{198,212,236}
\definecolor{sheetB}{RGB}{222,210,232}
\definecolor{sheetE}{RGB}{176,192,222}
\definecolor{ebnd}{RGB}{200,60,60}
\definecolor{mbnd}{RGB}{30,120,70}
\definecolor{cpl}{RGB}{222,140,35}
\tikzset{
  edg/.style={black!55,line width=0.5pt},
  ebar/.style={ebnd,line width=3.4pt,line cap=round},
  mbar/.style={mbnd,line width=3.4pt,line cap=round},
}
\def\dx{0.62}
\def\dy{0.38}
\newcommand{\C}{\mathbb{C}}
\newcommand{\Rep}{\mathrm{Rep}}
\newcommand{\Tr}{\mathrm{Tr}}

\newcommand{\vx}{\overrightarrow{X}}
\newcommand{\lx}{\overleftarrow{X}}
\newcommand{\bx}{\overleftrightarrow{X}}

\newcommand{\bea}{\begin{eqnarray}}
\newcommand{\eea}{\end{eqnarray}}

\begin{document}

\title{Holographic Construction of Pure and Mixed Non-Invertible Cluster States}

\author{Jian-Hao Zhang} \email{zhangjianhao@westlake.edu.cn} \affiliation{Department of Physics, School of Science, Westlake University, Hangzhou 310030, China} \affiliation{Department of Physics, The Hong Kong University of Science and Technology, Clear Water Bay, Hong Kong, China}

\author{Zhen Bi} \email{zjb5184@psu.edu} \affiliation{Department of Physics, The Pennsylvania State University, University Park, Pennsylvania 16802, USA} \affiliation{Center for Theory of Emergent Quantum Matter$,$ Institute for Computational and Data Sciences$,$ The Pennsylvania State University$,$ University Park$,$ Pennsylvania$,$ 16802$,$ USA}

\author{Yizhi You} \email{y.you@northeastern.edu} \affiliation{Department of Physics, Northeastern University, Boston, Massachusetts 02115, USA}

\date{\today}
\begin{abstract}
We develop a holographic construction of $d$-dimensional pure and mixed-state symmetry-protected topological phases with non-invertible symmetries using $(d+1)$-dimensional quantum double models. For a finite, possibly non-Abelian group $G$, we start from the correspondence between the one-dimensional group-based cluster state and the two-dimensional quantum double $D(G)$ on a thin slab, where electric charges condense at one boundary and magnetic fluxes at the other. We obtain their mixed-state counterparts by retaining a boundary layer of the quantum double ground state and tracing out the bulk. The resulting boundary reduced density matrices (bRDMs) realize mixed-state SPT phases protected by a combination of strong and weak symmetries. For one-dimensional boundaries of two-dimensional quantum doubles, the boundary conditions and bulk logical sectors determine the strong or weak realization of the dual $G$ and $\Rep(G)$ symmetries. In some cases, the resulting mixed states exhibit strong-to-weak spontaneous symmetry breaking. The same construction extends to two-dimensional boundary states of three-dimensional quantum doubles, where the corresponding symmetries are $G^{(0)}$ and $\Rep(G)^{(1)}$, respectively. At the fixed point, we further relate the one-dimensional bRDMs and the two-dimensional bRDMs in each fixed winding sector to local decoherence channels acting on pure group-based cluster states.

\end{abstract}
\maketitle

\tableofcontents

\section{Introduction}

Symmetry plays a central role in the classification and characterization of quantum phases of matter.  Within the Landau paradigm, distinct phases are understood through spontaneous symmetry breaking, where an ordered phase is diagnosed by the local order parameter. The modern theory of quantum phases has substantially expanded this viewpoint. In particular, symmetry-protected topological (SPT) phases provide examples of short-range-entangled (SRE) quantum states that cannot be distinguished by local symmetry-breaking order parameters, but nevertheless become nontrivial in the presence of a protecting symmetry~\cite{GuWen2009, Pollmann2010, ChenGuWen2011, Pollmann2012, ChenGuLiuWen2013}.  Such phases are characterized instead by anomalous boundary theories, nonlocal string or membrane order parameters, and nontrivial symmetry-twisted responses. Recent developments have further generalized the notion of symmetry: besides ordinary invertible symmetries described by groups, quantum many-body systems can possess non-invertible symmetries, whose mathematical structure goes beyond the group multiplication~\cite{BhardwajTachikawa2018, Chang2019, ThorngrenWang2019, JiWen2019, AasenFendleyMong2020}.  Such symmetries naturally arise in diverse physical systems, including topological phases, conformal field theories, lattice models, and quantum error-correcting codes \cite{McDonough_2026, RadhakrishnanSharonTantivasadakarn2025, KibeMukhopadhyayPadmanabhan2024, HsinKobayashi2025, Fechisin2025, Jia2024HopfCluster, BarkeshliHsinKobayashi2024, KobayashiZhu2024CrossCap, EllisonSullivanDua2023, KesselringPastawskiEisertBrown2018, Bombin2010Twist, Bombin2011CodeDeformation, WebsterBartlettPoulin2020, MousaJamadagniDumitrescu2025, SajithSongRobertsMenonLi2026, Bauer2025, KobayashiZhuHsin2025, DavydovaBauerMagdalenaDeLaFuenteWebsterWilliamsonBrown2025,zang2026topological}. 

There is growing interest in extending the theory of quantum phases from pure states to mixed states. One question is how much of the protecting symmetry is needed for SPT order to survive decoherence. For mixed states, a symmetry can be realized in two distinct ways. For a unitary symmetry operator $U$, strong symmetry requires the support of the density matrix to lie entirely within a single symmetry eigenspace, so that $U\rho=e^{i\theta}\rho$. Weak symmetry requires only $U\rho U^\dagger=\rho$, or equivalently $[U,\rho]=0$, allowing the density matrix to have support in multiple symmetry sectors. This distinction is central to the study of mixed-state SPT phases~\cite{deGroot2022, MaWang2023, ZhangQiBi2026FSC, MaZhangBiChengWang2025, ZhangDingYangBi2023, LeeYouXu2025, SunZhangBiYou2025, LuoWangBi2025, SrinivasanZhangQiBi2025, QiSohalChenStephenPrem2025, ZhangAgrawalVijay2025, WangLi2025, ManjunathTurzilloWang2025, ChirameBurnellGopalakrishnanPrem2025, LuZhuLu2024, YueMaoLiangHuaGeChaoLiJiaTeyXuYou2025, NegariEllisonHsieh2024, StephenNandkishoreZhang2025, SchaferNamekiTiwariWarmanZhang2025,GuoZhangZhangYangBi2025, XueLeeBao2024, MaTurzillo2025,gopalakrishnan2026lieb}. In many settings, SPT order survives local decoherence that reduces part of the protecting symmetry to a weak symmetry~\cite{MaWang2023,MaZhangBiChengWang2025}. In some cases, decoherence can even give rise to intrinsically mixed-state SPT phases with no pure-state counterparts~\cite{MaZhangBiChengWang2025}. Recent studies have also identified a broad class of mixed-state topological orders with long-range entanglement, as diagnosed by topological entanglement negativity and related mixed-state order parameters~\cite{Castelnovo2013, LuHsiehGrover2020, FanBaoAltmanVishwanath2024, BaoFanVishwanathAltman2023, WangWuWang2025, ChenGrover2024, sala2026entanglement,YinLiu2023, SohalPrem2025, EllisonCheng2025, WangSongMengGrover2025, KunoOritoIchinose2025IMTO, LessaSangLuHsiehWang2025, AldossariBlinovLuo2025, SangZouHsieh2024, SangHsieh2025, Lu2024BoundaryDecoherence, ChenGrover2024Unconventional, LuVijay2023, KimLavasaniVijay2025, HuangColmenarezMullerDiehl2025, WangDaiWangWang2024, TangBao2025, ZouSangHsieh2023, SalaVerresen2025, SalaAliceaVerresen2025, ChiramePremGopalakrishnanBurnell2025, XuJian2025,lu2026nonequilibrium,ziereis2025strong,Zhang2026Decohering}.

Local decoherence can also induce strong-to-weak spontaneous symmetry breaking (SWSSB)~\cite{LeeJianXu2023, Sala2024, Lessa2025SWSSB, HuangQiZhangLucas2025, GuWangWang2025, KunoOritoIchinose2024, LiuChenZhangZhouZhang2025, Weinstein2025, FengChengIppoliti2025, WangKielyTellObermeyerBarendregtBojovicPreissSarmaFranzFisherXuBloch2026, HauserSuHaLloydKielyVasseurGopalakrishnanXuFisher2026,kim2025noninvertible}. In this case, the density matrix retains the strong symmetry constraint, while spontaneous symmetry breaking is manifested in the long-distance behavior of nonlinear correlation functions. For a zero-form symmetry, a characteristic signature of SWSSB is that the ordinary two-point function of charged local operators decays to zero at large separations, while the corresponding fidelity correlator remains nonzero~\cite{LeeJianXu2023, Sala2024, Lessa2025SWSSB}.

Mixed-state phases can be studied from several complementary perspectives. One powerful approach is holographic purification, which relates mixed-state order to the symmetry, entanglement, and topology of pure states in one higher dimension~\cite{SunZhangBiYou2025,lu2025holographic}. In this construction, the mixed state is obtained by tracing out the bulk while retaining a boundary layer. Keeping the bulk as an explicit environment gives a geometric interpretation of strong and weak symmetries through their action on the retained and discarded degrees of freedom. It also allows nonlinear mixed-state diagnostics to be related to correlations and entanglement in the pure-state parent, making tools developed for pure-state phases available for studying mixed-state order. This approach has connected mixed-state SPT phases to subsystem SPT states~\cite{SunZhangBiYou2025}, and boundary SWSSB to anyon condensation in a topologically ordered bulk~\cite{lu2025holographic}. Complementary SymTFT approaches describe mixed-state phases through boundary conditions and allowed anyon-condensation patterns in doubled topological theories~\cite{QiSohalChenStephenPrem2025,SchaferNamekiTiwariWarmanZhang2025,LuoWangBi2025}.

In this work, we construct mixed group-based cluster states from quantum doubles of arbitrary finite groups $G$, including non-Abelian groups. Our starting point is the pure cluster state realized on a thin slab with complementary electric- and magnetic-condensing boundaries~\cite{Brell2015,Fechisin2025,McDonough_2026}. By retaining a boundary layer of a finite-thickness slab and tracing out the bulk, we obtain one-dimensional mixed cluster states with $G$ and $\Rep(G)$ symmetries. For non-Abelian $G$, the $\Rep(G)$ symmetry is non-invertible. The boundary conditions and bulk logical state determine the strong or weak realization of these symmetries, and some of the resulting states exhibit strong-to-weak spontaneous symmetry breaking (SWSSB). Their decorated-defect structure reflects the electric--magnetic response of the bulk, giving a holographic interpretation of the mixed-state SPT order.

We further extend the construction to two-dimensional mixed cluster states obtained from three-dimensional quantum doubles. In this setting, the boundary symmetries become a $G^{(0)}$ zero-form symmetry and a $\Rep(G)^{(1)}$ one-form symmetry. Different boundary conditions and bulk logical states give rise to different strong and weak realizations of these symmetries, with the SPT structure characterized by string and membrane order. Some of the resulting states also exhibit SWSSB of the zero-form or one-form symmetry. At the fixed point, we also provide a complementary description of these two-dimensional boundary states in each fixed winding sector through local decoherence channels acting on pure group-based cluster states.

The boundary reductions also motivate a definition of weak $\Rep(G)$ symmetry based on commutation with the Wilson-loop operators, $[S_\Gamma,\rho]=0$. This condition accommodates classical mixtures of Wilson-loop sectors and, for non-invertible operators, differs from the double-sided condition used in Ref.~\cite{SchaferNamekiTiwariWarmanZhang2025}. We discuss this distinction in Sec.~\ref{sec:nonabelian-mixed}.

The paper is organized as follows. In Sec.~\ref{sec:slab}, we introduce the thin-slab realization of the pure cluster state in the toric code, derive the stabilizer rule for the bulk partial trace, and apply it to different boundary conditions and logical sectors. In Sec.~\ref{sec:nonabelian-mixed}, we extend the construction to quantum doubles of arbitrary finite groups $G$. We identify the strong and weak realizations of the $G$ and $\Rep(G)$ symmetries and characterize the resulting one-dimensional mixed cluster states through string order and SWSSB diagnostics. In Sec.~\ref{sec:nonabelian-higher-dimensional}, we construct two-dimensional boundary states with $G^{(0)}$ and $\Rep(G)^{(1)}$ symmetries, examine their string and membrane order, and relate their symmetry properties to the boundary conditions and bulk winding sectors. Section~\ref{sec:discussion} concludes the paper. The appendices develop the SymTFT interpretation and provide supporting derivations of the boundary reductions, strange correlators, and fidelity diagnostics.

\section{Boundary reduction of quantum-double slabs: the \texorpdfstring{$\mathbb Z_2$}{Z2} case}
\label{sec:slab}

We begin with the $Z_2$ quantum double, i.e. the toric code model, whose boundary reduced density matrices can be obtained exactly using the stabilizer formalism. We first review the toric code in the single slab limit with complementary rough and smooth boundaries as a realization of the pure $\mathbb Z_2\times\mathbb Z_2$ cluster state~\cite{Fechisin2025,McDonough_2026}. We then derive the partial-trace rule for a finite-width slab and apply it to different boundary conditions and logical states, identifying the surviving symmetries and mixed-state order. This Abelian example establishes the notation and boundary-reduction dictionary used in Sec.~\ref{sec:nonabelian-mixed}.

\subsection{Toric-code slab and the \texorpdfstring{$\mathbb Z_2\times\mathbb Z_2$}{Z2 x Z2} cluster state}
\label{sec:slab_toric}

Consider the toric code on a slab with complementary gapped boundaries: a rough boundary that condenses the electric charge $e$ and a smooth boundary that condenses the magnetic flux $m$. In the 2D bulk, closed electric and magnetic loops generate two $\mathbb Z_2^{(1)}$ symmetries. In a thin slab geometry, symmetry lines running along the extended direction of the slab become global $\mathbb Z_2^{(0)}$ symmetries of the effective 1D system. Each symmetry line can be absorbed by the boundary that condenses its endpoint anyon and therefore leaves the slab ground state invariant. Their mutual braiding encodes the fact that a domain wall of either symmetry carries charge under the other, which is the decorated-domain-wall response of the $\mathbb Z_2\times\mathbb Z_2$ cluster phase. We illustrate these statements explicitly by scrutinizing the lattice models.

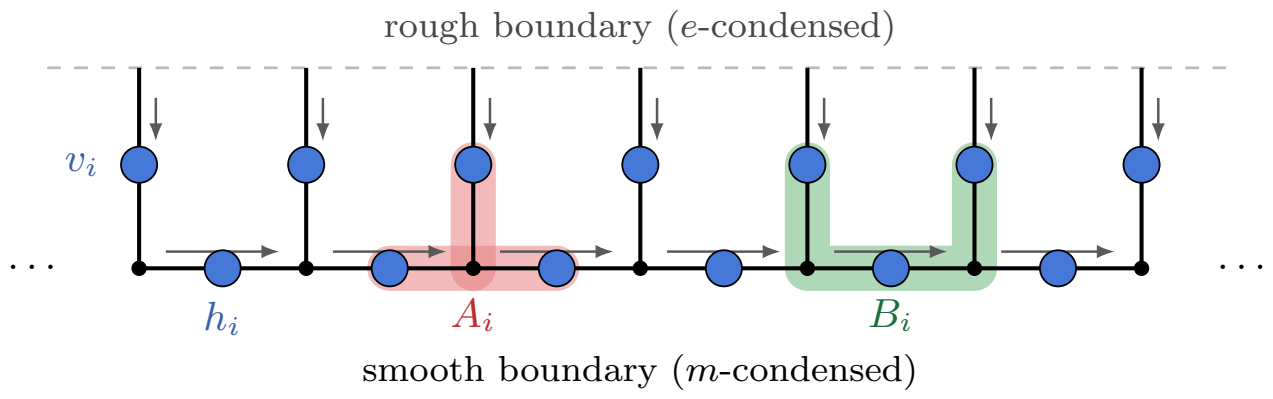
\begin{figure}
\centering
\resizebox{\columnwidth}{!}{%
\begin{tikzpicture}[scale=1.3]
  \def\yv{0.62}
  \def\ytop{1.2}
  \draw[guide] (-0.55,\ytop) -- (6.55,\ytop);
  \node[gray!55!black] at (3,\ytop+0.24) {\footnotesize rough boundary ($e$-condensed)};
  \draw[xstab] (1.5,0) -- (2.5,0);
  \draw[xstab] (2,0) -- (2,\yv);
  \draw[zstab] (4,\yv) -- (4,0) -- (5,0) -- (5,\yv);
  \draw[lat] (0,0) -- (6,0);
  \foreach \x in {0,1,2,3,4,5,6}{ \draw[lat] (\x,0) -- (\x,\ytop); }
  \foreach \x in {0,1,2,3,4,5}{ \draw[-{Latex[length=1.4mm]},black!65,line width=0.55pt] (\x+0.16,0.10) -- (\x+0.84,0.10); }
  \foreach \x in {0,1,2,3,4,5,6}{ \draw[-{Latex[length=1.4mm]},black!65,line width=0.55pt] (\x+0.10,1.02) -- (\x+0.10,0.76); }
  \foreach \x in {0.5,1.5,2.5,3.5,4.5,5.5}{ \node[qbit] at (\x,0) {}; }
  \foreach \x in {0,1,2,3,4,5,6}{ \node[qbit] at (\x,\yv) {}; \node[vtx] at (\x,0) {}; }
  \node[xlab] at (2,\yv-0.9) {$A_i$};
  \node[zlab] at (4.5,\yv-0.9) {$B_i$};
  \node[qblue!80!black] at (-0.34,\yv) {$v_i$};
  \node[qblue!80!black] at (0.5,-0.30) {$h_i$};
  \node at (-0.62,0) {$\cdots$};
  \node at (6.62,0) {$\cdots$};
  \node[align=center] at (3,-0.62) {\footnotesize smooth boundary ($m$-condensed)};
\end{tikzpicture}
}
\caption{The toric-code defined on a unit slab with complementary boundaries. The
top boundary is rough ($e$-condensing), and the bottom boundary is
smooth ($m$-condensing). Arrows point to the right on longitudinal
edges and downward on transverse edges (this will be important for non-abelian generalizations). The extended direction is
periodic.}
\label{fig:slab_cluster}
\end{figure}

Consider the toric code defined on a thin slab with unit width as Fig.~\ref{fig:slab_cluster}. The system consists of a layer of transverse edges and a layer of longitudinal edges. We call the transverse qubit in unit cell $i$ the vertical qubit $v_i$, and the longitudinal boundary qubit between cells $i$ and $i+1$ the horizontal qubit $h_i$. The 
toric-code stabilizers defined on this slab are
\begin{equation}
    A_i = X_{v_i} X_{h_{i-1}} X_{h_i} , \qquad
    B_i = Z_{h_i} Z_{v_i} Z_{v_{i+1}} ,
\label{eq:Z2checks}
\end{equation}
so that the system is governed by the Hamiltonian
\begin{equation}
    H = -\sum_i X_{v_i} X_{h_{i-1}} X_{h_i}
        -\sum_i Z_{h_i} Z_{v_i} Z_{v_{i+1}} .
\label{eq:Z2clusterH}
\end{equation}
This is exactly the fixed-point cluster Hamiltonian on this 1D lattice. For a periodic chain with $L$ unit cells, the $2L$ independent commuting checks act on $2L$ qubits and select a unique ground state.

We can identify two symmetry generators:
\begin{equation}
    S_e = \prod_i Z_{h_i} , \qquad S_m = \prod_i X_{v_i} ,
    \label{eq:Z2ab}
\end{equation}
acting on the horizontal and vertical qubits, respectively. The subscripts
record their bulk origin: truncating $S_e$ creates electric charges at
its endpoints, whereas truncating $S_m$ creates magnetic fluxes. On a periodic chain, the symmetry generators are products of local checks, namely $S_m = \prod_i A_i$ and $S_e = \prod_i B_i$.

The cluster state in Eq.~\ref{eq:Z2clusterH} renders a decorated-domain-wall pattern. Let $\ket{\psi}$ denote the slab ground state, and restrict $S_e$ to the interval from unit cell $i$ through unit cell $j$ by defining $U_e^{i,j}=\prod_{a=i}^{j}Z_{h_a}$. On $\ket{\psi}$, this truncated symmetry is equivalent to a pair of endpoint operators,
\begin{equation}
    U_e^{i,j}\ket{\psi} = Z_{v_i} Z_{v_{j+1}} \ket{\psi} .
    \label{eq:trunc_Se}
\end{equation}
Exchanging the roles of vertices and plaquettes and defining $U_m^{i,j}=\prod_{a=i}^{j}X_{v_a}$, we obtain the dual relation $U_m^{i,j}\ket{\psi}=X_{h_{i-1}}X_{h_j}\ket{\psi}$.
Since the endpoint operator $Z_{v_i}$ of $U_e^{i,j}$ is charged under $S_m$, an $S_e$ domain wall binds an $S_m$ charge. Similarly, the dual truncated symmetry $U_m^{i,j}$ shows that an $S_m$ domain wall binds an $S_e$ charge. The bare string has vanishing expectation value, $\langle U_e^{i,j}\rangle=0$, because the endpoint excitations it creates violate the vertex checks. Dressing the string with the corresponding endpoint operators yields the standard string order parameter \cite{Brell2015,Fechisin2025}
\begin{equation}
    \hat S_Z^{(i,j)} = Z_{v_i} \prod_{a=i}^{j} Z_{h_a} \, Z_{v_{j+1}}
\label{eq:Z2stringorder}
\end{equation}
which satisfies
$\langle\hat S_Z^{(i,j)}\rangle=1$ at arbitrary separation. The nonzero long-distance expectation value of the string order parameter is an equivalent signature of the decorated-domain-wall structure and topological response of the SPT phase.

Remarkably, this endpoint decoration originates from mutual $e$-$m$ braiding of the bulk anyons. The electric endpoint operator $Z_{v_i}$ anticommutes with the magnetic symmetry line $S_m$ because the corresponding strings cross once, reproducing the mutual braiding phase $M_{e,m}=-1$. The bulk braiding phase thus becomes the charge carried by the endpoint of a truncated symmetry operator, which is the characteristic topological response of the 1D cluster state.

Our analysis of the toric code on a thin slab establishes a correspondence between the $\mathbb Z_2\times\mathbb Z_2$ SPT state and the $\mathbb Z_2$ quantum double. In the thin-slab limit, the 1-form symmetries of the quantum double reduce to the global $\mathbb Z_2\times\mathbb Z_2$ symmetries of the cluster state. To extend this perspective to mixed-state phases characterized by a density matrix, we now consider a quantum double defined on a slab of finite width. We retain only the one-row strip adjacent to one physical boundary as the mixed-state system of interest and trace out the remaining qubits in the bulk, namely the mixed state is the boundary reduced density matrix of a quantum double. The fate of this state under the partial trace is the central question of the remainder of this section.

We note that this construction also admits a folded SymTFT description, in which a diagonal condensate connects the two symmetry sectors. This description generalizes to an arbitrary quantum double $D(G)$. We summarize the SymTFT understanding of the cluster state in Appendix~\ref{sec:slab_symtft}.

\subsection{Boundary reduction of a finite-width slab}
\label{sec:general-boundary-reduction}

\begin{figure*}[t]
\centering
\resizebox{\textwidth}{!}{%
\begin{tikzpicture}[x=1cm,y=1cm,font=\small]
\newcommand{\roughsmoothslab}{
  \fill[orange!18,rounded corners=2pt] (0.05,5.38) rectangle (5.75,6.62);
  \fill[gray!12,rounded corners=2pt] (0.05,2.98) rectangle (5.75,5.32);
  \node[gray!65!black,font=\bfseries] at (2.90,6.80) {rough boundary};
  \node[gray!65!black,font=\bfseries] at (2.90,2.78) {smooth boundary};
  \draw[lat] (0.90,5.60)--(4.90,5.60);
  \draw[lat] (0.90,4.80)--(4.90,4.80);
  \draw[lat] (0.90,4.00)--(4.90,4.00);
  \draw[lat] (0.90,3.20)--(4.90,3.20);
  \foreach \x in {0.90,1.70,2.50,3.30,4.10,4.90}{
    \draw[lat] (\x,6.40)--(\x,3.20);
    \node[qbit] at (\x,6.00) {};
    \node[qbit,fill=gray!35] at (\x,5.20) {};
    \node[qbit,fill=gray!35] at (\x,4.40) {};
    \node[qbit,fill=gray!35] at (\x,3.60) {};
  }
  \foreach \x in {1.30,2.10,2.90,3.70,4.50}{
    \node[qbit] at (\x,5.60) {};
    \node[qbit,fill=gray!35] at (\x,4.80) {};
    \node[qbit,fill=gray!35] at (\x,4.00) {};
    \node[qbit,fill=gray!35] at (\x,3.20) {};
  }
  \foreach \y in {5.60,4.80,4.00,3.20}{
    \draw[lat] (0.10,\y)--(0.90,\y);
    \draw[lat] (4.90,\y)--(5.70,\y);
  }
  \node[qbit] at (0.50,5.60) {};
  \node[qbit] at (5.30,5.60) {};
  \foreach \y in {4.80,4.00,3.20}{\node[qbit,fill=gray!35] at (0.50,\y) {};\node[qbit,fill=gray!35] at (5.30,\y) {};}
  \node at (-0.03,5.60) {$\cdots$};
  \node at (5.83,5.60) {$\cdots$};
  \draw[guide,line width=0.9pt] (0.00,5.35)--(5.80,5.35);
  \node[orange!75!black,font=\bfseries,fill=white,inner sep=1pt] at (5.68,5.55) {$R$};
  \node[gray!65!black,font=\bfseries,fill=white,inner sep=1pt] at (5.68,5.12) {$T$};
  \draw[xstab] (1.30,5.60)--(2.10,5.60);
  \draw[xstab] (1.70,6.00)--(1.70,5.20);
  \node[xlab,fill=white,inner sep=1pt] at (1.70,5.60) {$A_i$};
  \draw[zstab] (3.30,6.00)--(3.30,5.60)--(4.10,5.60)--(4.10,6.00);
  \node[zlab,fill=white,inner sep=1pt] at (3.70,5.92) {$B_i$};
}
\newcommand{\roughroughslab}{
  \fill[orange!18,rounded corners=2pt] (0.05,5.38) rectangle (5.75,6.62);
  \fill[gray!12,rounded corners=2pt] (0.05,2.98) rectangle (5.75,5.32);
  \node[gray!65!black,font=\bfseries] at (2.90,6.80) {rough boundary};
  \node[gray!65!black,font=\bfseries] at (2.90,2.78) {rough boundary};
  \foreach \y in {5.60,4.80,4.00}{\draw[lat] (0.10,\y)--(5.70,\y);}
  \foreach \x in {0.90,1.70,2.50,3.30,4.10,4.90}{
    \draw[lat] (\x,6.40)--(\x,3.20);
    \node[qbit] at (\x,6.00) {};
    \node[qbit,fill=gray!35] at (\x,5.20) {};
    \node[qbit,fill=gray!35] at (\x,4.40) {};
    \node[qbit,fill=gray!35] at (\x,3.60) {};
  }
  \foreach \x in {1.30,2.10,2.90,3.70,4.50}{
    \node[qbit] at (\x,5.60) {};
    \node[qbit,fill=gray!35] at (\x,4.80) {};
    \node[qbit,fill=gray!35] at (\x,4.00) {};
  }
  \node[qbit] at (0.50,5.60) {};
  \node[qbit] at (5.30,5.60) {};
  \foreach \y in {4.80,4.00}{\node[qbit,fill=gray!35] at (0.50,\y) {};\node[qbit,fill=gray!35] at (5.30,\y) {};}
  \node at (-0.03,5.60) {$\cdots$};
  \node at (5.83,5.60) {$\cdots$};
  \draw[guide,line width=0.9pt] (0.00,5.35)--(5.80,5.35);
  \node[orange!75!black,font=\bfseries,fill=white,inner sep=1pt] at (5.68,5.55) {$R$};
  \node[gray!65!black,font=\bfseries,fill=white,inner sep=1pt] at (5.68,5.12) {$T$};
  \draw[xstab] (1.30,5.60)--(2.10,5.60);
  \draw[xstab] (1.70,6.00)--(1.70,5.20);
  \node[xlab,fill=white,inner sep=1pt] at (1.70,5.60) {$A_i$};
  \draw[zstab] (3.30,6.00)--(3.30,5.60)--(4.10,5.60)--(4.10,6.00);
  \node[zlab,fill=white,inner sep=1pt] at (3.70,5.92) {$B_i$};
}
\newcommand{\smoothsmoothslab}{
  \fill[orange!18,rounded corners=2pt] (0.05,5.78) rectangle (5.75,6.62);
  \fill[gray!12,rounded corners=2pt] (0.05,2.98) rectangle (5.75,5.72);
  \node[gray!65!black,font=\bfseries] at (2.90,6.80) {smooth boundary};
  \node[gray!65!black,font=\bfseries] at (2.90,2.78) {smooth boundary};
  \foreach \y in {6.40,5.60,4.80,4.00,3.20}{\draw[lat] (0.10,\y)--(5.70,\y);}
  \foreach \x in {0.90,1.70,2.50,3.30,4.10,4.90}{
    \draw[lat] (\x,6.40)--(\x,3.20);
    \node[qbit] at (\x,6.00) {};
    \node[qbit,fill=gray!35] at (\x,5.20) {};
    \node[qbit,fill=gray!35] at (\x,4.40) {};
    \node[qbit,fill=gray!35] at (\x,3.60) {};
  }
  \foreach \x in {1.30,2.10,2.90,3.70,4.50}{
    \node[qbit] at (\x,6.40) {};
    \node[qbit,fill=gray!35] at (\x,5.60) {};
    \node[qbit,fill=gray!35] at (\x,4.80) {};
    \node[qbit,fill=gray!35] at (\x,4.00) {};
    \node[qbit,fill=gray!35] at (\x,3.20) {};
  }
  \node[qbit] at (0.50,6.40) {};
  \node[qbit] at (5.30,6.40) {};
  \foreach \y in {5.60,4.80,4.00,3.20}{\node[qbit,fill=gray!35] at (0.50,\y) {};\node[qbit,fill=gray!35] at (5.30,\y) {};}
  \node at (-0.03,6.40) {$\cdots$};
  \node at (5.83,6.40) {$\cdots$};
  \draw[guide,line width=0.9pt] (0.00,5.75)--(5.80,5.75);
  \node[orange!75!black,font=\bfseries,fill=white,inner sep=1pt] at (5.68,5.95) {$R$};
  \node[gray!65!black,font=\bfseries,fill=white,inner sep=1pt] at (5.68,5.52) {$T$};
  \draw[xstab] (1.30,6.40)--(2.10,6.40);
  \draw[xstab] (1.70,6.40)--(1.70,6.00);
  \node[xlab,fill=white,inner sep=1pt] at (1.70,6.22) {$A_i$};
  \draw[zstab] (3.30,6.40)--(4.10,6.40)--(4.10,5.60)--(3.30,5.60)--cycle;
  \node[zlab,fill=white,inner sep=1pt] at (3.70,6.00) {$B_i$};
}
\newcommand{\tracearrow}{
  \draw[-{Latex[length=3mm]},line width=0.9pt] (3.00,2.55)--(3.00,2.30);
  \node[anchor=west] at (3.12,2.42) {$\Tr_T$};
}
\newcommand{\squareresultchain}{
  \draw[lat] (0.90,1.08)--(4.90,1.08);
  \draw[lat] (0.10,1.08)--(0.90,1.08);
  \draw[lat] (4.90,1.08)--(5.70,1.08);
  \foreach \x in {0.90,1.70,2.50,3.30,4.10,4.90}{\draw[lat] (\x,1.08)--(\x,2.05);\node[qbit] at (\x,1.68) {};}
  \foreach \x in {1.30,2.10,2.90,3.70,4.50}{\node[qbit] at (\x,1.08) {};}
  \node[qbit] at (0.50,1.08) {};
  \node[qbit] at (5.30,1.08) {};
  \node at (-0.03,1.08) {$\cdots$};
  \node at (5.83,1.08) {$\cdots$};
}
\begin{scope}[shift={(0,0)}]
\node[anchor=west,font=\bfseries\large] at (0,7.35) {(a) Rough--smooth};
\roughsmoothslab
\tracearrow
\squareresultchain
\draw[zstab] (2.50,1.68)--(2.50,1.08)--(3.30,1.08)--(3.30,1.68);
\node[zlab,fill=white,inner sep=1pt] at (3.58,1.36) {$B_i$};
\node[align=center] at (3.00,0.45) {$\rho_{\mathrm{I}}:\ \langle B_i,S_m\rangle$};
\end{scope}

\begin{scope}[shift={(6.55,0)}]
\node[anchor=west,font=\bfseries\large] at (0,7.35) {(b) Rough--rough};
\roughroughslab
\draw[zshade,line width=7pt,line cap=round,opacity=0.45] (2.50,6.40)--(2.50,3.20);
\node[zlab,fill=white,inner sep=1pt] at (2.78,3.62) {$W^z$};
\draw[xshade,line width=7pt,line cap=round,opacity=0.45] (0.10,4.40)--(5.70,4.40);
\node[xlab,fill=white,inner sep=1pt] at (5.25,4.58) {$W^x$};
\tracearrow
\squareresultchain
\draw[zstab] (2.50,1.68)--(2.50,1.08)--(3.30,1.08)--(3.30,1.68);
\node[zlab,fill=white,inner sep=1pt] at (3.58,1.36) {$B_i$};
\node[align=center] at (3.00,0.25) {$W^x=+1:\ \rho_{\mathrm{I}},\ \langle B_i,S_m\rangle$\\ $W^z=+1:\ \rho_{\mathrm{II}},\ \langle B_i\rangle$};
\end{scope}

\begin{scope}[shift={(13.10,0)}]
\node[anchor=west,font=\bfseries\large] at (0,7.35) {(c) Smooth--smooth};
\smoothsmoothslab
\draw[xshade,line width=7pt,line cap=round,opacity=0.45] (2.90,6.40)--(2.90,3.20);
\node[xlab,fill=white,inner sep=1pt] at (3.18,3.62) {$W^x$};
\draw[zshade,line width=7pt,line cap=round,opacity=0.45] (0.10,4.80)--(5.70,4.80);
\node[zlab,fill=white,inner sep=1pt] at (5.25,4.98) {$W^z$};
\tracearrow
\squareresultchain
\draw[xstab] (2.10,1.08)--(2.90,1.08);
\draw[xstab] (2.50,1.08)--(2.50,1.68);
\node[xlab,fill=white,inner sep=1pt] at (3.58,1.36) {$A_i$};
\node[align=center] at (3.00,0.25) {$W^z=+1:\ \widetilde\rho_{\mathrm{I}},\ \langle A_i,S_e\rangle$\\ $W^x=+1:\ \widetilde\rho_{\mathrm{II}},\ \langle A_i\rangle$};
\end{scope}
\end{tikzpicture}
}
\caption{Finite-width toric-code boundary reductions. In every panel, the orange region $R$ contains the retained vertical--horizontal strip, while the gray region $T$, including the distant physical boundary, is traced out. (a) For rough--smooth boundaries, the boundary plaquette checks $B_i$ survive, whereas the individual star checks $A_i$ cross the cut and no longer impose local constraints. The unique parent ground state also enforces the boundary-supported global stabilizer $S_m$, giving $\rho_{\mathrm I}$. (b) Rough--rough boundaries give the same surviving local checks, but the global constraint depends on the logical state: $W^x=+1$ additionally enforces $S_m$ and gives $\rho_{\mathrm I}$, while $W^z=+1$ gives $\rho_{\mathrm{II}}$ without this constraint. (c) Smooth--smooth boundaries give the dual reduction, with surviving $A_i$ checks. The sector $W^z=+1$ additionally enforces $S_e$ and gives $\widetilde\rho_{\mathrm I}$, while $W^x=+1$ gives $\widetilde\rho_{\mathrm{II}}$. Red and green bands mark $W^x$ and $W^z$, respectively; horizontal bands represent loops around the periodic direction.}
\label{fig:z2}
\end{figure*}
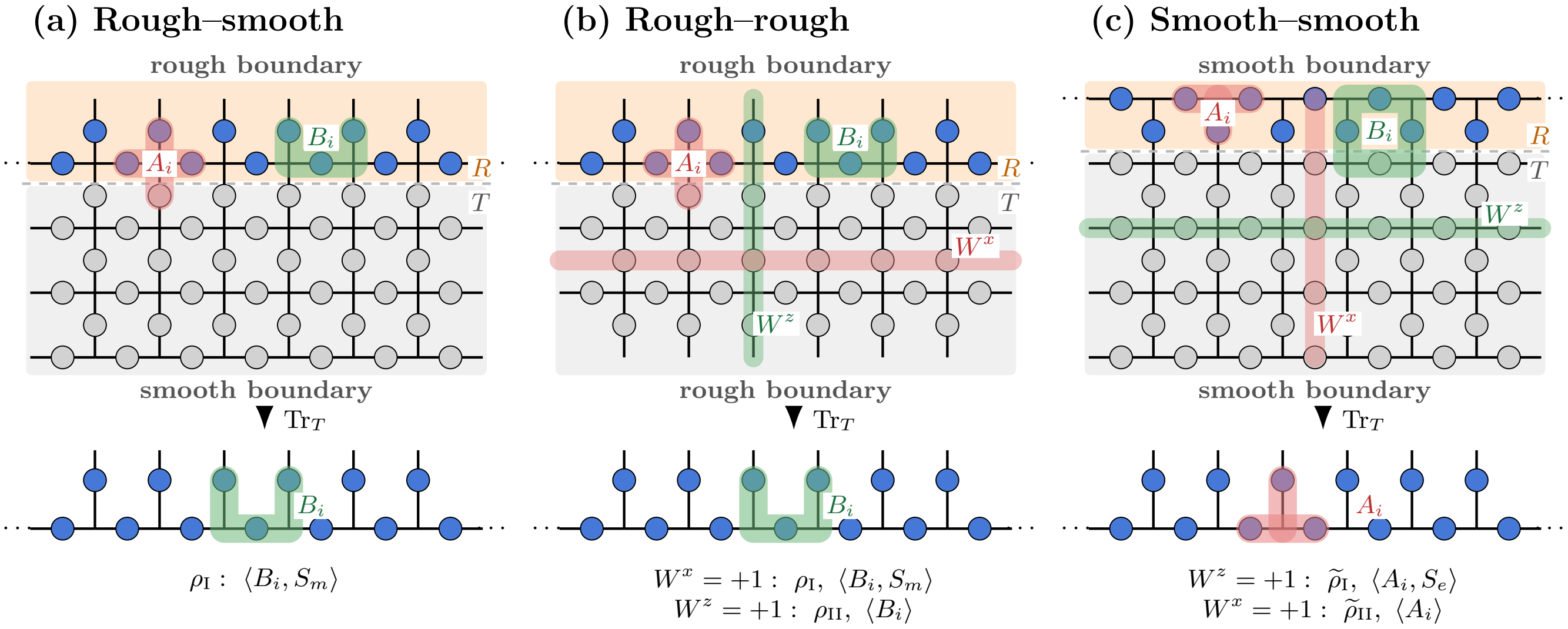

We derive the bRDM by tracing finite-width toric-code slabs. Consider a slab with a fixed finite width and periodic along its extended direction. In each unit cell, the retained strip $R$ contains exactly one layer of vertical qubits and one layer of horizontal qubits. All other qubits belong to the traced region $T$, including those on the lower physical boundary. The geometry of the retained and traced-out part is shown in Fig.~\ref{fig:z2}. We will determine the physical properties of the bRDM for the $\mathbb Z_2$ quantum double in this section and discuss the more general nonabelian case in the next section.

For boundary conditions $b_{\mathrm{t}}$ and $b_{\mathrm{b}}$ at the top and bottom of the slab, the compatible vertex and plaquette terms define the ground-space projector
\begin{equation}
P^{b_{\mathrm{t}}b_{\mathrm{b}}}=\prod_{a}\frac{\mathbb I+A_a}{2}\prod_{p}\frac{\mathbb I+B_p}{2},
\label{eq:slab-ground-projector}
\end{equation}
where the products run over the checks allowed by the two physical boundaries. Complementary rough and smooth boundaries give a unique ground state, whereas identical boundaries leave one topological qubit. For two rough boundaries, its conjugate logical operators are the $Z$ string $W^z$ and the $X$ loop $W^x$ shown in Fig.~\ref{fig:z2}(b), with $W^xW^z=-W^zW^x$. Choosing $W=W^z$ or $W^x$ and fixing its eigenvalue $\lambda=\pm1$ specifies the pure slab state
\begin{equation}
\rho_{\mathrm{slab}}=\frac{P^{b_{\mathrm{t}}b_{\mathrm{b}}}(\mathbb I+\lambda W)/2}{\Tr\!\left[P^{b_{\mathrm{t}}b_{\mathrm{b}}}(\mathbb I+\lambda W)/2\right]}.
\label{eq:general-boundary-rdm}
\end{equation}

Now we consider tracing out the bulk. Let $\mathcal S$ be the stabilizer group of the chosen slab state and write each $S\in\mathcal S$ as a decomposition $S|_R\otimes S|_T$. Because every nonidentity Pauli operator is traceless, tracing out $T$ gives the exact bRDM
\begin{equation}
\rho:=\Tr_T\rho_{\mathrm{slab}}=\frac{1}{2^{|R|}}\sum_{\substack{S\in\mathcal S\\ S|_T=\mathbb I_T}}S|_R.
\label{eq:projector-trace}
\end{equation}
Only stabilizer-group elements that act trivially on $T$ contribute to the reduced density matrix. An individual Pauli check with nontrivial support in $T$ therefore has zero partial trace, but products of such checks can survive if their actions on $T$ cancel. The surviving products may impose additional global constraints on $R$, determined by the boundary conditions and the chosen logical sector. It is thus the full stabilizer group, rather than only its local generators, that determines the bRDM.

\subsection{Boundary conditions and mixed state dictionary}
\label{sec:z2-boundary-cases}

In Fig.~\ref{fig:z2}, we display three different geometries: rough--smooth, rough--rough, and smooth--smooth. We analyze each case by a unified fashion: first the local checks selected by the retained boundary, then any global constraint supplied by the distant boundary or logical sector, and finally the symmetry and phase of the resulting bRDM. 

\subsubsection{Rough--smooth boundary condition}
\label{sec:z2-rough-smooth-trace}

As illustrated in Fig.~\ref{fig:z2}(a), we take the upper boundary to be rough and the lower boundary to be smooth. This complementary boundary condition gives the finite-width slab a unique ground state. In the unit-width thin slab limit, this ground state is exactly the cluster state described in Sec.~\ref{sec:slab_toric}. Its electric and magnetic lines reduce to the operators $S_e$ and $S_m$ in Eq.~\eqref{eq:Z2ab}.

For the geometry in Fig.~\ref{fig:z2}(a), every $B_i$ on the top boundary survives because it is supported entirely within $R$, whereas no individual $A_i$ survives because it acts nontrivially across the entanglement cut. Since the $B_i$ operators survive the partial trace, $S_e$ naturally remains a strong symmetry of the reduced state. Although the individual star checks adjacent to the entanglement cut do not survive the partial trace, their product with the remaining star checks imposes a global constraint on the retained strip. Let $\Omega$ denote all vertices carrying star checks in the rough--smooth slab, including the truncated stars at the distant smooth boundary. Multiplying these checks cancels the $X$ operators on every interior edge and every horizontal edge at the smooth boundary. Only the dangling vertical edges at the retained rough boundary remain, giving
\begin{equation}
\prod_{a\in\Omega} A_a = S_m\otimes\mathbb I_T.
\label{eq:rs-global-star-product}
\end{equation}
Here $A_a$'s denote star stabilizers of the full slab, as in Eq.~\eqref{eq:slab-ground-projector}. Since every $A_a$ stabilizes the parent ground state,
\begin{equation}
(S_m\otimes\mathbb I_T)\ket{\psi_{\mathrm{rs}}} = \ket{\psi_{\mathrm{rs}}}.
\label{eq:rs-parent-strong-Sm}
\end{equation}
Taking the partial trace therefore gives $S_m\rho_{\mathrm I}=\rho_{\mathrm I}=\rho_{\mathrm I}S_m$. Thus, the surviving stabilizer subgroup on $R$ is generated by the $B_i$ and $S_m$, and the bRDM is
\begin{equation}
\rho_{\mathrm{I}}=\frac{1}{2^{2L}}(\mathbb I+S_m)\prod_{i=1}^{L}(\mathbb I+B_i).
\label{eq:roughsmooth-rrdm}
\end{equation}
Both $S_e$ and $S_m$ are strong symmetries of the bRDM. 

We note that the reduced density matrix in Eq.~\eqref{eq:roughsmooth-rrdm} can be obtained from the pure cluster state $\rho_C=\ketbra{C}{C}$ by completely dephasing each horizontal qubit in the $Z$ basis. The corresponding dephasing channel acts on $\rho_C$ as
\begin{equation}
\begin{gathered}
\rho_{\mathrm{I}}=\mathcal E_{Z_h}[\rho_C],\qquad \mathcal E_{Z_h}:=\mathcal E_L\circ\cdots\circ\mathcal E_1,\\
\mathcal E_i[\rho]:=\frac{1}{2}\left(\rho+Z_{h_i}\rho Z_{h_i}\right).
\end{gathered}
\label{eq:edge-Z-decoherence}
\end{equation}
The channel removes the individual $A_i$ constraints but preserves their periodic product $S_m$. Thus, the density matrix remains in the $S_m=+1$ sector even though the local constraints resolving this global symmetry sector have been lost.

To determine whether the strong $S_m$ symmetry spontaneously breaks to a weak symmetry, we evaluate its fidelity correlator\cite{Lessa2025SWSSB}. The local vertical-qubit operator $Z_{v_x}$ is charged under $S_m$, since $S_mZ_{v_x}=-Z_{v_x}S_m$. For two distinct unit cells $x$ and $y$, the neutral pair $O_{xy}:=Z_{v_x}Z_{v_y}$ commutes with $S_m$ and every surviving $B_i$. It therefore satisfies $O_{xy}\rho_{\mathrm I}O_{xy}^\dagger=\rho_{\mathrm I}$. However, $O_{xy}$ is not an element of the surviving stabilizer group, so its expectation value vanishes. The linear and fidelity correlators consequently obey
\begin{equation}
\begin{gathered}
\lim_{|x-y|\to\infty}\Tr\!\left[\rho_{\mathrm I}Z_{v_x}Z_{v_y}\right]=0,\\
F_m(x,y):=F\!\left(\rho_{\mathrm I},O_{xy}\rho_{\mathrm I}O_{xy}^\dagger\right)=1.
\end{gathered}
\label{eq:Z2SWSSBlinear}
\end{equation}
Here we use the squared fidelity, $F(\rho,\sigma):=\|\sqrt{\rho}\sqrt{\sigma}\|_1^2$. The vanishing linear correlator together with the nonzero long-distance fidelity correlator diagnoses $S_m$ SWSSB~\cite{Lessa2025SWSSB}.

To discuss the ASPT nature of the bRDM, we look at the surviving string operator
\begin{equation}
\hat S_Z^{(i,j)}=Z_{v_i}\left(\prod_{a=i}^{j}Z_{h_a}\right)Z_{v_{j+1}}=\prod_{a=i}^{j}B_a.
\label{eq:rough-boundary-string-order}
\end{equation}
It is obvious that this string operator has expectation value one at arbitrary length. On the other hand, the dual $X$-type string order is destroyed. Hence $\rho_{\mathrm{I}}$ is a mixed-state cluster SPT with strong $S_e$ and $S_m$ symmetries and exhibits $S_m$ SWSSB.

If the order of the complementary boundaries is reversed (i.e., smooth--rough boundary) while we still retain the upper boundary, we have the electric--magnetic dual of the above reduction. The local $A_i$ checks survive, the individual $B_i$ checks cross the cut and disappear. Similarly, both $S_e$ and $S_m$ are strong symmetries on the retained strip. The resulting state is $\widetilde\rho_{\mathrm{I}}=2^{-2L}(\mathbb I+S_e)\prod_i(\mathbb I+A_i)$ with $S_e$ SWSSB and a surviving $X$-type string order.

\subsubsection{Rough--rough boundary condition}
\label{sec:z2-rough-rough}

With rough boundaries on both sides, the slab has a two-dimensional ground-state space encoding one topological qubit. Its conjugate logical operators are $W^z$ and $W^x$, shown in Fig.~\ref{fig:z2}(b). We compare the resulting bRDM from parent states with $W^z=+1$ and $W^x=+1$. 

In both logical sectors, tracing out $T$ gives the same local reduction: the $B_i$ survive, while the individual $A_i$ disappear. In the $W^x=+1$ sector, the $S_m$ survives as a strong symmetry. Hence for the bRDM
\begin{equation}
\rho_{\mathrm{I}}=\frac{1}{2^{2L}}(\mathbb I+S_m)\prod_{i=1}^{L}(\mathbb I+B_i).
\label{eq:rho1}
\end{equation}
The rough retained boundary fixes the surviving local checks, whereas the initial topological sector determines whether the additional global stabilizer $S_m$ survives. The $W^x=+1$ parent therefore gives the same bRDM $\rho_{\mathrm I}$ as the rough--smooth slab. It admits the channel representation in Eq.~\eqref{eq:edge-Z-decoherence}, exhibits $S_m$ SWSSB as diagnosed by Eq.~\eqref{eq:Z2SWSSBlinear}, and retains the $Z$-type string order in Eq.~\eqref{eq:rough-boundary-string-order}.

The $W^z=+1$ sector retains no $X$-type global stabilizer, and the bRDM
\begin{equation}
\rho_{\mathrm{II}}=\frac{1}{2^{2L}}\prod_{i=1}^{L}(\mathbb I+B_i),
\label{eq:RR-fixed-holonomy}
\end{equation}
has a strong $S_e$ symmetry and a weak $S_m$ symmetry. 

The $W^z=+1$ sector bRDM can be exactly mimicked by a dephasing channel defined on the vertical qubits of the pure cluster state in the $Z_v$ basis, namely
\begin{align}
\mathcal E_{Z_v}:=\mathop{\circ}_{i\in\mathsf V}\mathcal E_i, \quad \mathcal E_i[\rho]:=\frac{1}{2}(\rho+Z_{v_i}\rho Z_{v_i}).
\end{align}
This channel explicitly breaks $S_m$ to a weak symmetry of the resulting density matrix. 

The two logical choices therefore lead to different realizations of the magnetic symmetry after the partial trace. A parent state with $W^z=+1$ is not invariant under the logical action represented by $S_m$, but its reduced state $\rho_{\mathrm{II}}$ has weak $S_m$ symmetry. By contrast, the $W^x=+1$ parent retains the strong constraint $S_m\rho_{\mathrm I}=\rho_{\mathrm I}$ after tracing, and $\rho_{\mathrm I}$ exhibits the SWSSB diagnosed above. These differences arise from the choice of parent logical state, without changing the local boundary checks.

\subsubsection{Smooth--smooth boundary condition}
\label{sec:z2-smooth-smooth}

For the smooth--smooth slab, electric--magnetic duality exchanges the roles of the logical operators in the rough--rough geometry. In Fig.~\ref{fig:z2}(c), $W^x$ connects the two smooth boundaries, whereas $W^z$ winds around the cylinder. We compare the parent ground states with $W^x=+1$ and $W^z=+1$, respectively. 

Tracing out $T$ gives the electric--magnetic dual of the local
reductions in Fig.~\ref{fig:z2}(b): every $A_i$ lies in $R$
and survives, while every $B_i$ crosses the boundary cut and disappears. In the $W^z=+1$ sector, the global symmetry $S_e$ remains a strong symmetry, hence the bRDM is formulated as following
\begin{equation}
\widetilde\rho_{\mathrm{I}}=\frac{1}{2^{2L}}(\mathbb I+S_e)\prod_{i=1}^{L}(\mathbb I+A_i).
\label{eq:SS-invariant-sector}
\end{equation}

In the $W^x=+1$ sector, the crossing plaquette terms do not close into an additional $Z$-type stabilizer, so the bRDM
\begin{equation}
\widetilde\rho_{\mathrm{II}}=\frac{1}{2^{2L}}\prod_{i=1}^{L}(\mathbb I+A_i),
\label{eq:SS-fixed-holonomy}
\end{equation}
has a strong $S_m$ symmetry and a weak $S_e$ symmetry. 

The two bRDMs $\widetilde\rho_{\mathrm{I}}$ and $\widetilde\rho_{\mathrm{II}}$ have the same surviving local projector content $A_i$, and differ only by the global $S_e$ constraint selected by the initial logical sector. Both bRDMs can be mimicked by local dephasing channels from a 1D pure cluster state. Consider a local $X$-type dephasing channel acting on the horizontal qubits, namely
\begin{align}
\mathcal E_{X_h}:=\mathop{\circ}_{i\in\mathsf H}\mathcal E_i, \quad \mathcal E_i[\rho]:=\frac{1}{2}(\rho + X_{h_i} \rho X_{h_i}).
\end{align}
Applying this channel on the pure cluster state removes the $B_i$ constraints together with their global product $S_e$, producing $\widetilde\rho_{\mathrm{II}}$. This is the dual mixed cluster SPT with strong $S_m$ and weak $S_e$.

Alternatively, consider a local $X$-type dephasing channel acting on the vertical qubits, namely
\begin{align}
\mathcal E_{X_v}:=\mathop{\circ}_{i\in\mathsf V}\mathcal E_i, \quad \mathcal E_i[\rho]:=\frac{1}{2}(\rho + X_{v_i} \rho X_{v_i}).
\end{align}
Applying this channel on the pure cluster state removes the individual $B_i$ constraints while preserving their periodic product $S_e$, producing $\widetilde\rho_{\mathrm{I}}$. In both cases, the surviving $A_i$ preserve the $X$-type cluster string order and the $Z$-type string order is destroyed.

Although $S_e$ remains strong in $\widetilde\rho_{\mathrm{I}}$, it is straightforward to identify the SWSSB of $S_e$ through the exact electric--magnetic dual of the linear and fidelity correlators in Eq.~\eqref{eq:Z2SWSSBlinear}.

\subsubsection{Boundary dictionary}
\label{sec:z2-boundary-dictionary}

The four boundary arrangements and the logical-state choices considered above give six reductions but only four distinct bRDMs. The rough--smooth parent and the $W^x=+1$ rough--rough parent both yield $\rho_{\mathrm I}$, while the smooth--rough parent and the $W^z=+1$ smooth--smooth parent both yield $\widetilde\rho_{\mathrm I}$. Across all six boundary reductions, the retained physical boundary selects which local cluster checks, and hence which string order parameter survives under the trace. The distant boundary and the topological sector determine the parent bulk state, and therefore the presence of the additional global symmetry constraint. Table~\ref{tab:z2-boundary-dictionary} summarizes all of those cases.

\begin{table*}[ht]
\centering
\renewcommand{\arraystretch}{1.25}
\footnotesize
\begin{tabular*}{\textwidth}{@{\extracolsep{\fill}}lllll}
\hline\hline
Upper (retained) $+$ lower boundary & Initial slab state & Surviving stabilizers & Symmetry structure & Resulting phase\\
\hline
rough $+$ smooth & unique ground state & $\langle B_i, S_m\rangle$ & strong $S_e$ and $S_m$ & mSPT $+$ $S_m$ SWSSB\\
smooth $+$ rough & unique ground state & $\langle A_i, S_e\rangle$ & strong $S_m$ and $S_e$ & mSPT $+$ $S_e$ SWSSB\\
rough $+$ rough & $W^z=+1$ & $\langle B_i\rangle$ & strong $S_e$, weak $S_m$ & mSPT\\
rough $+$ rough & $W^x=+1$ & $\langle B_i,S_m\rangle$ & strong $S_e$ and $S_m$ & mSPT $+$ $S_m$ SWSSB\\
smooth $+$ smooth & $W^x=+1$ & $\langle A_i\rangle$ & strong $S_m$, weak $S_e$ & mSPT\\
smooth $+$ smooth & $W^z=+1$ & $\langle A_i,S_e\rangle$ & strong $S_m$ and $S_e$ & mSPT $+$ $S_e$ SWSSB\\
\hline\hline
\end{tabular*}
\caption{Summary of the six boundary reductions of the toric code on a finite-width slab. The retained physical boundary selects the surviving local checks, while the distant boundary and, when a topological qubit is present, the initial logical eigenstate determine whether there is an additional global constraint. Electric--magnetic duality exchanges $A_i\leftrightarrow B_i$ and $S_m\leftrightarrow S_e$.}
\label{tab:z2-boundary-dictionary}
\end{table*}

In the following section, we replace the toric code example by the $D(G)$ quantum double model, and the dual $\mathbb Z_2$ symmetries in the bRDM are replaced by $G$ and $\Rep(G)$. 

\section{Non-Abelian mixed cluster states from quantum doubles}
\label{sec:nonabelian-mixed}
\label{sec:1d}

In Sec.~\ref{sec:slab}, we established a holographic correspondence by showing that the bRDM of the toric code on a slab realizes 1D mixed-state cluster SPTs. In this section, we generalize this holographic paradigm to general quantum double model $D(G)$, where $G$ is a finite group. We first review the pure group-based cluster state \cite{Fechisin2025, McDonough_2026} and identify its $G$ and $\Rep(G)$ symmetries and the corresponding string-order parameters, then follow the partial trace of the bulk for different boundary conditions. We also identify the bRDMs with or without the coexisting SWSSB of $G$ or $\Rep(G)$ under different boundary conditions. All of those bRDMs can be obtained by applying the local quantum channels on the pure group-based cluster state.

\subsection{General quantum doubles on a thin slab and non-abelian cluster states}
\label{sec:slab_general}

We review the thin-slab construction for the (untwisted) quantum double $D(G)$ of an arbitrary finite group $G$~\cite{Fechisin2025, McDonough_2026}. We place a $G$-valued qudit on every edge of an oriented two-dimensional lattice, with local Hilbert space
\begin{equation}
\mathcal{H}_e = \C[G] = \mathrm{span}\{\ket{h} : h\in G\}.
\end{equation}
The $X$-type operators are group multiplications:
\begin{equation}
    \vx^g=\sum_{h\in G}\ket{gh}\bra{h},\quad
    \lx^g=\sum_{h\in G}\ket{hg^{-1}}\bra{h}.
\label{eq:regular-actions}
\end{equation}

The choice of left and right operators are related to the orientation of the edge on the lattice. Specifically, a gauge transformation by $g$ at a vertex $v$ applies $\vx^g$ to every outward-oriented edge and $\lx^g$ to every inward-oriented edge, namely
\begin{equation}
    X_v^g := X_{l_1,\ldots,l_p,r_1,\ldots,r_q}^g
    := \vx_{l_1}^g\cdots\vx_{l_p}^g\lx_{r_1}^g\cdots\lx_{r_q}^g ,
\label{eq:Xcheck}
\end{equation}
where $l_1,\ldots,l_p$ and $r_1,\ldots,r_q$ denote the outward- and
inward-oriented edges incident on $v$, respectively. The vertex
term enforces charge neutrality/gauge transformation, whereas the plaquette term enforces flatness/vanishing holonomy:
\begin{equation}
\begin{gathered}
     A_v = \frac{1}{|G|}\sum_{g\in G} X_v^g ,
     \quad
     B_p = Z_{\partial p} 
\\
Z_{\partial p}\ket{\bm g}
     = \delta\Big( \prod_{e\subset\partial p} g_e^{\epsilon(e,p)} ,\, 1_G \Big)\ket{\bm g}
\end{gathered},
\label{eq:AvBp}
\end{equation}
where $1_G$ is the identity element in $G$ and $\ket{\bm g}$ denotes a configuration of group elements on the edges. The plaquette holonomy is an ordered product around $\partial p$, with $\epsilon(e,p)=+1$ when the edge points along the chosen direction and $-1$ otherwise. The bulk plaquette shown below is oriented clockwise. These local terms define the commuting-projector Hamiltonian of the quantum double model,
\begin{equation}
H_{D(G)} = -\sum_v A_v - \sum_p B_p .
\label{eq:HDG}
\end{equation}
On the square lattice, the action of vertex and plaquette terms can be graphically represented as 
\begin{equation}
\begin{tikzpicture}[scale=1.2]
\tikzstyle{sergio}=[rectangle,draw=none]
\draw (-1,0)--(0,0) node[currarrow,pos=0.5,sloped]{};
\draw (0,0)--(1,0) node[currarrow,pos=0.5,sloped]{};
\draw (0,0)--(0,-1) node[currarrow,pos=0.5,sloped]{};
\draw (0,1)--(0,0) node[currarrow,pos=0.5,sloped]{};

\path (-1.4,0) node [style=sergio]{$X_v^g$};
\path (-0.5,0.2) node [style=sergio]{$x_1$};
\path (0.5,0.2) node [style=sergio]{$x_2$};
\path (-0.3,0.6) node [style=sergio]{$y_1$};
\path (-0.3,-0.4) node [style=sergio]{$y_2$};
\path (1.5,0) node [style=sergio]{$=$};

\draw (2,0)--(3,0) node[currarrow,pos=0.5,sloped]{};
\draw (3,0)--(4,0) node[currarrow,pos=0.5,sloped]{};
\draw (3,0)--(3,-1) node[currarrow,pos=0.5,sloped]{};
\draw (3,1)--(3,0) node[currarrow,pos=0.5,sloped]{};

\path (2.5,0.2) node [style=sergio]{$x_1 \bar{g}$};
\path (3.5,0.2) node [style=sergio]{$g x_2$};
\path (3-0.3,0.6) node [style=sergio]{$y_1 \bar{g}$};
\path (3-0.3,-0.4) node [style=sergio]{$g y_2$};

\path (0.1,0.15) node [style=sergio]{$v$};
\path (3.1, 0.15) node [style=sergio]{$v$};

\draw (-0.5-0.2,0.5-2)--(0.5-0.2,0.5-2) node[currarrow,pos=0.5,sloped]{};
\draw (0.5-0.2,0.5-2)--(0.5-0.2,-0.5-2) node[currarrow,pos=0.5,sloped]{};
\draw (-0.5-0.2,0.5-2)--(-0.5-0.2,-0.5-2) node[currarrow,pos=0.5,sloped]{};
\draw (-0.5-0.2,-0.5-2)--(0.5-0.2,-0.5-2) node[currarrow,pos=0.5,sloped]{};

\path (-1.2-0.2,0-2) node [style=sergio]{$B_p$};
\path (-0.7-0.2,0-2) node [style=sergio]{$y_1$};
\path (0.7-0.2,0-2) node [style=sergio]{$y_2$};
\path (0-0.2,0.7-2) node [style=sergio]{$x_1$};
\path (0-0.2,-0.7-2) node [style=sergio]{$x_2$};
\path (1.5,0-2) node [style=sergio]{\small$= \delta_{x_1 y_2 \bar{x}_2 \bar{y}_1, 1_G}$};

\draw (-0.5+3.2,0.5-2)--(0.5+3.2,0.5-2) node[currarrow,pos=0.5,sloped]{};
\draw (0.5+3.2,0.5-2)--(0.5+3.2,-0.5-2) node[currarrow,pos=0.5,sloped]{};
\draw (-0.5+3.2,0.5-2)--(-0.5+3.2,-0.5-2) node[currarrow,pos=0.5,sloped]{};
\draw (-0.5+3.2,-0.5-2)--(0.5+3.2,-0.5-2) node[currarrow,pos=0.5,sloped]{};

\path (-0.7+3.2,0-2) node [style=sergio]{$y_1$};
\path (0.7+3.2,0-2) node [style=sergio]{$y_2$};
\path (0+3.2,0.7-2) node [style=sergio]{$x_1$};
\path (0+3.2,-0.7-2) node [style=sergio]{$x_2$};

\path (0.1-0.3,0.15-0.5-2) node [style=sergio]{$v$};
\path (3.1-0.3, 0.15-0.5-2) node [style=sergio]{$v$};

\end{tikzpicture},
\label{eq:plaquetteAction2d}
\end{equation}
where $\bar g:=g^{-1}$. A ground state is therefore both gauge invariant and flat, namely $X_v^g\ket{\psi_{\mathrm{QD}}}=\ket{\psi_{\mathrm{QD}}}$ and $B_p\ket{\psi_{\mathrm{QD}}}=\ket{\psi_{\mathrm{QD}}}$ for every vertex $v$, plaquette $p$, and $g\in G$. Violating the vertex/plaquette terms creates electric charges/magnetic fluxes~\cite{Kitaev2003, BombinMartinDelgado2008, Bombin2010Twist, BombinMartinDelgado2011Nested, CosteGannonRuelle2000, BeigiShorWhalen2011, KitaevKong2012}.

To make the electric $\Rep(G)$ symmetry more explicit, we express the plaquette projectors in terms of representation-valued operators. Choosing all irreducible representations to be unitary, we define the representation-valued $Z$ operator on each edge by
\begin{equation}
    Z^\Gamma = \sum_{g\in G}\Gamma(g)\otimes\ketbra{g}{g} ,
\label{eq:ZGamma}
\end{equation}
Then each plaquette term can be rephrased in terms of $Z^\Gamma$, namely  
\begin{equation}
    B_p = \frac{1}{|G|}\sum_{\Gamma\in\Rep(G)} d_\Gamma \,
    \Tr\!\Big[
          \prod_{e\subset\partial p}\big(Z_e^\Gamma\big)^{\epsilon(e,p)}
          \Big] ,
    \label{eq:Bp_rep}
\end{equation}
where $d_\Gamma = \dim V_\Gamma$ is the dimension of the irrep $\Gamma$. The product is ordered around the boundary of a plaquette $\partial p$, and a negative orientation exponent denotes the inverse matrix $\Gamma(g_e)^{-1}=\Gamma(g_e^{-1})$ associated with that edge label. 

We place the model on a thin slab with an electric-condensing (rough) boundary on one side and a magnetic-condensing (smooth) boundary on the other. An electric Wilson line carrying $\Gamma$ can terminate on the rough boundary without creating a boundary excitation, whereas a magnetic string can terminate on the smooth boundary. For the unit-width slab in Fig.~\ref{fig:slab_cluster}, we orient the boundary plaquette counterclockwise along $v_i$, $h_i$, and $v_{i+1}^{-1}$. The surviving vertex and plaquette projectors are 
\begin{align}
P_i^X&=\frac{1}{|G|}\sum_{g\in G}\lx_{h_{i-1}}^g\lx_{v_i}^g\vx_{h_i}^g,
\label{eq:width-one-X-projector}\\
P_i^Z\ket{\bm g}
&=\delta\!\left(g_{v_i}g_{h_i}g_{v_{i+1}}^{-1},1_G\right)\ket{\bm g}\nonumber\\
&=\frac{1}{|G|}\sum_{\Gamma\in\Rep(G)}d_\Gamma
    \Tr\!\left[Z_{v_i}^\Gamma Z_{h_i}^\Gamma
    \left(Z_{v_{i+1}}^\Gamma\right)^{-1}\right]\ket{\bm g}.
\label{eq:width-one-Z-projector}
\end{align}
For $G=\mathbb Z_2$, the gauge transformation and flatness constraint reduce to $P_i^X=(\mathbb I+A_i)/2$ and $P_i^Z=(\mathbb I+B_i)/2$, as the Pauli stabilizers $A_i$ and $B_i$ in Eq.~\eqref{eq:Z2checks}. 

The corresponding thin-slab Hamiltonian is
\begin{equation}
H_{D(G)}\big|_{\text{width one}}=-\sum_iP_i^X-\sum_iP_i^Z=H_{\text{cluster}}.
\label{eq:slab_exact}
\end{equation}
The unit-width quantum-double Hamiltonian exactly realizes the fixed-point cluster state Hamiltonian with $G\times \Rep(G)$ symmetries \cite{Fechisin2025, McDonough_2026}. We will talk about the symmetries and string order parameter explicitly in the following.  

The magnetic symmetry acts on the vertical qudits by left multiplication:
\begin{equation}
S_g:=\prod_{j\in\mathsf V}\overrightarrow X_j^g,
\qquad
S_gS_h=S_{gh},
\label{eq:Sg}
\end{equation}
where \(\mathsf V\) denotes the set of vertical qudits. This global action is distinct from the right multiplication $\lx^g$ carried by a downward vertical edge in each local gauge check. The two regular actions commute, so $S_g$ commutes with every $P_i^X$. It also preserves $P_i^Z$: simultaneous left multiplication of the two vertical variables conjugates the constrained holonomy and leaves the flatness condition unchanged. The fixed-point Hamiltonian also admits a second global \(G\) action,
\begin{equation}
\widetilde S_g:=
\left(\prod_{j\in\mathsf V}\overleftarrow X_j^g\right)
\left(\prod_{j\in\mathsf H}\overleftrightarrow X_j^g\right),
\qquad
\overleftrightarrow X^g:=\overrightarrow X^g\overleftarrow X^g,
\label{eq:Sg-tilde}
\end{equation}
where \(\mathsf H\) denotes the set of horizontal qudits. Equivalently, \(\widetilde S_g\) is obtained by multiplying the \(g\)-resolved terms in all vertex projectors \(P_i^X\), before performing the sum over \(g\). With the orientations of Fig.~\ref{fig:slab_cluster}, each vertical qudit carries a right action, while the actions from two adjacent vertices combine into conjugation on every horizontal qudit.

Both \(S_g\) and \(\widetilde S_g\) are exact symmetries of the unit-width fixed-point Hamiltonian. These two actions were identified in Ref.~\cite{Fechisin2025}, where they are denoted \(G_R\) and \(G_L\). Ref.~\cite{Fechisin2025} established the protecting role of the regular-action symmetry and argued that the second action may provide an alternative protecting structure. For Abelian \(G\), conjugation is trivial and the two actions coincide up to \(g\mapsto g^{-1}\). For non-Abelian \(G\), they are distinct microscopic realizations of the same abstract group-like symmetry. This distinction will become important for a finite-width slab: the rough and smooth retained boundaries naturally select \(S_g\) and \(\widetilde S_g\), respectively. We postpone this boundary-adapted choice until the mixed-state reduction below.

The electric symmetry is generated by Wilson-loop operators labelled by irreducible representations:
\begin{equation}
S_\Gamma:=\Tr\left[\prod_{i\in\mathsf H}Z_i^\Gamma\right],
\qquad
S_\Gamma S_\Lambda=\sum_\Sigma N^\Sigma_{\Gamma\Lambda}S_\Sigma .
\label{eq:SGamma}
\end{equation}
Here \(\mathsf H\) denotes the set of horizontal qudits. Since all longitudinal edges in Fig.~\ref{fig:slab_cluster} point to the right, the representation matrices enter the product with the same orientation. The character identity \(\chi_\Gamma(g)\chi_\Lambda(g)=\chi_{\Gamma\otimes\Lambda}(g)=\sum_\Sigma N^\Sigma_{\Gamma\Lambda}\chi_\Sigma(g)\) then gives the fusion rule in Eq.~\eqref{eq:SGamma}. Thus, \(S_\Gamma\) is the closed symmetry line associated with the simple object \(\Gamma\in\Rep(G)\). The operators \(S_\Gamma\) commute with every local projector and preserve the ground-state subspace, thereby generating the \(\Rep(G)\) symmetry of the effective one-dimensional system.

We denote the resulting group-based cluster state by \(\ket{C_G}\). The magnetic and electric symmetry operators \(S_g\) and \(S_\Gamma\) act on this state as
\begin{equation}
S_g\ket{C_G}=\ket{C_G},
\qquad
S_\Gamma\ket{C_G}=d_\Gamma\ket{C_G}.
\label{eq:sym-on-cluster}
\end{equation}
Here \(d_\Gamma\) is the dimension of the irrep \(\Gamma\). Symmetry sectors with \(d_\Gamma>1\) are non-invertible, and their products generally decompose into multiple fusion channels. Together, $S_g$ and $S_\Gamma$ realize the protecting categorical symmetry
\begin{equation}
\mathcal S=\mathrm{Vec}_G\boxtimes\Rep(G).
\label{eq:full_symmetry}
\end{equation}
If $G$ is Abelian, every irrep is one-dimensional, and $\Rep(G)$ becomes group-like, whose fusion rule is equivalent to the character group $\widehat G\simeq G$. For $G=\mathbb Z_2$, Eq.~\eqref{eq:full_symmetry} reduces to the two ordinary $\mathbb Z_2$ symmetries of the cluster state as demonstrated in Sec.~\ref{sec:slab_toric}.

We now turn to the string order parameters of the non-Abelian $G$-cluster state. Truncating the electric symmetry line $S_\Gamma$ and dressing its endpoints gives the symmetry-resolved $Z$-type string order parameter~\cite{Brell2015,Fechisin2025,McDonough_2026}
\begin{equation}
\hat S_Z^{(i,j)}(\Gamma):=\frac{1}{d_\Gamma}\Tr\left[Z_{v_i}^\Gamma\left(\prod_{a=i}^{j}Z_{h_a}^\Gamma\right)\left(Z_{v_{j+1}}^\Gamma\right)^\dagger\right].
\label{eq:SZ1d-resolved}
\end{equation}
Here $\Gamma\in\Rep(G)$. The product of horizontal-qudit operators is the restriction of the electric symmetry line $S_\Gamma$ to a finite interval, terminated by operators on the two adjacent vertical qudits. The endpoint factors follow directly from the flatness constraint in Eq.~\eqref{eq:width-one-Z-projector}: since $\prod_{a=i}^{j}g_{h_a}=g_{v_i}^{-1}g_{v_{j+1}}$, the matrix product inside the trace equals the identity on every flat configuration, giving $\langle\hat S_Z^{(i,j)}(\Gamma)\rangle=1$ at the fixed point. Under the magnetic symmetry $S_g$, the two endpoint operators transform as
\begin{equation}
S_g Z_{v_i}^\Gamma S_g^\dagger=\Gamma(g^{-1})Z_{v_i}^\Gamma,\qquad S_g\left(Z_{v_{j+1}}^\Gamma\right)^\dagger S_g^\dagger=\left(Z_{v_{j+1}}^\Gamma\right)^\dagger\Gamma(g).
\end{equation}
Each endpoint therefore transforms nontrivially under $G$. The two endpoint transformations cancel after taking the trace, so the complete string is $G$-invariant. This is the endpoint charge response exposed by truncating the electric symmetry line. 

The magnetic sector requires more care because the unit-width cluster Hamiltonian has the two distinct symmetries \(S_g\) and \(\widetilde S_g\). We first consider \(\widetilde S_g\), whose string has a direct fixed-point construction. Multiplying the \(g\)-resolved components of the vertex projectors over the interval \(a=i,\ldots,j\) gives~\cite{Brell2015,Fechisin2025,McDonough_2026}
\begin{equation}
\hat S_{X,\widetilde S}^{(i,j)}(g):=\lx_{h_{i-1}}^g\left(\prod_{a=i}^{j}\lx_{v_a}^g\right)\left(\prod_{a=i}^{j-1}\bx_{h_a}^g\right)\vx_{h_j}^g,
\label{eq:SXStilde1d-resolved}
\end{equation}
where \(g\in G\) and \(\bx^g=\lx^g\vx^g\). On each internal horizontal qudit, the adjacent left and right actions combine into \(\bx^g\), leaving the displayed single-sided actions on the two endpoint links. Thus, \(\hat S_{X,\widetilde S}^{(i,j)}(g)\) is an open segment of \(\widetilde S_g\) and, by construction, a product of local fixed-point constraints.

We next construct the string associated with the magnetic symmetry $S_g$. Its restriction to a finite interval is
\begin{equation}
S_g^{[i,j]}:=\prod_{a=i}^{j}\vx_{v_a}^g.
\label{eq:truncated-Sg}
\end{equation}
Acting on a flat configuration, this operator preserves the flatness constraints in the interior but changes the holonomies at the left and right endpoints to $g^{-1}$ and $g$, respectively, with the orientation specified in Eq.~\eqref{eq:width-one-Z-projector}. To restore flatness, we introduce controlled endpoint unitaries acting on $(v_{i-1},h_{i-1})$ and $(h_j,v_{j+1})$:
\begin{align}
\mathcal E_L^g\ket{x,h}&=\ket{x,x^{-1}gx\,h},\nonumber\\
\mathcal E_R^g\ket{h,y}&=\ket{h\,y^{-1}g^{-1}y,y}.
\label{eq:Sg-endpoints}
\end{align}
Here $x$ and $y$ label the vertical qudits immediately outside the interval, and $h$ labels the corresponding endpoint link. These controlled actions follow from the flatness relation $g_{h_a}=g_{v_a}^{-1}g_{v_{a+1}}$: when the vertical variables inside the interval are multiplied by $g$ from the left, the two endpoint links must change accordingly. The resulting string order parameter is
\begin{equation}
\hat S_{X,S}^{(i,j)}(g):=\mathcal E_L^g S_g^{[i,j]}\mathcal E_R^g.
\label{eq:SXS1d-resolved}
\end{equation}
The complete operator restores both endpoint constraints and permutes the flat configurations appearing with equal amplitude in $\ket{C_G}$.

The two magnetic strings expose a similar electric response, although their microscopic endpoint actions differ. Before dressing, the truncation of $S_g$ produces endpoint holonomies $g^{-1}$ and $g$. For $\widetilde S_g$, keeping the vertical actions and the conjugation actions on the internal horizontal links instead produces $a_i g a_i^{-1}$ and $a_j g^{-1}a_j^{-1}$, where $a_i$ and $a_j$ are the initial group labels on $v_i$ and $v_j$. An electric Wilson loop labelled by $\Gamma$ detects a flux holonomy $u$ through $\chi_\Gamma(u)$. Since characters are invariant under conjugation, the two truncations give the same pair of responses, $\chi_\Gamma(g)$ and $\chi_\Gamma(g^{-1})$, with their left--right assignments exchanged. Relative to the vacuum value $d_\Gamma$, these responses detect the endpoint fluxes whenever $\Gamma(g)\ne\mathbb I$. The endpoint dressing compensates these defects, giving a string with nonzero fixed-point expectation value. For Abelian $G$, conjugation is trivial and $\hat S_{X,S}^{(i,j)}(g)=\hat S_{X,\widetilde S}^{(i,j)}(g^{-1})$. For non-Abelian $G$, the two constructions remain distinct: the first dresses a truncation of $S_g$, whereas the second is a product of the local vertex transformations associated with $\widetilde S_g$.

At the fixed point, all three symmetry-resolved string order parameters have unit expectation value:
\begin{equation}
\left\langle\hat S_Z^{(i,j)}(\Gamma)\right\rangle=\left\langle\hat S_{X,S}^{(i,j)}(g)\right\rangle=\left\langle\hat S_{X,\widetilde S}^{(i,j)}(g)\right\rangle=1.
\label{eq:resolved-string-values}
\end{equation}
For $\hat S_Z^{(i,j)}(\Gamma)$, this follows from the flatness constraints, which reduce the matrix product inside the trace to the identity. For $\hat S_{X,\widetilde S}^{(i,j)}(g)$, it follows from invariance under each local vertex transformation. Finally, $\hat S_{X,S}^{(i,j)}(g)$ preserves the equal-weight superposition of flat configurations by the endpoint compensation described above. These statements hold at arbitrary separation, provided the interval and its endpoint supports are distinct. 

The symmetry-averaged strings are
\begin{equation}
\hat S_Z^{(i,j)}:=\sum_{\Gamma\in\Rep(G)}{}'\frac{d_\Gamma^2}{|G|-1}\hat S_Z^{(i,j)}(\Gamma),
\label{eq:SZ1d}
\end{equation}
and
\begin{equation}
\hat S_{X,\alpha}^{(i,j)}:=\frac{1}{|G|-1}\sum_{g\in G}{}'\hat S_{X,\alpha}^{(i,j)}(g),\qquad \alpha=S,\widetilde S.
\label{eq:SX1d}
\end{equation}
The first prime omits the trivial representation, while the second omits \(g=1_G\). Using \(\sum_\Gamma d_\Gamma^2=|G|\), their fixed-point expectation values are
\begin{equation}
\left\langle\hat S_Z^{(i,j)}\right\rangle=\left\langle\hat S_{X,S}^{(i,j)}\right\rangle=\left\langle\hat S_{X,\widetilde S}^{(i,j)}\right\rangle=1.
\label{eq:averaged-string-values}
\end{equation}
The pair \(\hat S_Z^{(i,j)}\) and \(\hat S_{X,S}^{(i,j)}\) diagnoses the mutual endpoint response of the protecting symmetries \(S_\Gamma\) and \(S_g\). The string \(\hat S_{X,\widetilde S}^{(i,j)}\) realizes the analogous response for the additional magnetic symmetry \(\widetilde S_g\) and will be especially useful for tracking the local vertex constraints under the bulk partial trace.

We now apply the boundary-reduction rule introduced in Sec.~\ref{sec:general-boundary-reduction} to the quantum double \(D(G)\) of a finite, possibly non-Abelian group \(G\). The retained boundary determines which local projectors, and therefore which fixed-point strings, survive the trace. The local checks generalize as $A_i\leftrightarrow P_i^X$ and $B_i\leftrightarrow P_i^Z$, while the electric symmetry $S_e$ is replaced by the Wilson-loop family $S_\Gamma$. The magnetic symmetry $S_m$ generalizes to a group-like $G$ action, whose boundary-adapted realization is specified below. In particular, the survival of \(\hat S_{X,\widetilde S}^{(i,j)}\) follows directly from the local \(P_i^X\) constraints, whereas the strong or weak realization of the canonical magnetic symmetry \(S_g\) must be determined separately from the global constraint and the chosen bulk logical sector.

The distinction between these two magnetic symmetry operators becomes important for slabs of finite width. It is determined by how the vertex constraints intersect the entanglement cut. For a rough retained boundary, the adjacent \(P_i^X\) projectors extend into the traced region. The product of their \(g\)-resolved components therefore takes the form
\begin{equation}
\widetilde S_{g,\mathsf R}\otimes U_{g,\mathsf T},
\label{eq:bulk-dressed-Sg}
\end{equation}
where \(U_{g,\mathsf T}\) acts nontrivially on the traced bulk. Thus, \(\widetilde S_{g,\mathsf R}\) alone is not generated by the surviving boundary constraints, and the regular action \(S_g\) provides the natural magnetic symmetry on a rough boundary. By contrast, for a smooth retained boundary, the relevant \(P_i^X\) projectors are supported entirely within \(\mathsf R\). Multiplying their \(g\)-resolved components directly produces \(\widetilde S_{g,\mathsf R}\), without any bulk extension, making \(\widetilde S_g\) the natural magnetic symmetry for the smooth-boundary reduction. 

We therefore use
\begin{equation}
S_g^{\mathrm r}:=S_g,\qquad S_g^{\mathrm s}:=\widetilde S_g
\label{eq:boundary-adapted-G}
\end{equation}
for rough and smooth retained boundaries, respectively. For Abelian \(G\), conjugation is trivial and the distinction between the two realizations disappears.

\subsection{Rough retained boundary}
\label{sec:nonabelian-rough}

At a rough retained boundary, every $P_i^Z$ projector is supported entirely within the retained vertical--horizontal strip and continues to constrain the reduced state. The neighboring $P_i^X$ projectors cross the entanglement cut and no longer impose individual local constraints on the bRDM. 

The closed electric symmetry follows by multiplying the representation-resolved plaquette matrices around the periodic boundary and taking a single trace:
\begin{equation}
\Tr\left[\prod_{i=1}^{L}\left(Z_{v_i}^\Gamma Z_{h_i}^\Gamma\left(Z_{v_{i+1}}^\Gamma\right)^\dagger\right)\right]=S_\Gamma,
\end{equation}
where $v_{L+1}=v_1$ and the product is ordered along the boundary. Since the surviving $P_i^Z$ constraints set each plaquette matrix to the identity on the support of $\rho$, $S_\Gamma$ is a strong symmetry of every rough-boundary bRDM: 
\begin{equation}
S_\Gamma\rho=d_\Gamma\rho,\qquad \rho S_\Gamma^\dagger=d_\Gamma\rho,\qquad \Gamma\in\Rep(G).
\label{eq:rough-strong-RepG}
\end{equation}

The surviving \(P_i^Z\) constraints also enforce the \(\Gamma\)-resolved \(Z\)-type string order parameter of Eq.~\eqref{eq:SZ1d-resolved}, giving
\begin{equation}
\Tr\!\left[\rho\,\hat S_Z^{(i,j)}(\Gamma)\right]=1
\label{eq:rough-Z-string}
\end{equation}
at arbitrary separation. 

The magnetic sector is more subtle. Because the \(P_i^X\) projectors cross the entanglement cut, their \(g\)-resolved product contains a nontrivial operator in the traced region and does not reduce to the bare boundary operator \(\widetilde S_g\). Accordingly, the local string order parameter \(\hat S_{X,\widetilde S}^{(i,j)}(g)\) is no longer enforced by the reduced density matrix. This does not by itself determine the fate of the boundary-adapted magnetic symmetry \(S_g^{\mathrm r}=S_g\), which is instead fixed by the global structure of the bRDM. Depending on the distant boundary condition and the chosen bulk logical sector, $S_g^{\mathrm r}$ is realized strongly or only weakly. The strongly symmetric cases considered below additionally exhibit SWSSB. Thus, all rough-boundary reductions share the same local \(\Rep(G)\) structure, while their \(G\)-symmetry properties distinguish the three cases considered below.

The removal of the \(P_i^X\) constraints can also be reproduced intrinsically on the boundary by local dephasing. For a boundary qudit \(i\), define
\begin{equation}
\mathcal N_i[\rho]=\frac{1}{|G|}\sum_{\Gamma\in\Rep(G)}\sum_{\alpha,\alpha'}d_\Gamma Z_{i,\alpha\alpha'}^\Gamma\rho\left(Z_{i,\alpha\alpha'}^\Gamma\right)^\dagger.
\label{eq:local-Z-dephasing}
\end{equation}
The corresponding channels acting on the vertical and horizontal qudits are
\begin{equation}
\mathcal D_v:=\mathop{\circ}_{i\in\mathsf V}\mathcal N_i,\qquad \mathcal D_h:=\mathop{\circ}_{i\in\mathsf H}\mathcal N_i.
\label{eq:Zdecoherence}
\end{equation}
Both channels remove the local \(P_i^X\) constraints while preserving the \(P_i^Z\) constraints and hence the strong \(\Rep(G)\) symmetry. They differ in their action on the global magnetic sector, producing different strong or weak realizations of \(S_g^{\mathrm r}\). We identify these possibilities with the three rough-boundary reductions below.

\subsubsection{Rough--smooth boundaries}
\label{sec:nonabelian-rough-smooth}

With a rough retained boundary and a smooth distant boundary, the complementary electric and magnetic condensates leave no noncontractible logical degree of freedom, and the fixed-point \(D(G)\) model on the slab has a unique ground state \(\ket{\psi_{\mathrm{rs}}}\). We retain the rough boundary strip \(\mathsf R\), trace out its complement \(\mathsf T\), and define the resulting bRDM by
\begin{equation}
\rho_{\mathrm I}:=\Tr_{\mathsf T}\!\left[\ketbra{\psi_{\mathrm{rs}}}{\psi_{\mathrm{rs}}}\right].
\label{eq:rough-smooth-bRDM}
\end{equation}
The individual \(P_i^X\) projectors adjacent to the rough boundary cross the entanglement cut and therefore do not survive as local constraints of \(\rho_{\mathrm I}\). The global magnetic symmetry \(S_g^{\mathrm r}=S_g\), however, is supported entirely within \(\mathsf R\), and the rough--smooth ground state lies in its trivial symmetry sector:
\begin{equation}
\left(S_g^{\mathrm r}\otimes\mathbb I_{\mathsf T}\right)\ket{\psi_{\mathrm{rs}}}=\ket{\psi_{\mathrm{rs}}}.
\label{eq:rs-bulk-G-constraint}
\end{equation}
It follows directly from the partial trace that
\begin{equation}
S_g^{\mathrm r}\rho_{\mathrm I}=\rho_{\mathrm I},\qquad \rho_{\mathrm I}\left(S_g^{\mathrm r}\right)^\dagger=\rho_{\mathrm I}.
\label{eq:rs-boundary-G-constraint}
\end{equation}
This global constraint should be distinguished from the product of the cut \(P_i^X\) projectors, whose \(g\)-resolved components generally produce \(\widetilde S_g\) together with a nontrivial extension into the traced bulk.

The fixed-point partial trace gives a uniform mixture of the global $G$-invariant states satisfying all retained flatness constraints:
\begin{equation}
\rho_{\mathrm I}=\frac{1}{|G|^{L-1}}\left(\prod_{i=1}^{L}P_i^Z\right)\Pi_G,\qquad \Pi_G:=\frac{1}{|G|}\sum_{g\in G}S_g^{\mathrm r}.
\label{eq:rough-smooth-projector-state}
\end{equation}
The normalization follows because the $|G|^L$ flat configurations form $|G|^{L-1}$ orbits under simultaneous left multiplication, each contributing one invariant state.

At the fixed point, the same bRDM can equivalently be generated from the pure group-based cluster state by dephasing the horizontal qudits:
\begin{equation}
\rho_{\mathrm I}=\mathcal D_h\!\left[\ketbra{C_G}{C_G}\right].
\label{eq:rough-smooth-nonabelian-state}
\end{equation}
The channel \(\mathcal D_h\) removes the local \(P_i^X\) constraints while preserving the \(P_i^Z\) constraints and hence the strong \(\Rep(G)\) symmetry \(S_\Gamma\). Moreover, \(S_g^{\mathrm r}\) acts only on the vertical qudits and is therefore preserved by \(\mathcal D_h\). Consequently,
\begin{equation}
S_\Gamma\rho_{\mathrm I}=d_\Gamma\rho_{\mathrm I},\qquad S_g^{\mathrm r}\rho_{\mathrm I}=\rho_{\mathrm I},
\label{eq:rough-smooth-strong-symmetries}
\end{equation}
together with the corresponding right-action relations. Thus, both \(\Rep(G)\) and \(G\) are strong symmetries of \(\rho_{\mathrm I}\), although only the former follows directly from the local constraints that survive the partial trace.

We next examine whether the strong \(G\) symmetry exhibits strong-to-weak spontaneous symmetry breaking. On a vertical qudit \(i\), the matrix-valued operator \(Z_i^\Gamma\) transforms under \(S_g^{\mathrm r}\) as
\begin{equation}
S_g^{\mathrm r}Z_i^\Gamma\left(S_g^{\mathrm r}\right)^\dagger=\Gamma(g^{-1})Z_i^\Gamma.
\label{eq:local-G-charge}
\end{equation}
For each fixed $\beta$, the operators $\{Z_{i,\alpha\beta}^\Gamma\}_{\alpha=1}^{d_\Gamma}$ form a charged multiplet under the adjoint action in Eq.~\eqref{eq:local-G-charge}. For a nontrivial irrep $\Gamma$, these operators carry nontrivial $G$ charge; when $d_\Gamma>1$, the symmetry mixes their components. Pairing them with their Hermitian conjugates at $j$ and contracting the representation indices gives a charge-neutral bilocal operator:
\begin{align}
Q_\Gamma(i,j)&:=\frac{1}{d_\Gamma}\Tr\!\left[Z_i^\Gamma\left(Z_j^\Gamma\right)^\dagger\right]\nonumber\\
&=\frac{1}{d_\Gamma}\sum_{\alpha,\beta=1}^{d_\Gamma}Z_{i,\alpha\beta}^\Gamma\left(Z_{j,\alpha\beta}^\Gamma\right)^\dagger.
\label{eq:nonAbelianGpair}
\end{align}
Here the trace contracts the representation indices. Equation~\eqref{eq:local-G-charge}, together with cyclicity of this trace, gives
\begin{equation}
S_g^{\mathrm r}Q_\Gamma(i,j)\left(S_g^{\mathrm r}\right)^\dagger=Q_\Gamma(i,j).
\end{equation}
Thus, \(Q_\Gamma(i,j)\) is globally neutral, while its two endpoints carry conjugate nontrivial \(G\) charges. In the group basis, it acts diagonally as
\begin{equation}
Q_\Gamma(i,j)\ket{g_i,g_j}=\frac{\chi_\Gamma(g_i g_j^{-1})}{d_\Gamma}\ket{g_i,g_j},
\label{eq:G-pair-group-basis}
\end{equation}
where \(\chi_\Gamma(g)=\Tr[\Gamma(g)]\).

Now we consider the linear and fidelity correlation of $Q_\Gamma$ in the mixed state $\rho_{\mathrm I}$. Let $\boldsymbol h=(h_1,\ldots,h_L)$ denote the group configuration of the horizontal qudits. The retained flatness constraints impose $h_a=g_a^{-1}g_{a+1}$, where $g_a$ labels the vertical qudit in cell $a$ and $g_{L+1}=g_1$. Thus the allowed horizontal configurations satisfy $h_1\cdots h_L=1_G$. Horizontal dephasing removes coherence between different $\boldsymbol h$. For a fixed $\boldsymbol h$, however, the vertical variables remain undetermined up to a common left multiplication, $g_a\mapsto kg_a$, and the coherence among these configurations survives. Let $\ket{\Psi_{\boldsymbol h}}$ denote their normalized equal-weight superposition, including the fixed horizontal record. There are $|G|^{L-1}$ allowed horizontal configurations, and
\begin{equation}
\rho_{\mathrm I}
=\frac{1}{|G|^{L-1}}\sum_{\boldsymbol h}
\ketbra{\Psi_{\boldsymbol h}}{\Psi_{\boldsymbol h}}.
\end{equation}
States with different $\boldsymbol h$ are orthogonal.

To evaluate the correlators, consider the action of $Q_\Gamma(i,j)$ on one such state. Under common left multiplication, the relative element $u=g_i g_j^{-1}$ transforms as $u\mapsto kuk^{-1}$. Its character is unchanged, so every configuration in $\ket{\Psi_{\boldsymbol h}}$ has the same $Q_\Gamma(i,j)$ eigenvalue:
\begin{equation}
Q_\Gamma(i,j)\ket{\Psi_{\boldsymbol h}}
=\frac{\chi_\Gamma(u_{\boldsymbol h})}{d_\Gamma}
\ket{\Psi_{\boldsymbol h}},
\end{equation}
where $u_{\boldsymbol h}$ is evaluated using any representative vertical configuration compatible with $\boldsymbol h$. Thus $\rho_{\mathrm I}$ and $Q_\Gamma(i,j)$ are diagonal in the same basis on the support of $\rho_{\mathrm I}$.

The ordinary correlator is the average of these eigenvalues. Each horizontal configuration corresponds to $|G|$ vertical configurations, all with the same character value. Averaging over $\boldsymbol h$ is therefore equivalent to averaging over all vertical configurations with equal weight. For distinct sites $i$ and $j$, the relative element $g_i g_j^{-1}$ is then uniformly distributed over $G$. Character orthogonality gives, for every nontrivial irrep $\Gamma$,
\begin{equation}
\begin{aligned}
\Tr\!\left[\rho_{\mathrm I}Q_\Gamma(i,j)\right]
&=\frac{1}{|G|^{L-1} d_\Gamma}
\sum_{\boldsymbol h}\chi_\Gamma(u_{\boldsymbol h})\\
&=\frac{1}{|G|d_\Gamma}
\sum_{u\in G}\chi_\Gamma(u)=0.
\end{aligned}
\label{eq:G-linear-correlator}
\end{equation}

We define the fidelity correlator by
\begin{equation}
F_\Gamma^{(G)}(i,j)
:=\left\lVert
\sqrt{\rho_{\mathrm I}}\,Q_\Gamma(i,j)
\sqrt{\rho_{\mathrm I}}
\right\rVert_1^2.
\label{eq:nonAbelianGfidelity}
\end{equation}
In the orbit basis, the operator inside the trace norm has eigenvalues $\chi_\Gamma(u_{\boldsymbol h})/(|G|^{L-1} d_\Gamma)$. Its singular values are the absolute values of these eigenvalues, so
\begin{equation}
\begin{aligned}
F_\Gamma^{(G)}(i,j)
&=\left[
\frac{1}{|G|^{L-1} d_\Gamma}
\sum_{\boldsymbol h}
\left|\chi_\Gamma(u_{\boldsymbol h})\right|
\right]^2\\
&=\left[
\frac{1}{|G|d_\Gamma}
\sum_{u\in G}\left|\chi_\Gamma(u)\right|
\right]^2>0.
\end{aligned}
\label{eq:G-SWSSB}
\end{equation}
The character values cancel in the ordinary correlator, while their absolute values add in the fidelity correlator. The latter is strictly positive because $\chi_\Gamma(1_G)=d_\Gamma$, and its value is independent of the separation between the two sites.

For a one-dimensional irrep, $Q_\Gamma(i,j)$ is unitary, and Eq.~\eqref{eq:nonAbelianGfidelity} equals the squared Uhlmann fidelity between $\rho_{\mathrm I}$ and $Q_\Gamma(i,j)\rho_{\mathrm I}Q_\Gamma(i,j)^\dagger$. For higher-dimensional irreps, we use the same expression without normalizing the transformed state. At this fixed point, character orthogonality gives $\Tr[Q_\Gamma(i,j)\rho_{\mathrm I}Q_\Gamma(i,j)^\dagger]=d_\Gamma^{-2}$. Normalizing that state therefore multiplies the fidelity by $d_\Gamma^2$ and leaves the long-distance diagnosis unchanged.

Together with the strong $G$ constraint on $\rho_{\mathrm I}$, the vanishing ordinary correlator and nonzero long-distance fidelity correlator establish the fixed-point $G$-SWSSB diagnostic. The state also retains strong $\Rep(G)$ symmetry and the $Z$-type string order derived above.

\subsubsection{Rough--rough boundaries: fixed connecting holonomy}
\label{sec:nonabelian-rough-rough-fixed}

With two rough boundaries, the quantum double model has a degenerate topological ground space. We choose a holonomy basis \(\{\ket{\phi_{\gamma=h}}:h\in G\}\), where \(h\) labels the group-valued holonomy along a string \(\gamma\) connecting the two rough boundaries. Within this ground space, the boundary action \(S_g^{\mathrm r}\) acts as a transversal logical operator that permutes the holonomy sectors \cite{KobayashiZhuHsin2025,huang2026hybridlatticesurgerynonclifford,Ellison_2026}. A ground state with definite holonomy is therefore not invariant under \(S_g^{\mathrm r}\). 

For any fixed $h$, tracing out $\mathsf T$ removes coherence between the retained flat configurations and gives the uniform mixture
\begin{equation}
\rho_{\mathrm{II}}:=\Tr_{\mathsf T}\!\left[\ketbra{\phi_{\gamma=h}}{\phi_{\gamma=h}}\right]=\frac{1}{|G|^L}\prod_{i=1}^{L}P_i^Z.
\label{eq:rough-fixed-projector-state}
\end{equation}
The result is independent of $h$: the connecting holonomy cannot be distinguished within the retained strip. The same mixture is obtained by dephasing the vertical qudits of the pure cluster state,
\begin{equation}
\rho_{\mathrm{II}}=\mathcal D_v\!\left[\ketbra{C_G}{C_G}\right].
\label{eq:rough-nonabelian-state-I}
\end{equation}
Since \(S_g^{\mathrm r}\) permutes the parent holonomy sectors while all of them have the same reduced density matrix, one has
\begin{equation}
S_g^{\mathrm r}\rho_{\mathrm{II}}\left(S_g^{\mathrm r}\right)^\dagger=\rho_{\mathrm{II}},
\label{eq:rough-rough-weak-G}
\end{equation}
but, in general, \(S_g^{\mathrm r}\rho_{\mathrm{II}}\neq\rho_{\mathrm{II}}\). Thus, \(G\) is realized only as a weak symmetry. The surviving \(P_i^Z\) constraints continue to enforce the strong \(\Rep(G)\) symmetry,
\begin{equation}
S_\Gamma\rho_{\mathrm{II}}=d_\Gamma\rho_{\mathrm{II}},
\end{equation}
together with the corresponding right-action relation. Thus, \(\rho_{\mathrm{II}}\) has a strong \(\Rep(G)\) symmetry and only a weak \(G\) symmetry.

\subsubsection{Rough--rough boundaries: invariant logical superposition}
\label{sec:nonabelian-rough-rough-invariant}

Alternatively, consider the coherent orbit state
\begin{equation}
\ket{\psi_c}:=\frac{1}{\sqrt{|G|}}\sum_{h\in G}\ket{\phi_{\gamma=h}}.
\label{eq:psiC1d}
\end{equation}
Because \(S_g^{\mathrm r}\) permutes the holonomy basis, this equal-weight superposition is invariant:
\begin{equation}
\left(S_g^{\mathrm r}\otimes\mathbb I_{\mathsf T}\right)\ket{\psi_c}=\ket{\psi_c}.
\label{eq:rough-rough-invariant-parent}
\end{equation}
The three rough-boundary reductions can be derived directly from the partial trace in the group basis. Since all winding holonomies are trivial, we parametrize each link variable as $x_r^{-1}x_s$, fixing the vertex potential on the retained rough boundary to $1_G$. Orienting $\gamma$ toward the distant rough boundary, its endpoint potential is then $h$. Two configurations contribute to the partial trace only if their link variables agree throughout $\mathsf T$, which requires $x'_r x_r^{-1}=x'_s x_s^{-1}$ on every discarded link. By connectivity, the two sets of vertex potentials must therefore differ by a common left multiplication $x'_r=kx_r$, with $k=h'h^{-1}$. Each discarded configuration in the bra uniquely determines its counterpart in the ket. Since the remaining vertex potentials are freely summed with equal amplitudes, all $|G|^L$ retained flat configurations contribute equally. Writing $\ket{\phi_h}:=\ket{\phi_{\gamma=h}}$, we obtain
\begin{equation*}
\Tr_{\mathsf T}\!\left[\ketbra{\phi_{h'}}{\phi_h}\right]=\frac{1}{|G|^L}S_{h'h^{-1}}^{\mathrm r}\prod_i P_i^Z.
\end{equation*}

Setting $h'=h$ immediately recovers Eq.~\eqref{eq:rough-fixed-projector-state}. For a smooth distant boundary, the common left multiplication $k$ is unrestricted, and summing over $k\in G$ reproduces Eq.~\eqref{eq:rough-smooth-projector-state}. The same argument applies to the two-dimensional rough boundary considered in Sec.~\ref{sec:2d}, with $L$, $S_k^{\mathrm r}$, and $\prod_i P_i^Z$ replaced by $N$, $A_k$, and $\mathcal P_Z$, respectively. For the coherent superposition in Eq.~\eqref{eq:psiC1d}, each relative group element $k=h'h^{-1}$ occurs for exactly $|G|$ ordered pairs $(h',h)$, canceling the normalization factor $1/|G|$ and giving
\begin{equation}
\Tr_{\mathsf T}\!\left[\ketbra{\psi_c}{\psi_c}\right]=\rho_{\mathrm I}=\mathcal D_h\!\left[\ketbra{C_G}{C_G}\right],
\label{eq:rough-nonabelian-state-II}
\end{equation}
which is identical to the rough--smooth bRDM in Eq.~\eqref{eq:rough-smooth-nonabelian-state}. In contrast to the definite-holonomy state, the coherent superposition retains the off-diagonal contributions between holonomy sectors that enforce
\begin{equation}
S_g^{\mathrm r}\rho_{\mathrm I}=\rho_{\mathrm I},\qquad \rho_{\mathrm I}\left(S_g^{\mathrm r}\right)^\dagger=\rho_{\mathrm I}.
\label{eq:rough-rough-strong-G}
\end{equation}
The \(P_i^Z\) constraints also survive, so \(\Rep(G)\) remains strong. Since the resulting density matrix is exactly the same as in the rough--smooth reduction, the linear and fidelity-based correlators derived in Eqs.~\eqref{eq:G-linear-correlator}--\eqref{eq:G-SWSSB} apply without modification. The invariant rough--rough state therefore has strong \(G\) and \(\Rep(G)\) symmetries, surviving \(Z\)-type string order, and \(G\)-SWSSB.

\subsection{Smooth retained boundary}
\label{sec:nonabelian-smooth}

At a smooth retained boundary, the pattern of surviving local constraints is reversed. The $P_i^X$ projectors are supported entirely within the retained strip and continue to constrain the reduced state, whereas the $P_i^Z$ projectors cross the entanglement cut and no longer impose individual local flatness constraints. 

The product of the surviving \(g\)-resolved \(P_i^X\) constraints around the periodic boundary gives precisely the boundary-adapted magnetic symmetry
\begin{equation}
S_g^{\mathrm s}=\widetilde S_g,
\end{equation}
defined in Eq.~\eqref{eq:boundary-adapted-G}. It therefore satisfies
\begin{equation}
S_g^{\mathrm s}\rho=\rho,\qquad \rho\left(S_g^{\mathrm s}\right)^\dagger=\rho
\label{eq:smooth-strong-G}
\end{equation}
for every smooth-boundary bRDM considered below. The strong constraint here follows directly from the surviving local vertex transformations, unlike the rough-boundary action $S_g^{\mathrm r}$, whose strong or weak realization depends on the global sector. As discussed in Sec.~\ref{sec:slab_general}, realizing the alternative unit-width action $S_g$ as a symmetry of the finite-width slab generally requires additional bulk support. We therefore use $S_g^{\mathrm s}=\widetilde S_g$ for the smooth-boundary reductions below. 

It is easy to see that the \(\widetilde S_g\)-resolved \(X\)-type string order parameter \(\hat S_{X,\widetilde S}^{(i,j)}(g)\) remains fixed at unity at arbitrary separation, while the \(Z\)-type string order parameter \(\hat S_Z^{(i,j)}(\Gamma)\) is no longer enforced by the bRDM.

As in the rough-boundary case, we seek local decoherence channels that reproduce the boundary reduced density matrices from the pure cluster state. The local flatness constraints can be removed while preserving all $P_i^X$ constraints by averaging over suitable group actions. On a vertical qudit, the vertex transformations in Eq.~\eqref{eq:width-one-X-projector} act through $\lx^g$. We therefore average over the commuting left-regular action:
\begin{equation}
\widetilde{\mathcal N}_i[\rho]:=\frac{1}{|G|}\sum_{k\in G}\vx_i^k\rho\left(\vx_i^k\right)^\dagger,
\qquad i\in\mathsf V.
\label{eq:local-X-dephasing}
\end{equation}
The corresponding channel on the vertical sublattice is
\begin{equation}
\widetilde{\mathcal D}_v:=\mathop{\circ}_{i\in\mathsf V}\widetilde{\mathcal N}_i.
\label{eq:Xdecoherence1d}
\end{equation}
Every Kraus operator commutes with the vertex transformations and hence preserves the $P_i^X$ constraints. It changes the adjacent plaquette holonomies, but leaves the winding Wilson operators $S_\Gamma$ unchanged because they act only on horizontal qudits. Thus, when applied to $\ket{C_G}$, $\widetilde{\mathcal D}_v$ removes the local flatness constraints while retaining the strong electric symmetry.

To also remove the global electric constraint without disturbing the vertex constraints, we use a controlled action on each vertical--horizontal pair:
\begin{equation}
U_i^k\ket{a,h}_{v_i,h_i}:=\ket{a,a^{-1}ka\,h}_{v_i,h_i}.
\label{eq:controlled-horizontal-X}
\end{equation}
The vertical qudit supplies the local group frame for the transformation of the horizontal qudit. In particular, the vertex-invariant plaquette variable $t_i:=a_i h_i a_{i+1}^{-1}$ transforms as $t_i\mapsto kt_i$, while all other $t_j$ remain unchanged. Consequently, $U_i^k$ commutes with every vertex transformation, although it can change the winding holonomy. We define
\begin{equation}
\widetilde{\mathcal M}_i[\rho]:=\frac{1}{|G|}\sum_{k\in G}U_i^k\rho\left(U_i^k\right)^\dagger,
\label{eq:controlled-X-channel}
\end{equation}
and
\begin{equation}
\widetilde{\mathcal D}_h:=\mathop{\circ}_{i=1}^{L}\widetilde{\mathcal M}_i.
\label{eq:horizontal-X-decoherence}
\end{equation}
Here the subscript $h$ indicates that the channel changes the horizontal group variables; for non-Abelian $G$, its Kraus operators also depend on the adjacent vertical qudits. For Abelian $G$, this dependence disappears and $U_i^k=\vx_{h_i}^k$. Both $\widetilde{\mathcal D}_v$ and $\widetilde{\mathcal D}_h$ preserve the local $P_i^X$ constraints, but only the former retains the trivial winding-holonomy constraint of the pure cluster state.

\subsubsection{Smooth--rough boundaries}
\label{sec:nonabelian-smooth-rough}

With a smooth retained boundary and a rough distant boundary, the slab has a unique fixed-point ground state, denoted by $\ket{\psi_{\mathrm{sr}}}$. Retaining the boundary strip and tracing out its complement $\mathsf T$ gives
\begin{equation}
\widetilde\rho_{\mathrm I}:=\Tr_{\mathsf T}\!\left[\ketbra{\psi_{\mathrm{sr}}}{\psi_{\mathrm{sr}}}\right].
\label{eq:smooth-rough-bRDM}
\end{equation}
The local $P_i^X$ projectors lie entirely within the retained strip and survive the trace, whereas the neighboring $P_i^Z$ projectors cross the cut and no longer impose local flatness constraints on the reduced state. A global constraint nevertheless remains: bulk flatness identifies the conjugacy class of the retained winding holonomy with that at the distant rough boundary, where it is fixed to the identity. The corresponding projector is
\begin{equation}
\Pi_{\mathrm e}:=\frac{1}{|G|}\sum_{\Gamma\in\Rep(G)}d_\Gamma S_\Gamma.
\label{eq:electric-vacuum-projector}
\end{equation}
By the regular-character identity, $\Pi_{\mathrm e}$ projects onto identity winding holonomy.

At the fixed point, tracing the group-basis wavefunction gives the uniform mixture within the surviving constraint subspace:
\begin{equation}
\widetilde\rho_{\mathrm I}
=\frac{1}{|G|^{L-1}}\left(\prod_{i=1}^{L}P_i^X\right)\Pi_{\mathrm e}.
\label{eq:smooth-rough-projector-state}
\end{equation}
Here $L$ is the number of boundary unit cells. To make the normalization explicit, write $a_i$ and $h_i$ for the group-basis labels of the vertical and horizontal qudits, respectively, and define $t_i:=a_i h_i a_{i+1}^{-1}$, with $a_{L+1}=a_1$. The variables $t_i$ are invariant under the retained vertex transformations. Each configuration $\boldsymbol t$ labels a normalized state
\begin{equation}
\ket{\boldsymbol t}_X:=\frac{1}{|G|^{L/2}}\sum_{\boldsymbol a\in G^L}\ket{\{a_i\};\{a_i^{-1}t_i a_{i+1}\}}.
\label{eq:vertex-invariant-basis}
\end{equation}
These states form an orthonormal basis of the subspace selected by $\prod_iP_i^X$. The additional projector $\Pi_{\mathrm e}$ restricts their labels to $t_1\cdots t_L=1_G$, leaving $|G|^{L-1}$ states and fixing the normalization in Eq.~\eqref{eq:smooth-rough-projector-state}.

The local vertex constraints enforce the strong magnetic symmetry $S_g^{\mathrm s}=\widetilde S_g$, while $\Pi_{\mathrm e}$ enforces the strong electric symmetry:
\begin{equation}
S_g^{\mathrm s}\widetilde\rho_{\mathrm I}=\widetilde\rho_{\mathrm I},
\qquad
S_\Gamma\widetilde\rho_{\mathrm I}=d_\Gamma\widetilde\rho_{\mathrm I},
\label{eq:smooth-rough-strong-symmetries}
\end{equation}
together with the corresponding right-action relations. Thus, both symmetries remain strong, although only the magnetic symmetry follows from the surviving local constraints.

These local constraints also preserve the $\widetilde S_g$-resolved string order parameter. Since $\hat S_{X,\widetilde S}^{(i,j)}(g)$ is the product of the vertex transformations over the interval, it acts as the identity on the support of $\widetilde\rho_{\mathrm I}$:
\begin{equation}
\Tr\!\left[\widetilde\rho_{\mathrm I}\hat S_{X,\widetilde S}^{(i,j)}(g)\right]=1.
\label{eq:smooth-surviving-X-string}
\end{equation}
The surviving string has the same endpoint dressing as in the pure cluster state. Its unit expectation value follows from the $P_i^X$ constraints alone and does not require $\Pi_{\mathrm e}$; it therefore persists in both smooth-boundary reduced states considered below.

The same density matrix is generated by the vertical-qudit channel in Eq.~\eqref{eq:Xdecoherence1d}:
\begin{equation}
\widetilde\rho_{\mathrm I}
=\widetilde{\mathcal D}_v\!\left[\ketbra{C_G}{C_G}\right].
\label{eq:smooth-rough-channel}
\end{equation}
Starting from $t_i=1_G$, the independent left actions labelled by $k_i$ produce $t_i=k_i k_{i+1}^{-1}$, with $k_{L+1}=k_1$. Their ordered product remains $1_G$, and every configuration satisfying this condition is generated by exactly $|G|$ choices of $\{k_i\}$. Averaging over the $|G|^L$ Kraus operators therefore gives the weight $|G|^{-(L-1)}$ in Eq.~\eqref{eq:smooth-rough-projector-state}.

We next examine correlations of flux defects detected by the electric symmetry. The controlled operator $U_i^g$ in Eq.~\eqref{eq:controlled-horizontal-X} commutes with every vertex transformation but changes $t_i$ to $gt_i$. Acting on the trivial winding sector, it produces a winding holonomy conjugate to $g$, and hence
\begin{equation}
S_\Gamma U_i^g\widetilde\rho_{\mathrm I}
=\chi_\Gamma(g)U_i^g\widetilde\rho_{\mathrm I}.
\label{eq:smooth-local-electric-defect}
\end{equation}
For $g\neq1_G$, at least one irreducible character differs from $d_\Gamma$. The operator therefore creates a flux defect carrying a nontrivial response under $\Rep(G)$, without violating any local vertex constraint.

For two well-separated positions $x$ and $y$, define
\begin{equation}
\mathcal U_g(x,y):=U_x^g\left(U_y^g\right)^\dagger.
\label{eq:RepG-bilocal}
\end{equation}
These two local operations need not preserve the winding constraint for non-Abelian $G$. Let $u:=t_x t_{x+1}\cdots t_{y-1}$ be the ordered product along the positively oriented interval from $x$ to $y$. Since the initial winding holonomy is trivial, the transformed winding holonomy, based at $x$, is
\begin{equation}
gug^{-1}u^{-1}.
\label{eq:electric-pair-holonomy}
\end{equation}
The resulting configuration remains in the support of $\widetilde\rho_{\mathrm I}$ precisely when $u$ commutes with $g$.

For distinct $x$ and $y$, the interval variable $u$ is uniformly distributed over $G$ in Eq.~\eqref{eq:smooth-rough-projector-state}. The fraction of configurations satisfying this condition is $|\mathrm{Cent}_G(g)|/|G|$, where
\begin{equation}
\mathrm{Cent}_G(g):=\{u\in G:ug=gu\}.
\label{eq:group-centralizer}
\end{equation}
After projection onto the support of $\widetilde\rho_{\mathrm I}$, the bilocal operator permutes this subset and annihilates the remaining basis states. Because $\widetilde\rho_{\mathrm I}$ is uniform on its support, the trace norm counts precisely this fraction. With the squared-fidelity convention used here,
\begin{align}
F_g^{(\Rep(G))}(x,y)
&:=\left\|\sqrt{\widetilde\rho_{\mathrm I}}\,
\mathcal U_g(x,y)\sqrt{\widetilde\rho_{\mathrm I}}\right\|_1^2
\nonumber\\
&=\left(\frac{|\mathrm{Cent}_G(g)|}{|G|}\right)^2>0.
\label{eq:RepG-fidelity1d}
\end{align}
For every $g\in G$, the centralizer contains at least the identity element, so the fidelity is strictly positive. The restriction is on the interval holonomy $u$, not on the choice of $g$: only configurations with $u\in\mathrm{Cent}_G(g)$ contribute, and they occur with a nonzero fraction in the uniform mixture. If $g$ belongs to the center of $G$, every configuration contributes and the fidelity equals unity; otherwise, it lies strictly between zero and one. In particular, the fidelity remains nonzero at arbitrary separation for every nontrivial $g$, including noncentral elements of a non-Abelian group.

By contrast, for $g\neq1_G$, the transformation $t_x\mapsto gt_x$ has no fixed configurations in the orthonormal vertex-invariant basis. The linear correlator therefore vanishes:
\begin{equation}
\Tr\!\left[\widetilde\rho_{\mathrm I}\mathcal U_g(x,y)\right]=0.
\label{eq:RepG-linear1d}
\end{equation}
For noncentral $g$, the two flux defects need not fuse to the vacuum. The fidelity correlator in Eq.~\eqref{eq:RepG-fidelity1d} picks out the contribution from the vacuum fusion channel, corresponding to configurations for which the total winding holonomy remains trivial. This contribution remains finite at arbitrarily large separations.

The coexistence of vanishing linear order and nonvanishing fidelity order diagnoses \(\Rep(G)\)-SWSSB. Therefore, \(\widetilde\rho_{\mathrm I}\) has strong \(G\) and \(\Rep(G)\) symmetries, surviving \(X\)-type string order, and \(\Rep(G)\)-SWSSB.

\subsubsection{Smooth--smooth boundaries: trivial winding holonomy}
\label{sec:nonabelian-smooth-wilson-vacuum}

Replacing the distant rough boundary by a smooth boundary leaves the local $P_i^X$ constraints near the retained boundary unchanged, but allows different winding-holonomy sectors. For non-Abelian $G$, gauge transformations conjugate the winding holonomy, so the ground-state basis is labelled by conjugacy classes rather than individual group elements. We denote the normalized basis states by $\ket{\phi_C}$, where $C$ is a conjugacy class of $G$. The winding Wilson operators act as
\begin{equation}
S_\Gamma\ket{\phi_C}=\chi_\Gamma(C)\ket{\phi_C},
\label{eq:wilson-action-holonomy}
\end{equation}
where $\chi_\Gamma(C)$ denotes the common value of the character on $C$. The reduced state therefore depends on the chosen parent state. We first consider the identity-holonomy sector and then turn to a superposition of sectors.

The Wilson-loop vacuum is the state
\begin{equation}
\ket{\phi_{\mathrm W}}:=\ket{\phi_{\{1_G\}}},
\label{eq:wilson-vacuum}
\end{equation}
which satisfies
\begin{equation}
S_\Gamma\ket{\phi_{\mathrm W}}=d_\Gamma\ket{\phi_{\mathrm W}},
\qquad \Gamma\in\Rep(G).
\label{eq:wilson-vacuum-sector}
\end{equation}
Unlike the smooth--rough slab, where the boundary conditions enforce identity winding holonomy, the smooth--smooth slab acquires this constraint through the choice of its logical state.

Tracing out $\mathsf T$ preserves the local vertex constraints and the identity winding-holonomy constraint. At the fixed point, the trace gives equal weight to the $|G|^{L-1}$ vertex-invariant states satisfying the latter constraint, yielding
\begin{align}
\Tr_{\mathsf T}\!\left[\ketbra{\phi_{\mathrm W}}{\phi_{\mathrm W}}\right]
&=\frac{1}{|G|^{L-1}}\left(\prod_{i=1}^{L}P_i^X\right)\Pi_{\mathrm e}=\widetilde\rho_{\mathrm I}.
\label{eq:smooth-nonabelian-state-I}
\end{align}
The reduced density matrix is therefore identical to the smooth--rough result in Eq.~\eqref{eq:smooth-rough-projector-state}, despite the different ground-state structures of the two parent slabs. In particular, it has strong $S_g^{\mathrm s}=\widetilde S_g$ and $S_\Gamma$ symmetries and admits the same channel representation in Eq.~\eqref{eq:smooth-rough-channel}.

The surviving $X$-type string order and the electric-sector correlators consequently follow from the preceding subsection. The $\widetilde S_g$-resolved string retains unit expectation value as in Eq.~\eqref{eq:smooth-surviving-X-string}, while the flux-defect probe $\mathcal U_g(x,y)$ has a vanishing linear correlator and a nonzero, separation-independent fidelity given by Eqs.~\eqref{eq:RepG-linear1d} and \eqref{eq:RepG-fidelity1d}. Thus, selecting the Wilson-loop vacuum reproduces strong \(G\) and \(\Rep(G)\) symmetries, surviving \(X\)-type string order, and \(\Rep(G)\)-SWSSB.

\subsubsection{Smooth--smooth boundaries: winding-sector superposition}
\label{sec:nonabelian-smooth-fixed}
We next consider a superposition of winding-holonomy sectors. For non-Abelian $G$, the gauge-invariant sectors are labelled by conjugacy classes $C\subset G$, rather than individual group elements. Let $\ket{\phi_C}$ denote the normalized ground state in sector $C$. The parent state with equal amplitudes for all flat group-basis configurations is
\begin{equation}
\ket{\widetilde\phi_{\mathrm{sup}}}:=\sum_C\sqrt{\frac{|C|}{|G|}}\ket{\phi_C}.
\label{eq:smooth-holonomy-superposition}
\end{equation}
The factors $\sqrt{|C|/|G|}$ account for the different numbers of configurations in each conjugacy class. 

To evaluate the partial trace explicitly, recall the vertex-invariant variables $t_i=a_i h_i a_{i+1}^{-1}$ introduced in Eq.~\eqref{eq:vertex-invariant-basis}. By bulk flatness, each $t_i$ coincides with the group element on the parallel horizontal link in the first discarded row. Consequently, distinct configurations $\boldsymbol t$ leave orthogonal records in $\mathsf T$, while averaging over the retained vertex transformations at fixed $\boldsymbol t$ produces the normalized state $\ket{\boldsymbol t}_X$. Within a fixed winding sector $C$, any two configurations satisfying $t_1\cdots t_L\in C$ are related by vertex transformations on the first discarded row, since one can set all but one link to $1_G$ by a gauge transformation, leaving the total holonomy defined up to conjugation. These transformations establish a bijection between the corresponding bulk configurations, ensuring equal weights in the fixed-point wavefunction. Since the first $L-1$ link variables can be chosen freely and the total holonomy takes $|C|$ possible values, we obtain
\begin{equation}
\Tr_{\mathsf T}\!\left[\ketbra{\phi_C}{\phi_C}\right]=\frac{1}{|G|^{L-1}|C|}\sum_{t_1\cdots t_L\in C}\ket{\boldsymbol t}_X\,{}_X\!\bra{\boldsymbol t}.
\label{eq:smooth-class-bRDM}
\end{equation}

For a rough distant boundary, the winding holonomy is constrained to $1_G$, and the same argument with $C=\{1_G\}$ reproduces Eq.~\eqref{eq:smooth-rough-projector-state}. Moreover, distinct winding sectors correspond to disjoint sets of configurations in $\mathsf T$, implying
\begin{equation}
\operatorname{Tr}_{\mathsf T}\!\left[
|\phi_C\rangle\langle\phi_D|
\right]=0,
\qquad C\neq D.
\end{equation}
The boundary state is therefore an incoherent mixture of the reduced states in Eq.~\eqref{eq:smooth-class-bRDM}, with probabilities $|C|/|G|$. The factor $|C|$ in the sector probability cancels the corresponding factor in the normalization of each sector, assigning the same weight $|G|^{-L}$ to every configuration $\boldsymbol t$. Using the completeness of the vertex-invariant basis, we obtain
\begin{equation}
\widetilde\rho_{\mathrm{II}}:=\Tr_{\mathsf T}\ketbra{\widetilde\phi_{\mathrm{sup}}}{\widetilde\phi_{\mathrm{sup}}}=\frac{1}{|G|^L}\prod_{i=1}^L P_i^X.
\label{eq:smooth-nonabelian-state-II}
\end{equation}
Here $L$ is the number of boundary unit cells. This state is also obtained from the pure cluster state by the controlled local decoherence channel,
\begin{equation}
\widetilde\rho_{\mathrm{II}}=\widetilde{\mathcal D}_h\!\left[\ketbra{C_G}{C_G}\right].
\end{equation}

The surviving vertex constraints enforce strong $G$ symmetry generated by $\widetilde S_g$,
\begin{equation}
\widetilde S_g\widetilde\rho_{\mathrm{II}}=\widetilde\rho_{\mathrm{II}}=\widetilde\rho_{\mathrm{II}}\widetilde S_g^\dagger.
\end{equation}
The electric symmetry distinguishes the winding sectors through $S_\Gamma\ket{\phi_C}=\chi_\Gamma(C)\ket{\phi_C}$. Their incoherent mixture has no common Wilson-loop eigenvalue, but commutes with every $S_\Gamma$. Motivated by this boundary construction, we define weak $\Rep(G)$ symmetry by the commutation condition $[S_\Gamma,\rho]=0$ for every $\Gamma\in\Rep(G)$.\footnote{The extension of weak symmetry to non-invertible symmetries is not unique, and a uniform convention across different frameworks has not yet been established. Our commutation-based definition differs from the double-sided condition $S_\Gamma\rho S_\Gamma^\dagger=|c_\Gamma|^2\rho$ used in Ref.~\cite{SchaferNamekiTiwariWarmanZhang2025}. For the commuting normal Wilson-loop operators considered here, the latter implies the former, but the converse need not hold: commutation permits incoherent mixtures of sectors with different character magnitudes $|\chi_\Gamma(C)|$, whereas the double-sided condition requires $|\chi_\Gamma(C)|=|c_\Gamma|$ in every occupied sector. The two conditions coincide for unitary symmetry operators. Throughout this work, weak $\Rep(G)$ symmetry refers to the commutation condition.} Because these Wilson-loop operators form a commuting normal family, this condition is equivalent to block diagonality in their joint symmetry sectors. It therefore allows classical uncertainty over symmetry sectors while excluding coherence between distinct sectors. For the boundary state considered here, this gives
\begin{equation}
[S_\Gamma,\widetilde\rho_{\mathrm{II}}]=0,\qquad \Gamma\in\Rep(G).
\label{eq:weak-RepG-symmetry}
\end{equation}
It reduces to the usual weak-symmetry condition for unitary symmetry operators and allows classical uncertainty among distinct symmetry sectors. Thus, the partial trace restores weak electric symmetry by removing coherence between winding sectors, without selecting a definite electric-symmetry eigenvalue.

The same local constraints preserve the $X$-type string order,
\begin{equation}
\left\langle\hat S_{X,\widetilde S}^{(i,j)}(g)\right\rangle_{\widetilde\rho_{\mathrm{II}}}=1,
\end{equation}
at arbitrary separation. Together with the nontrivial electric response of the string endpoints, this characterizes $\widetilde\rho_{\mathrm{II}}$ as a fixed-point realization of mixed-state SPT order with strong $G$ and weak $\Rep(G)$ symmetries under the definition adopted here.

\subsection{Summary of the one-dimensional boundary reductions}
\label{sec:nonabelian-1d-summary}

Table~\ref{tab:nonabelian-boundary-dictionary} summarizes the six parent-state reductions considered above, which yield four distinct bRDMs. The rough--smooth parent and the invariant-orbit rough--rough parent both give $\rho_{\mathrm I}$, while the smooth--rough parent and the Wilson-vacuum smooth--smooth parent both give $\widetilde\rho_{\mathrm I}$. Identical reduced states can therefore arise from parent slabs with different ground-state structures: complementary boundaries have a unique ground state, whereas identical boundaries admit a choice of logical state. The states $\rho_{\mathrm I}$ and $\widetilde\rho_{\mathrm I}$ retain an additional global strong-symmetry constraint and exhibit the corresponding SWSSB diagnostic. In contrast, $\rho_{\mathrm{II}}$ and $\widetilde\rho_{\mathrm{II}}$ have only weak symmetry in the complementary sector, with weak $\Rep(G)$ symmetry understood in the commutation sense of Eq.~\eqref{eq:weak-RepG-symmetry}.

\begin{table*}[ht]
\centering
\renewcommand{\arraystretch}{1.25}
\scriptsize
\begin{tabular*}{\textwidth}{@{\extracolsep{\fill}}lllll}
\hline\hline
Retained $+$ distant boundary & Parent state & Reduced state & Symmetry constraints & Fixed-point phase\\
\hline
rough $+$ smooth & unique ground state & $\rho_{\mathrm I}$ & strong $S_\Gamma$ and $S_g^{\mathrm r}$ & mSPT $+$ $G$-SWSSB\\
rough $+$ rough & definite connecting holonomy $h$ & $\rho_{\mathrm{II}}$ & strong $S_\Gamma$, weak $S_g^{\mathrm r}$ & mSPT\\
rough $+$ rough & connecting holonomy superposition & $\rho_{\mathrm I}$ & strong $S_\Gamma$ and $S_g^{\mathrm r}$ & mSPT $+$ $G$-SWSSB\\
smooth $+$ rough & unique ground state & $\widetilde\rho_{\mathrm I}$ & strong $S_g^{\mathrm s}$ and $S_\Gamma$ & mSPT $+$ $\Rep(G)$-SWSSB\\
smooth $+$ smooth & identity-winding state & $\widetilde\rho_{\mathrm I}$ & strong $S_g^{\mathrm s}$ and $S_\Gamma$ & mSPT $+$ $\Rep(G)$-SWSSB\\
smooth $+$ smooth & winding sector superposition & $\widetilde\rho_{\mathrm{II}}$ & strong $S_g^{\mathrm s}$, weak $S_\Gamma$ & mSPT\\
\hline\hline
\end{tabular*}
\caption{Summary of the six 1D non-Abelian parent states and their boundary reductions. A rough retained boundary preserves the $Z$-type string order and enforces strong $S_\Gamma$, whereas a smooth retained boundary preserves the $X$-type string associated with $\widetilde S_g$ and enforces strong $S_g^{\mathrm s}$. The distant boundary and the initial logical state determine the complementary global constraint. The mSPT entries describe fixed-point string order and endpoint response; SWSSB is diagnosed separately by the linear and fidelity correlators.}
\label{tab:nonabelian-boundary-dictionary}
\end{table*}

The magnetic symmetry has different microscopic realizations at the two retained boundaries:
\begin{equation}
S_g^{\mathrm r}=S_g,\qquad S_g^{\mathrm s}=\widetilde S_g.
\end{equation}
For non-Abelian $G$, these actions are distinct. The boundary-adapted action has a realization as a slab symmetry supported entirely within the retained strip, whereas extending the alternative unit-width symmetry to a finite-width slab generally requires additional bulk support. Table~\ref{tab:nonabelian-boundary-dictionary} refers to the boundary-adapted action in each case. For Abelian $G$, the conjugation factors in $\widetilde S_g$ become trivial, and the two actions agree up to inversion.

These reductions separate the roles of local boundary constraints and global sector information. The retained boundary fixes the surviving projectors and string order, while the distant boundary and the parent logical state determine the remaining global symmetry constraints. For non-Abelian $G$, the electric sector additionally distinguishes a definite Wilson-loop eigenvalue from an incoherent mixture of Wilson sectors. %
Section~\ref{sec:nonabelian-higher-dimensional} extends the boundary-reduction construction to two-dimensional boundary states of three-dimensional quantum doubles.

\section{Two-dimensional boundary states of three-dimensional quantum doubles}
\label{sec:nonabelian-higher-dimensional}
\label{sec:2d}

\subsection{Two-dimensional cluster states from three-dimensional quantum doubles}
\label{sec:slab_2d}

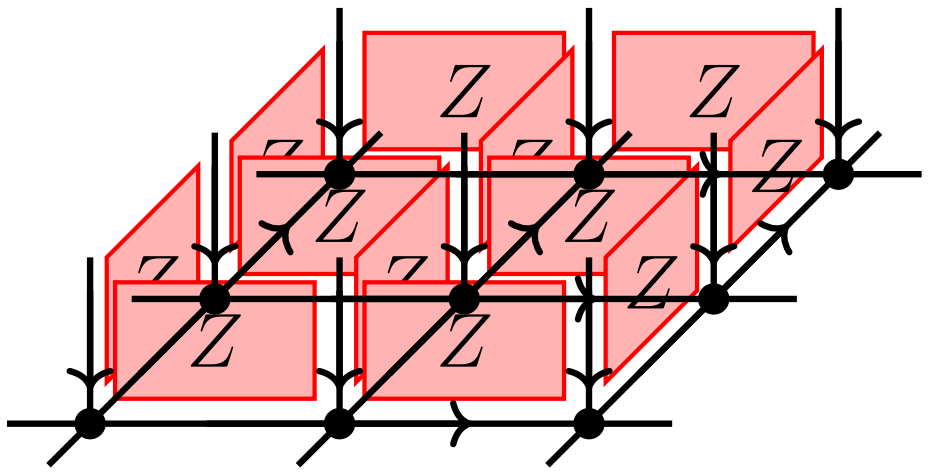
\begin{figure}
\centering
\begin{tikzpicture}[use Hobby shortcut,scale=1.1]
\tikzstyle{sergio}=[rectangle,draw=none]
\begin{scope}[xshift=0.75cm, yshift=0.75cm]
\filldraw[fill=red!30, draw=red, thick] (-1.35,0.85) -- (-0.15,0.85) -- (-0.15,0.15) -- (-1.35,0.15) -- cycle;
\filldraw[fill=red!30, draw=red, thick] (-1.35+1.5,0.85) -- (-0.15+1.5,0.85) -- (-0.15+1.5,0.15) -- (-1.35+1.5,0.15) -- cycle;
\path (-0.75,0.5) node [style=sergio]{\Large$Z$};
\path (0.75,0.5) node [style=sergio]{\Large$Z$};
\end{scope}
\begin{scope}[xshift=-1.5cm]
\filldraw[fill=red!30, draw=red, thick] (0.1,0.95) -- (0.65,1.5) -- (0.65,0.85) -- (0.1,0.3) -- cycle;
\filldraw[fill=red!30, draw=red, thick] (-0.1,0.8) -- (-0.65,0.25) -- (-0.65,-0.5) -- (-0.1,0.05) -- cycle;
\path (0.375,0.8) node [style=sergio]{\Large$Z$};
\path (-0.375,0.1) node [style=sergio]{\Large$Z$};
\end{scope}
\filldraw[fill=red!30, draw=red, thick] (0.1,0.95) -- (0.65,1.5) -- (0.65,0.85) -- (0.1,0.3) -- cycle;
\filldraw[fill=red!30, draw=red, thick] (-1.35,0.85) -- (-0.15,0.85) -- (-0.15,0.15) -- (-1.35,0.15) -- cycle;
\path (0.375,0.8) node [style=sergio]{\Large$Z$};
\filldraw[fill=red!30, draw=red, thick] (-1.35+1.5,0.85) -- (-0.15+1.5,0.85) -- (-0.15+1.5,0.15) -- (-1.35+1.5,0.15) -- cycle;
\filldraw[fill=red!30, draw=red, thick] (-0.1,0.8) -- (-0.65,0.25) -- (-0.65,-0.5) -- (-0.1,0.05) -- cycle;
\path (-0.75,0.5) node [style=sergio]{\Large$Z$};
\path (0.75,0.5) node [style=sergio]{\Large$Z$};
\path (-0.375,0.1) node [style=sergio]{\Large$Z$};
\begin{scope}[xshift=1.5cm]
\filldraw[fill=red!30, draw=red, thick] (0.1,0.95) -- (0.65,1.5) -- (0.65,0.85) -- (0.1,0.3) -- cycle;
\filldraw[fill=red!30, draw=red, thick] (-0.1,0.8) -- (-0.65,0.25) -- (-0.65,-0.5) -- (-0.1,0.05) -- cycle;
\path (0.375,0.8) node [style=sergio]{\Large$Z$};
\path (-0.375,0.1) node [style=sergio]{\Large$Z$};
\end{scope}
\begin{scope}[xshift=-0.75cm, yshift=-0.75cm]
\filldraw[fill=red!30, draw=red, thick] (-1.35,0.85) -- (-0.15,0.85) -- (-0.15,0.15) -- (-1.35,0.15) -- cycle;
\filldraw[fill=red!30, draw=red, thick] (-1.35+1.5,0.85) -- (-0.15+1.5,0.85) -- (-0.15+1.5,0.15) -- (-1.35+1.5,0.15) -- cycle;
\path (-0.75,0.5) node [style=sergio]{\Large$Z$};
\path (0.75,0.5) node [style=sergio]{\Large$Z$};
\end{scope}
\draw[very thick] (-2,0) -- (2,0);
\draw[very thick] (-1.25,0.75) -- (2.75,0.75);
\draw[very thick] (-2.75,-0.75) -- (1.25,-0.75);
\draw[very thick] (-1,-1) -- (1,1);
\draw[very thick] (-2.5,-1) -- (-0.5,1);
\draw[very thick] (0.5,-1) -- (2.5,1);
\draw[very thick] (0,0) -- (0,1);
\draw[very thick] (1.5,0) -- (1.5,1);
\draw[very thick] (-1.5,0) -- (-1.5,1);
\draw[very thick] (0.75,0.75) -- (0.75,1.75);
\draw[very thick] (2.25,0.75) -- (2.25,1.75);
\draw[very thick] (-0.75,0.75) -- (-0.75,1.75);
\draw[very thick] (-0.75,-0.75) -- (-0.75,0.25);
\draw[very thick] (0.75,-0.75) -- (0.75,0.25);
\draw[very thick] (-2.25,-0.75) -- (-2.25,0.25);
\draw[very thick, ->] (-0.8,0) -- (0.8,0);
\draw[very thick, ->] (-0.05,0.75) -- (1.55,0.75);
\draw[very thick, ->] (-1.55,-0.75) -- (0.05,-0.75);
\draw[very thick, ->] (-0.45,-0.45) -- (0.45,0.45);
\draw[very thick, ->] (-1.95,-0.45) -- (-1.05,0.45);
\draw[very thick, ->] (1.05,-0.45) -- (1.95,0.45);
\draw[very thick, ->] (0,0.8) -- (0,0.2);
\draw[very thick, ->] (1.5,0.8) -- (1.5,0.2);
\draw[very thick, ->] (-1.5,0.8) -- (-1.5,0.2);
\draw[very thick, ->] (0.75,1.55) -- (0.75,0.95);
\draw[very thick, ->] (2.25,1.55) -- (2.25,0.95);
\draw[very thick, ->] (-0.75,1.55) -- (-0.75,0.95);
\draw[very thick, ->] (-0.75,0.05) -- (-0.75,-0.55);
\draw[very thick, ->] (0.75,0.05) -- (0.75,-0.55);
\draw[very thick, ->] (-2.25,0.05) -- (-2.25,-0.55);
\filldraw[fill=black, draw=black] (0,0)circle (2.5pt);
\filldraw[fill=black, draw=black] (1.5,0)circle (2.5pt);
\filldraw[fill=black, draw=black] (-1.5,0)circle (2.5pt);
\filldraw[fill=black, draw=black] (0.75,0.75)circle (2.5pt);
\filldraw[fill=black, draw=black] (2.25,0.75)circle (2.5pt);
\filldraw[fill=black, draw=black] (-0.75,0.75)circle (2.5pt);
\filldraw[fill=black, draw=black] (-0.75,-0.75)circle (2.5pt);
\filldraw[fill=black, draw=black] (-2.25,-0.75)circle (2.5pt);
\filldraw[fill=black, draw=black] (0.75,-0.75)circle (2.5pt);
\end{tikzpicture}
\caption{unit-width slab construction of the two-dimensional group-based cluster state from the three-dimensional quantum double. Transverse edges become vertical qudits at the vertices of the effective square lattice, while in-plane edges become horizontal qudits on its edges; together they form the Lieb-lattice geometry. Black dots mark the five-edge vertex projectors, and red plaquettes mark the three-edge flatness projectors. In-plane bonds point in the positive $x$ or $y$ direction, while transverse $z$-bonds point downward. }
\label{fig:2dcluster}
\end{figure}

Now we turn to the 3D quantum double model on a thin slab: place a $G$-valued qudit on every edge, each vertex term/projector averages over all local gauge transformations, while each plaquette term/projector enforces the trivial holonomy, which is equivalent to the no-flux condition. We take a unit width thin slab of the cubic lattice, with an electric-condensing (rough) boundary on one side and a magnetic-condensing (smooth) boundary on the other. After imposing these boundary conditions, each surviving vertex projector acts on five edges: four horizontal edges in the plane and one transverse vertical edge. Each surviving vertical plaquette projector instead acts on two neighboring vertical qudits and the horizontal qudit joining them. These five-edge and three-edge projectors define the two-dimensional group-based cluster state on the Lieb lattice, as illustrated in Fig.~\ref{fig:2dcluster}.

Denote $v_{\mathbf r}$ for the vertical qudit at vertex $\mathbf r$ of the effective square lattice and $h_{\mathbf r,\mu}$ for the horizontal qudit oriented from $\mathbf r$ to $\mathbf r+\hat\mu$, with $\mu=x,y$. The projectors fall into two commuting families:
\begin{align}
\begin{gathered}
P_{\mathbf r}^X=\frac{1}{|G|}\sum_{g\in G}X_{\mathbf r}^g\\
X_{\mathbf r}^g:=\lx_{h_{\mathbf r-\hat x,x}}^g\lx_{h_{\mathbf r-\hat y,y}}^g\lx_{v_{\mathbf r}}^g\vx_{h_{\mathbf r,x}}^g\vx_{h_{\mathbf r,y}}^g
\end{gathered},
\label{eq:2dClusterX}
\end{align}
and
\begin{align}
&P_{\mathbf r,\mu}^Z\ket{\bm g}=\delta\!\left(g_{v_{\mathbf r}}g_{h_{\mathbf r,\mu}}g_{v_{\mathbf r+\hat\mu}}^{-1},1_G\right)\ket{\bm g}\nonumber\\
&=\frac{1}{|G|}\sum_{\Gamma\in\Rep(G)}d_\Gamma\Tr\!\left[Z_{v_{\mathbf r}}^\Gamma Z_{h_{\mathbf r,\mu}}^\Gamma\left(Z_{v_{\mathbf r+\hat\mu}}^\Gamma\right)^{-1}\right]\ket{\bm g}.
\label{eq:2dClusterZ}
\end{align}
In the $X$-type stabilizer $X_{\mathbf r}^g$, we assign an operator $\lx^g$ on the two incoming horizontal qudits and the downward vertical qudit, whereas the two outgoing horizontal qudits are assigned by $\vx^g$. The projector $P_{\mathbf r,\mu}^Z$ enforces trivial holonomy around the corresponding truncated vertical plaquette. The thin-slab Hamiltonian is therefore 
\begin{equation}
H_{\mathrm{cluster}}^{2d}=-\sum_{\mathbf r}P_{\mathbf r}^X-\sum_{\mathbf r,\mu=x,y}P_{\mathbf r,\mu}^Z.
\label{eq:2dClusterH}
\end{equation}
The horizontal plaquette projectors are omitted because their ground-state constraints follow from the three-qudit projectors $P^Z_{r,\mu}$. This omission leaves the fixed-point ground state unchanged. With periodic boundary condition, this commuting-projector Hamiltonian realizes a unique fixed-point ground state, denoted by $\ket{C_{2d}}$, which is a 2D cluster state protected by $G^{(0)}\times\Rep(G)^{(1)}$: the $G^{(0)}$ symmetry acts globally on the vertical qudits, while the $\Rep(G)^{(1)}$ symmetry acts through Wilson loops on the horizontal qudits:
\begin{equation}
    A_g:=\prod_{i\in\mathsf V}\vx_i^g,
    \quad B_\Gamma(\ell):=\Tr\left[\prod_{i\in\ell}\left(Z_i^\Gamma\right)^{\epsilon_i}\right],
\label{eq:2dSymmetries}
\end{equation}
where $\mathsf V$ is the set of vertical qudits. The left action $\vx^g$ commutes with the right action $\lx^g$ in every vertical factor of $P_{\mathbf r}^X$. It also conjugates the holonomy constrained by $P_{\mathbf r,\mu}^Z$, and therefore preserves the flatness condition. The loop $\ell$ supporting $B_\Gamma(\ell)$ contains only horizontal qudits, with $\epsilon_i=+1$ when its traversal agrees with the fixed edge orientation and $-1$ otherwise. One can check the relations $A_gA_h=A_{gh}$ and $B_\Gamma(\ell)B_\Lambda(\ell)=\sum_\Sigma N_{\Gamma\Lambda}^{\Sigma}B_\Sigma(\ell)$ which demonstrate the $G^{(0)}$ and non-invertible $\Rep(G)^{(1)}$ fusion laws.

As in one dimension, the width-one Hamiltonian admits a second global $G$ action obtained by multiplying all vertex transformations:
\begin{equation}
\begin{aligned}
\widetilde A_g
&:=\prod_{\mathbf r}X_{\mathbf r}^g\\
&=\left(\prod_{\mathbf r}\lx_{v_{\mathbf r}}^g\right)
\left(\prod_{e\in\mathsf H}\bx_e^g\right).
\end{aligned}
\label{eq:2d-alternative-G}
\end{equation}
Each horizontal edge receives a left action from its source vertex and a right action from its target vertex, giving the conjugation operator $\bx_e^g$. Thus, $A_g$ and $\widetilde A_g$ are the two-dimensional counterparts of $S_g$ and $\widetilde S_g$, respectively. Both are symmetries of the cluster Hamiltonian. They are generally distinct for non-Abelian $G$, while $\widetilde A_g=A_{g^{-1}}$ for Abelian $G$. In the finite-width boundary reductions below, we use $A_g$ as the boundary-adapted $G^{(0)}$ action at a rough retained boundary and $\widetilde A_g$ at a smooth retained boundary.

To detect the 2D cluster state, we consider an open electric Wilson string and two magnetic membranes associated with the global actions $A_g$ and $\widetilde A_g$. The two membranes generalize the $S_g$- and $\widetilde S_g$-resolved strings introduced in one dimension. For an oriented horizontal path $\gamma:\mathbf r\to\mathbf s$ and a nontrivial irrep $\Gamma$, define
\begin{equation}
\begin{aligned}
\hat S_Z^\gamma(\Gamma)
:=\frac{1}{d_\Gamma}\operatorname{Tr}\!\Bigg[
&Z_{v_{\mathbf r}}^\Gamma
\left(\prod_{e\in\gamma}(Z_e^\Gamma)^{\epsilon_e}\right) (Z_{v_{\mathbf s}}^\Gamma)^\dagger
\Bigg].
\end{aligned}
\label{eq:SZ2d}
\end{equation}
The product is ordered along $\gamma$ from $\mathbf r$ to $\mathbf s$, with $\epsilon_e=+1$ when the traversal agrees with the fixed edge orientation and $-1$ otherwise. The endpoint operators act on the vertical qudits at $\mathbf r$ and $\mathbf s$. Writing $a_{\mathbf r}$ for the group label on $v_{\mathbf r}$, the three-qudit flatness constraints imply that the horizontal holonomy along $\gamma$ equals $a_{\mathbf r}^{-1}a_{\mathbf s}$. The endpoint factors then reduce the matrix inside the trace to the identity, giving $\langle\hat S_Z^\gamma(\Gamma)\rangle=1$ at the fixed point.

We first construct the membrane associated with $\widetilde A_g$. For a connected set of vertices $m$, multiplying the local vertex transformations gives
\begin{equation}
\begin{aligned}
\hat S_{X,\widetilde A}^{m}(g)
&:=\prod_{\mathbf r\in m}X_{\mathbf r}^g\\
&=\left[\prod_{e\in\partial m}
\left(\lx_e^g\right)^{b_e}
\left(\vx_e^g\right)^{1-b_e}\right]\\
&\quad\times
\left[\prod_{\mathbf r\in m}\lx_{v_{\mathbf r}}^g\right]
\left[\prod_{e\in E(m)}\bx_e^g\right].
\end{aligned}
\label{eq:SX2d}
\end{equation}
Here $\partial m$ consists of horizontal edges with exactly one endpoint in $m$, while $E(m)$ consists of horizontal edges with both endpoints in $m$. We set $b_e=1$ when the edge points into $m$ and $b_e=0$ when it points out of $m$. Each internal horizontal edge receives two vertex actions, which combine into conjugation. The resulting operator is a restriction of $\widetilde A_g$ dressed by single-sided actions on the edges crossing the boundary. Its expectation value is unity whenever all vertex constraints in $m$ are satisfied.

The membrane associated with $A_g$ requires a different boundary dressing. Restricting this symmetry to $m$ gives
\begin{equation}
A_g^m:=\prod_{\mathbf r\in m}\vx_{v_{\mathbf r}}^g.
\label{eq:2d-truncated-A}
\end{equation}
This action preserves the flatness constraints on internal edges, since $(ga_{\mathbf r})^{-1}(ga_{\mathbf s})=a_{\mathbf r}^{-1}a_{\mathbf s}$, but changes those on edges crossing $\partial m$. To restore them, introduce a controlled unitary $\mathcal E_e^g$ on each boundary edge $e:\mathbf r\to\mathbf s$. It leaves the vertical variables unchanged and transforms the horizontal label as
\begin{equation}
\mathcal E_e^g:\quad
h_e\longmapsto
\begin{cases}
a_{\mathbf r}^{-1}g a_{\mathbf r}h_e,
& \mathbf r\notin m,\ \mathbf s\in m,\\[2pt]
h_ea_{\mathbf s}^{-1}g^{-1}a_{\mathbf s},
& \mathbf r\in m,\ \mathbf s\notin m.
\end{cases}
\label{eq:2d-A-boundary-dressing}
\end{equation}
The control qudit lies outside $m$ in both cases. These boundary unitaries commute with one another and with $A_g^m$. The dressed membrane is
\begin{equation}
\hat S_{X,A}^{m}(g)
:=\left(\prod_{e\in\partial m}\mathcal E_e^g\right)A_g^m.
\label{eq:2d-A-membrane}
\end{equation}
On a flat configuration, the combined action gives $a'_{\mathbf r}=ga_{\mathbf r}$ inside $m$, leaves the vertical labels outside $m$ unchanged, and updates the boundary edges so that $h'_e=(a'_{\mathbf r})^{-1}a'_{\mathbf s}$. It therefore permutes the flat configurations that appear with equal amplitude in the pure cluster state.

Both membranes consequently have unit expectation value in $\ket{C_{2d}}$:
\begin{equation}
\left\langle\hat S_{X,A}^{m}(g)\right\rangle
=\left\langle\hat S_{X,\widetilde A}^{m}(g)\right\rangle
=1.
\end{equation}
For Abelian $G$, the controlled boundary actions become independent of the vertical labels and the internal conjugation actions are trivial, giving $\hat S_{X,A}^{m}(g)=\hat S_{X,\widetilde A}^{m}(g^{-1})$. For non-Abelian $G$, the two membranes are generally distinct. Their expectation values need not remain equal after the bulk partial trace: the $\widetilde A_g$ membrane is enforced by the local vertex constraints that survive at a smooth retained boundary.

We also define averages of the electric strings and both magnetic membranes over nontrivial representations and group elements:
\begin{equation}
\begin{aligned}
\hat S_Z^\gamma
&:=\frac{1}{|G|-1}
\sum_{\Gamma\in\Rep(G)}{}'
d_\Gamma^2\,\hat S_Z^\gamma(\Gamma),\\
\hat S_{X,\alpha}^m
&:=\frac{1}{|G|-1}
\sum_{g\in G}{}'\hat S_{X,\alpha}^m(g),
\qquad \alpha\in\{A,\widetilde A\}.
\end{aligned}
\label{eq:2d-summed-order}
\end{equation}
The primes exclude the trivial representation and the identity element, respectively. All three averaged operators are Hermitian. For the electric string, Hermitian conjugation exchanges $\Gamma$ with its dual, which has the same dimension and weight. For either membrane, Hermitian conjugation replaces $g$ by $g^{-1}$, which also enters with the same weight. Since $\sum_\Gamma d_\Gamma^2=|G|$, the weights in each average sum to one. Their expectation values in the pure cluster state are therefore
\begin{equation}
\left\langle\hat S_Z^\gamma\right\rangle
=\left\langle\hat S_{X,A}^m\right\rangle
=\left\langle\hat S_{X,\widetilde A}^m\right\rangle
=1.
\end{equation}

We now consider slabs of finite thickness and trace out the complement of a retained Lieb-lattice boundary layer. We take the retained boundary to be a torus. As in one dimension, the retained boundary determines the surviving local constraints and the boundary-adapted $G^{(0)}$ action: $A_g$ for a rough boundary and $\widetilde A_g$ for a smooth boundary. At a rough retained boundary, the surviving three-qudit flatness constraints fix both winding holonomies to the identity. At a smooth retained boundary, the winding sectors depend on the distant boundary condition and the chosen bulk logical state. We examine the resulting mixed boundary states below.

\subsection{Rough retained boundary}

At a rough retained boundary, the three-qudit flatness projectors $P_{\mathbf r,\mu}^Z$ are supported entirely within the retained layer, whereas the neighboring bulk vertex projectors cross the entanglement cut. The surviving flatness constraints determine each horizontal group variable from its two adjacent vertical variables:
\begin{equation}
h_{\mathbf r,\mu}
=a_{\mathbf r}^{-1}a_{\mathbf r+\hat\mu}.
\end{equation}
They therefore preserve the open electric string order in Eq.~\eqref{eq:SZ2d} and fix the holonomy around every closed boundary path to the identity. This includes both noncontractible cycles of the retained torus. Consequently, the Wilson-loop operators
\begin{equation}
B_\Gamma(\ell)
=\operatorname{Tr}\!\left[
\prod_{e\in\ell}(Z_e^\Gamma)^{\epsilon_e}
\right]
\label{eq:BlGamma}
\end{equation}
satisfy
\begin{equation}
B_\Gamma(\ell)\rho
=d_\Gamma\rho
=\rho B_\Gamma(\ell)^\dagger
\end{equation}
for every rough-boundary state considered below. Thus, $\Rep(G)^{(1)}$ is always strong. The local vertex constraints that enforced the magnetic membrane order are no longer retained. The realization of the boundary-adapted $G^{(0)}$ symmetry $A_g$ instead depends on the distant boundary and the parent logical state.

To describe this dependence, it is useful to first identify the two reduced states that arise. The pure cluster state has the group-basis expansion
\begin{equation}
\begin{aligned}
\ket{C_{2d}}
=\frac{1}{|G|^{N/2}}
\sum_{\{a_{\mathbf r}\}}
&\left(\bigotimes_{\mathbf r}
\ket{a_{\mathbf r}}_{v_{\mathbf r}}\right)\otimes
\left(\bigotimes_{\mathbf r,\mu}
\ket{a_{\mathbf r}^{-1}a_{\mathbf r+\hat\mu}}_{h_{\mathbf r,\mu}}\right),
\end{aligned}
\label{eq:2dClusterGroupBasis}
\end{equation}
where $N=|\mathsf V|$ is the number of vertical qudits. Let $\mathcal D_v^{(2d)}$ and $\mathcal D_h^{(2d)}$ denote products of the group-basis dephasing channel in Eq.~\eqref{eq:Zdecoherence} over the vertical and horizontal qudits, respectively. Vertical dephasing removes all coherence between distinct configurations $\{a_{\mathbf r}\}$. Horizontal dephasing retains coherence between configurations with the same horizontal edge labels. On the connected boundary lattice, two vertical configurations give the same horizontal labels precisely when they differ by a common left multiplication, $a_{\mathbf r}\mapsto k a_{\mathbf r}$.

We denote reduced states on two-dimensional rough and smooth retained boundaries by $\rho_{2r}$ and $\rho_{2s}$, respectively. The rough-boundary parent states considered below yield two distinct reduced states, labelled $\mathrm I$ and $\mathrm{II}$ according to their strong and weak realizations of $G^{(0)}$. 

Define
\begin{equation}
\mathcal P_Z:=\prod_{\mathbf r,\mu}P_{\mathbf r,\mu}^Z,
\qquad
\Pi_A:=\frac{1}{|G|}\sum_{g\in G}A_g.
\end{equation}
The two dephasing channels give
\begin{equation}
\begin{aligned}
\rho_{2r}^{\mathrm I}
&:=\mathcal D_h^{(2d)}
\!\left[\ketbra{C_{2d}}{C_{2d}}\right]
=\frac{\mathcal P_Z\Pi_A}{|G|^{N-1}},\\
\rho_{2r}^{\mathrm{II}}
&:=\mathcal D_v^{(2d)}
\!\left[\ketbra{C_{2d}}{C_{2d}}\right]
=\frac{\mathcal P_Z}{|G|^N}.
\end{aligned}
\label{eq:rough-2d-projector-states}
\end{equation}
There are $|G|^N$ configurations satisfying $\mathcal P_Z$, since the vertical labels determine all horizontal labels. Common left multiplication acts freely on these configurations, dividing them into $|G|^{N-1}$ orbits. The projector $\Pi_A$ selects one normalized invariant state per orbit, fixing the normalization of $\rho_{2r}^{\mathrm I}$. Thus, $\rho_{2r}^{\mathrm I}$ retains coherence within each orbit, while $\rho_{2r}^{\mathrm{II}}$ is diagonal in the group basis.

\paragraph{Rough--smooth boundaries.}
For complementary boundaries, let $\ket{\psi_{\mathrm{rs}}^{(2d)}}$ denote the unique parent ground state. In the bulk partial trace, matching the edge configurations in the connected discarded region leaves a common left multiplication of the vertex potentials unrestricted. The retained state therefore preserves coherence within each orbit and is
\begin{equation}
\operatorname{Tr}_{\mathsf T}\!\left[
\ketbra{\psi_{\mathrm{rs}}^{(2d)}}{\psi_{\mathrm{rs}}^{(2d)}}
\right]
=\rho_{2r}^{\mathrm I}.
\end{equation}
The projector $\Pi_A$ enforces
\begin{equation}
A_g\rho_{2r}^{\mathrm I}
=\rho_{2r}^{\mathrm I}
=\rho_{2r}^{\mathrm I}A_g^\dagger.
\label{eq:rough2dChannelStrongG}
\end{equation}
Hence both $G^{(0)}$ and $\Rep(G)^{(1)}$ are strong. The channel representation in Eq.~\eqref{eq:rough-2d-projector-states} makes the strong $G^{(0)}$ constraint explicit: every Kraus operator of $\mathcal D_h^{(2d)}$ acts only on horizontal qudits and commutes with $A_g$.

\paragraph{Rough--rough boundaries: fixed connecting holonomy.}
With two rough boundaries, the parent ground space is degenerate. We use states $\ket{\psi_{\gamma=\omega}^{(2d)}}$ labelled by the group-valued holonomy $\omega\in G$ along an open path $\gamma$ connecting the two rough boundaries. This connecting holonomy is distinct from the winding holonomies along the two periodic directions of the retained torus, which remain trivial by the local three-qudit constraints.

Fixing $\omega$ removes the common-left-multiplication freedom in the bulk trace, leaving only diagonal retained configurations:
\begin{equation}
\operatorname{Tr}_{\mathsf T}\!\left[
\ketbra{\psi_{\gamma=\omega}^{(2d)}}{\psi_{\gamma=\omega}^{(2d)}}
\right]
=\rho_{2r}^{\mathrm{II}}.
\end{equation}
The result is independent of $\omega$, since the connecting holonomy cannot be measured within the retained layer alone. The boundary action $A_g$ permutes the parent holonomy states, all of which have the same bRDM. Accordingly,
\begin{equation}
A_g\rho_{2r}^{\mathrm{II}}A_g^\dagger
=\rho_{2r}^{\mathrm{II}},
\end{equation}
whereas $A_g\rho_{2r}^{\mathrm{II}}\neq\rho_{2r}^{\mathrm{II}}$ for $g\neq1_G$. This state therefore has weak $G^{(0)}$ and strong $\Rep(G)^{(1)}$ symmetries.

\paragraph{Rough--rough boundaries: invariant logical superposition.}
Alternatively, choose the coherent orbit state
\begin{equation}
\ket{\psi_c^{(2d)}}
=\frac{1}{\sqrt{|G|}}
\sum_{\omega\in G}
\ket{\psi_{\gamma=\omega}^{(2d)}}.
\label{eq:psiC2d}
\end{equation}
The boundary-supported logical action represented by $A_g$ permutes the holonomy basis and leaves this equal-weight superposition invariant. Its partial trace retains coherence under common left multiplication and gives
\begin{equation}
\operatorname{Tr}_{\mathsf T}\!\left[
\ketbra{\psi_c^{(2d)}}{\psi_c^{(2d)}}
\right]
=\rho_{2r}^{\mathrm I}.
\end{equation}
Thus, the invariant rough--rough parent and the unique rough--smooth parent produce the same boundary state, with strong $G^{(0)}$ and $\Rep(G)^{(1)}$ symmetries. As in one dimension, fixing the connecting holonomy and taking its invariant superposition lead to different reduced states.

\paragraph{Zero-form SWSSB in $\rho_{2r}^{\mathrm I}$.}
We now examine the correlations of local operators charged under $A_g$. Since $A_g$ acts only on vertical qudits, horizontal operators are neutral. On a vertical qudit $x$, the matrix elements of $Z^\Gamma$ transform as
\begin{equation}
A_g Z_{x,\alpha\beta}^\Gamma A_g^\dagger
=\sum_{\gamma=1}^{d_\Gamma}
\Gamma(g^{-1})_{\alpha\gamma}
Z_{x,\gamma\beta}^\Gamma.
\label{eq:local-G-charge-2d}
\end{equation}
For a nontrivial irrep $\Gamma$ and distinct vertical qudits $x,y$, contract the endpoint operators into the bilocal operator $Q_\Gamma(x,y)$ defined in Eq.~\eqref{eq:nonAbelianGpair}. It is globally neutral,
\begin{equation}
A_gQ_\Gamma(x,y)A_g^\dagger
=Q_\Gamma(x,y),
\label{eq:QGamma-neutral-2d}
\end{equation}
and acts in the group basis through the normalized character $\chi_\Gamma(a_xa_y^{-1})/d_\Gamma$.

The fidelity-based correlator is
\begin{equation}
F_{\Gamma,2d}^{(G)}(x,y)
:=
\left\lVert
\sqrt{\rho_{2r}^{\mathrm I}}\,
Q_\Gamma(x,y)
\sqrt{\rho_{2r}^{\mathrm I}}
\right\rVert_1^2.
\label{eq:nonAbelianGfidelity2d}
\end{equation}
Within each coherent orbit, $a_xa_y^{-1}$ changes only by conjugation, so $Q_\Gamma(x,y)$ acts as a scalar. Averaging over the orbits gives the same character averages as in one dimension. For every nontrivial $\Gamma$ and distinct $x,y$,
\begin{equation}
\begin{aligned}
\operatorname{Tr}\!\left[
\rho_{2r}^{\mathrm I}Q_\Gamma(x,y)
\right]&=0,\\
F_{\Gamma,2d}^{(G)}(x,y)
&=\left[
\frac{1}{|G|d_\Gamma}
\sum_{u\in G}|\chi_\Gamma(u)|
\right]^2>0.
\end{aligned}
\label{eq:nonAbelianGfidelityValue2d}
\end{equation}
These fixed-point values are independent of separation; the derivation is given in Appendix~\ref{app:zeroFormFidelityDerivation}. Character orthogonality makes the linear correlator vanish, whereas the trace norm sums the absolute values of the orbit eigenvalues. The latter sum is strictly positive because $\chi_\Gamma(1_G)=d_\Gamma$. For $d_\Gamma>1$, this is the unnormalized fidelity correlator used in one dimension. The transformed state has trace $\operatorname{Tr}[Q_\Gamma\rho_{2r}^{\mathrm I}Q_\Gamma^\dagger]=d_\Gamma^{-2}$, so normalizing it multiplies the correlator by $d_\Gamma^2$ without changing its nonzero long-distance limit.

The vanishing linear correlator and nonzero long-distance fidelity correlator diagnose $G^{(0)}$-SWSSB in $\rho_{2r}^{\mathrm I}$. This conclusion applies both to the rough--smooth parent and to the invariant rough--rough superposition. All three parent choices retain the electric string order and strong $\Rep(G)^{(1)}$ symmetry; the fixed-connecting-holonomy rough--rough state instead gives $\rho_{2r}^{\mathrm{II}}$, with only weak $G^{(0)}$ symmetry.

\subsection{Smooth retained boundary}

At a smooth retained boundary, the vertex and horizontal plaquette projectors remain fully supported in the retained layer, while the vertical plaquette projectors cross the entanglement cut. The bRDM therefore retains the $P_{\mathbf r}^X$ constraints but need not satisfy the three-qudit constraints $P_{\mathbf r,\mu}^Z=1$. Products of the surviving vertex transformations enforce both strong $G^{(0)}$ symmetry and the $\widetilde A_g$-resolved membrane order of Eq.~\eqref{eq:SX2d}:
\begin{equation}
\begin{aligned}
\widetilde A_g
&=\prod_{\mathbf r}X_{\mathbf r}^g,\\
\widetilde A_g\rho
&=\rho=\rho\widetilde A_g^\dagger.
\end{aligned}
\label{eq:X2S}
\end{equation}
\begin{equation}
\operatorname{Tr}\!\left[
\rho\,\hat S_{X,\widetilde A}^{m}(g)
\right]=1.
\end{equation}

The horizontal plaquette constraints enforce trivial holonomy around every contractible boundary loop, giving
\begin{equation}
B_\Gamma(\ell)\rho
=d_\Gamma\rho
=\rho B_\Gamma(\ell)^\dagger,
\qquad \ell\ \text{contractible}.
\end{equation}
Let $\gamma_x$ and $\gamma_y$ denote the two noncontractible cycles of the boundary torus. The winding holonomies are the ordered products of horizontal group labels along these cycles, and the corresponding Wilson loops measure their characters:
\begin{equation}
\begin{aligned}
h_\mu
&:=\overrightarrow{\prod_{e\in\gamma_\mu}}
h_e^{\epsilon_e},\\
B_\Gamma(\gamma_\mu)|\{h_e\}\rangle
&=\chi_\Gamma(h_\mu)|\{h_e\}\rangle,
\qquad \mu=x,y.
\end{aligned}
\end{equation}
Here $h_e$ is the group label on the oriented horizontal edge $e$, and $\epsilon_e=\pm1$ records the traversal direction. Local flatness does not fix these winding holonomies; their sectors depend on the distant boundary condition and the parent logical state. For non-Abelian $G$, the gauge-invariant sector is the simultaneous conjugacy class of the pair $(h_x,h_y)$ based at a common vertex, as discussed below. Unlike the two representative smooth-boundary states considered in one dimension, here we allow arbitrary winding sectors and their mixtures. We write $\rho_{2s}^{\lambda}$ for a fixed sector, $\rho_{2s}(p)$ for a mixture with sector probabilities $p_\lambda$, and $\rho_{2s}^{\mathrm{vac}}$ for the trivial winding sector.

For the projector expressions below, define
\begin{equation}
\mathcal P_X:=\prod_{\mathbf r}P_{\mathbf r}^X,
\end{equation}
let $\mathcal P_{\mathrm{flat}}$ project onto flatness on all horizontal plaquettes, and set $N=|\mathsf V|$.

\paragraph{Smooth--rough boundaries.}
With a rough distant boundary, both winding holonomies are fixed to the identity. Bulk flatness relates them to the corresponding holonomies on the retained surface. Let $\Pi_0$ project onto this trivial winding sector. The unique smooth--rough parent ground state therefore gives
\begin{equation}
\begin{aligned}
\operatorname{Tr}_{\mathsf T}\!\left[
|\psi_{\mathrm{sr}}^{(2d)}\rangle
\langle\psi_{\mathrm{sr}}^{(2d)}|
\right]
&=\rho_{2s}^{\mathrm{vac}},\\
\rho_{2s}^{\mathrm{vac}}
&:=\frac{\mathcal P_X\mathcal P_{\mathrm{flat}}\Pi_0}
{|G|^{N-1}}.
\end{aligned}
\label{eq:smooth-rough-vacuum-equivalence-2d}
\end{equation}
The normalization counts the $|G|^{N-1}$ flat connections with trivial winding, as explained below for a general winding sector. In this state,
\begin{equation}
\begin{aligned}
P_{\mathbf r}^X\rho_{2s}^{\mathrm{vac}}
&=\rho_{2s}^{\mathrm{vac}},\\
B_\Gamma(\ell)\rho_{2s}^{\mathrm{vac}}
&=d_\Gamma\rho_{2s}^{\mathrm{vac}}
\end{aligned}
\label{eq:smoothVacuumStrongSymmetries}
\end{equation}
for every vertex and every closed loop, including the winding loops. Both $G^{(0)}$ and $\Rep(G)^{(1)}$ are therefore strong.

\paragraph{Smooth--smooth boundaries: fixed winding sector.}
With two smooth boundaries, the parent ground space allows nontrivial winding. Let $h_x$ and $h_y$ be the holonomies around the two fundamental cycles $\gamma_x$ and $\gamma_y$, based at the same vertex. Flatness requires
\begin{equation}
h_xh_y=h_yh_x.
\end{equation}
Gauge transformations conjugate the two holonomies simultaneously, so a logical sector is labelled by
\begin{equation}
\lambda=[(h_x,h_y)],
\qquad
(h_x,h_y)\sim(kh_xk^{-1},kh_yk^{-1}).
\end{equation}
The label is a simultaneous conjugacy orbit of a commuting pair, rather than a pair of independently chosen conjugacy classes.

Let $|\widetilde\Phi_\lambda\rangle$ be the normalized parent ground state in sector $\lambda$, and let $\Pi_\lambda$ project onto that winding sector in the retained layer. Its reduced state is
\begin{equation}
\begin{aligned}
\rho_{2s}^{\lambda}
&:=\operatorname{Tr}_{\mathsf T}\!\left[
|\widetilde\Phi_\lambda\rangle
\langle\widetilde\Phi_\lambda|
\right]\\
&=\frac{\mathcal P_X\mathcal P_{\mathrm{flat}}\Pi_\lambda}
{|G|^{N-1}|\lambda|},\\
|\lambda|
&=\frac{|G|}
{|\operatorname{Cent}_G(h_x)\cap
\operatorname{Cent}_G(h_y)|}.
\end{aligned}
\label{eq:smooth-fixed-winding-sector-2d}
\end{equation}
A spanning-tree parametrization of a flat connection leaves $N-1$ independent group labels and one based holonomy pair in $\lambda$. There are therefore $|G|^{N-1}|\lambda|$ such connections. Under the basis transformation in Appendix~\ref{app:nonAbelianOneFormFidelity}, these connections label orthonormal vertex-invariant states. To establish the equal weights explicitly, observe that bulk flatness identifies the vertex-invariant connection $u_{rs}$ in Eq.~\eqref{eq:openRibbonBoundaryConnection} with the corresponding horizontal link variable in the first discarded layer. Distinct flat connections therefore leave orthogonal records in $\mathsf T$. Furthermore, any two flat connections in the same winding sector $\lambda$ are related by vertex transformations. Indeed, fixing the connection to $1_G$ along a spanning tree leaves only the two independent winding holonomies, which are related by simultaneous conjugation within $\lambda$. The corresponding vertex transformations on the first discarded layer establish a bijection between the bulk configurations compatible with the two boundary connections. The equal-amplitude fixed-point wavefunction therefore assigns weight $1/(|G|^{N-1}|\lambda|)$ to each vertex-invariant state, yielding Eq.~\eqref{eq:smooth-fixed-winding-sector-2d}. 

Every fixed-sector state retains strong $\widetilde A_g$ symmetry and the vacuum Wilson-loop constraints on contractible loops. The winding loops instead have sector-dependent eigenvalues:
\begin{equation}
B_\Gamma(\gamma_\mu)\rho_{2s}^{\lambda}
=\chi_\Gamma(h_\mu)\rho_{2s}^{\lambda},
\qquad \mu=x,y.
\label{eq:smooth-fixed-winding-symmetry-2d}
\end{equation}
More generally, a closed loop with winding numbers $(m,n)$ has eigenvalue $\chi_\Gamma(h_x^m h_y^n)$. Thus, fixing $\lambda$ fixes the Wilson-loop eigenvalues, although they need not take their vacuum values.

The trivial sector is $\lambda_0=[(1_G,1_G)]$, for which $|\lambda_0|=1$. Writing $|\widetilde\Phi_{\mathrm{vac}}\rangle:=|\widetilde\Phi_{\lambda_0}\rangle$, one has
\begin{equation}
B_\Gamma(\gamma_\mu)
|\widetilde\Phi_{\mathrm{vac}}\rangle
=d_\Gamma|\widetilde\Phi_{\mathrm{vac}}\rangle,
\qquad \mu=x,y.
\label{eq:smoothVacuumWindingSector}
\end{equation}
Its bRDM is $\rho_{2s}^{\lambda_0}=\rho_{2s}^{\mathrm{vac}}$, identical to the smooth--rough result. The two constructions differ in how the trivial winding constraint arises: it is enforced by the distant rough boundary in the first case and selected by the parent logical state in the second.

\paragraph{Smooth--smooth boundaries: superpositions of winding sectors.}
Consider a normalized parent state
\begin{equation}
|\widetilde\Psi\rangle
=\sum_\lambda c_\lambda|\widetilde\Phi_\lambda\rangle,
\qquad
\sum_\lambda|c_\lambda|^2=1.
\end{equation}
The discarded region contains a complete toroidal layer on which the winding sector can also be measured. Bulk flatness identifies its sector with that of the retained layer. Distinct $\lambda$ therefore leave orthogonal records in the discarded region, and
\begin{equation}
\operatorname{Tr}_{\mathsf T}\!\left[
|\widetilde\Phi_\lambda\rangle
\langle\widetilde\Phi_{\lambda'}|
\right]=0,
\qquad \lambda\neq\lambda'.
\end{equation}
The boundary state is consequently the incoherent mixture
\begin{equation}
\begin{aligned}
\rho_{2s}(p)
&:=\operatorname{Tr}_{\mathsf T}\!\left[
|\widetilde\Psi\rangle\langle\widetilde\Psi|
\right]\\
&=\sum_\lambda p_\lambda\rho_{2s}^{\lambda},
\qquad p_\lambda=|c_\lambda|^2.
\end{aligned}
\label{eq:smooth-winding-mixture-2d}
\end{equation}

All sectors obey the same local vertex and horizontal plaquette constraints. Their mixture therefore retains strong $\widetilde A_g$ symmetry and non-zero $\widetilde A_g$-resolved membrane order. Every contractible Wilson loop also remains strong, since its eigenvalue is $d_\Gamma$ in every sector:
\begin{equation}
B_\Gamma(\ell)\rho_{2s}(p)
=d_\Gamma\rho_{2s}(p)
=\rho_{2s}(p)B_\Gamma(\ell)^\dagger,
\qquad \ell\ \text{contractible}.
\end{equation}
For a noncontractible loop, the eigenvalue can depend on the winding sector. The mixture remains diagonal in these sectors and hence satisfies
\begin{equation}
[B_\Gamma(\ell),\rho_{2s}(p)]=0.
\label{eq:smooth-winding-weak-symmetry-2d}
\end{equation}
Such a loop is strong if its eigenvalue is identical in every sector with $p_\lambda>0$; otherwise, it is only weakly symmetric in the commutation sense of Sec.~\ref{sec:nonabelian-mixed}. Thus, mixing winding sectors can weaken noncontractible Wilson-loop symmetries, while all contractible Wilson loops remain strong.

\paragraph{Local decoherence representations.}
The vacuum reduced state can be obtained from the pure cluster state by independent left-regular twirls on the vertical qudits:
\begin{equation}
\begin{aligned}
\mathcal E_{v,L}^{(2d)}
&:=\mathop{\circ}_{i\in\mathsf V}\mathcal T_i^L,\\
\mathcal T_i^L[\sigma]
&:=\frac{1}{|G|}\sum_{k\in G}
\vx_i^k\sigma(\vx_i^k)^\dagger.
\end{aligned}
\label{eq:Xdecoherence2d}
\end{equation}
Each Kraus operator commutes with the right action on the vertical qudit in the surviving vertex transformations. It also leaves all horizontal variables unchanged. The channel therefore preserves the vertex constraints and all horizontal Wilson-loop constraints while removing the three-qudit flatness constraints, giving
\begin{equation}
\rho_{2s}^{\mathrm{vac}}
=\mathcal E_{v,L}^{(2d)}
\!\left[\ketbra{C_{2d}}{C_{2d}}\right].
\end{equation}

The resulting mixture can be written explicitly. For $\boldsymbol t\in G^N$, define
\begin{equation}
\begin{aligned}
|\Phi_{\boldsymbol t}\rangle
:&=\frac{1}{|G|^{N/2}}
\sum_{\{a_{\mathbf r}\}}
\left(\bigotimes_{\mathbf r}
|t_{\mathbf r}^{-1}a_{\mathbf r}\rangle_{v_{\mathbf r}}\right)\otimes
\left(\bigotimes_{\mathbf r\to\mathbf s}
|a_{\mathbf r}^{-1}a_{\mathbf s}\rangle_{h_{\mathbf r\mathbf s}}\right),\\
\rho_{2s}^{\mathrm{vac}}
&=\frac{1}{|G|^{N-1}}
\sum_{[\boldsymbol t]}
|\Phi_{\boldsymbol t}\rangle
\langle\Phi_{\boldsymbol t}|.
\end{aligned}
\label{eq:smoothVacuumSchmidtBlocks}
\end{equation}
Here $[\boldsymbol t]$ identifies configurations related by common left multiplication, $t_{\mathbf r}\mapsto kt_{\mathbf r}$. Such configurations give the same normalized state, while distinct orbits give orthogonal states. Averaging over all $|G|^N$ twirl configurations therefore gives an equal mixture of $|G|^{N-1}$ states, in agreement with the projector expression for $\rho_{2s}^{\mathrm{vac}}$.

For a general fixed winding sector, first choose a flat background connection $\boldsymbol b^\lambda=\{b_{rs}^\lambda\}$ with winding sector $\lambda$. Define
\begin{equation}
\begin{aligned}
U_{rs}^{b}|a,h\rangle_{v_r,h_{rs}}
&=|a,a^{-1}bah\rangle_{v_r,h_{rs}},\\
V_\lambda
&:=\prod_{r\to s}U_{rs}^{b_{rs}^\lambda}.
\end{aligned}
\label{eq:smooth-sector-twist-circuit-2d}
\end{equation}
These controlled operations commute with every vertex transformation and form a finite-depth local unitary circuit. Acting on $|C_{2d}\rangle$, they replace each horizontal label $a_r^{-1}a_s$ by $a_r^{-1}b_{rs}^\lambda a_s$. Applying the same vertical twirl then gives
\begin{equation}
\rho_{2s}^{\lambda}
=\mathcal E_{v,L}^{(2d)}\!\left[
V_\lambda|C_{2d}\rangle
\langle C_{2d}|V_\lambda^\dagger
\right].
\label{eq:smooth-sector-channel-2d}
\end{equation}
In the vertex-invariant variables $u_{rs}=a_rh_{rs}a_s^{-1}$, the independent left actions generate $u_{rs}=k_rb_{rs}^\lambda k_s^{-1}$. Since any two flat connections in the same winding sector are related by vertex transformations, they occur equally often in the average over $\{k_r\}$. Indeed, if a vertex transformation $\{g_r\}$ maps one configuration to another, then replacing $k_r$ by $g_rk_r$ establishes a one-to-one correspondence between the terms generating the two configurations. Averaging over all $\{k_r\}$ therefore gives a uniform mixture of the $|G|^{N-1}|\lambda|$ flat connections in sector $\lambda$, in agreement with Eq.~\eqref{eq:smooth-fixed-winding-sector-2d}. For $\lambda_0$, one may choose $b_{rs}^{\lambda_0}=1_G$ on every edge, recovering the vacuum construction.

More generally, the mixture $\rho_{2s}(p)$ in Eq.~\eqref{eq:smooth-winding-mixture-2d} can be obtained by first sampling a winding sector $\lambda$ with probability $p_\lambda$ and then applying the corresponding local decoherence construction in Eq.~\eqref{eq:smooth-sector-channel-2d}. While the decoherence acts locally and independently on the vertical qudits, the choice of the background connection $b^\lambda$ is shared across the entire system.

\paragraph{Magnetic ribbons and one-form SWSSB.}
We now examine whether the strong $\Rep(G)^{(1)}$ symmetry of the smooth-boundary states exhibits SWSSB. Our probes are magnetic ribbons. An open magnetic ribbon creates flux excitations at its endpoints, whose response to surrounding Wilson loops identifies the charge of the probe. To diagnose one-form SWSSB, we close the ribbon and compare its linear expectation value with its fidelity response as the loop size increases. This is the loop analogue of comparing ordinary and fidelity-based two-point correlators for zero-form SWSSB: the loop size replaces the separation between local probes. Specifically, we compare the coherent ribbon expectation value with the fidelity response to an operation that sums the ribbon components incoherently, normalized to define a quantum channel. We will show that the linear expectation vanishes, whereas this channel leaves the density matrix unchanged and hence gives unit fidelity at arbitrarily large loop size. The ribbon response therefore persists in the nonlinear diagnostic despite being absent from the linear one, providing the signature of $\Rep(G)^{(1)}$-SWSSB~\cite{ZhangXuZhangXuBiLuo2025,SangLessaMongGroverWangHsieh2025,SongZhang2025HigherFormSWSSB}. The result holds in every winding sector and in their mixtures.

For a nontrivial conjugacy class $C$, let $\widetilde F_{\zeta,ii'}^C$ denote the magnetic ribbon components defined in Appendix~\ref{app:nonAbelianOneFormFidelity}. The coherent ribbon operator and the normalized ribbon channel are
\begin{equation}
\begin{aligned}
\widetilde F_\zeta^C
&:=\sum_i\widetilde F_{\zeta,ii}^C,\\
\widehat{\mathcal M}_\zeta^C[\sigma]
&:=\frac{|Z_C|^2}{|C|}
\sum_{i,i'}
\widetilde F_{\zeta,ii'}^C\,
\sigma\,
\bigl(\widetilde F_{\zeta,ii'}^C\bigr)^\dagger.
\end{aligned}
\end{equation}
Here $Z_C$ is the centralizer of a representative of $C$, and $i,i'=1,\ldots,|C|$. The first expression sums the diagonal components coherently; the second sums the component actions incoherently, with a prefactor that makes the channel trace preserving.

The charge of the probe is seen by opening the ribbon. An open ribbon $\eta$ creates fluxes in $C$ and $C^{-1}$ at its endpoints $s_0$ and $s_1$. A Wilson loop $\ell_0$ enclosing only $s_0$, oriented to measure $C$, satisfies
\begin{equation}
\frac{B_\Gamma(\ell_0)}{d_\Gamma}
\widetilde F_{\eta,ii'}^C P_{\mathrm{vac}}
=
\frac{\chi_\Gamma(C)}{d_\Gamma}
\widetilde F_{\eta,ii'}^C P_{\mathrm{vac}},
\label{eq:openRibbonWilsonCrossing}
\end{equation}
where $P_{\mathrm{vac}}$ projects onto the flat, trivial-winding sector. For nontrivial $C$, there is at least one irrep $\Gamma$ for which $\chi_\Gamma(C)\neq d_\Gamma$. The corresponding Wilson loop therefore detects the endpoint flux, identifying its nontrivial $\Rep(G)^{(1)}$ charge.

We now close the ribbon and compare its linear and fidelity responses. Let $\xi_R$ bound a proper nonempty disk of diameter $R$. The ribbon preserves local flatness and the winding sector. Within each sector, the normalized channel averages permutations of the equally weighted flat connections and thus leaves $\rho_{2s}^{\lambda}$ unchanged. The coherent ribbon operator has no diagonal matrix elements in this basis for nontrivial $C$, so its linear expectation vanishes. Since these properties hold in every sector, any mixture satisfies
\begin{equation}
\begin{aligned}
\widehat{\mathcal M}_{\xi_R}^{C}[\rho_{2s}(p)]
&=\rho_{2s}(p),\\
\operatorname{Tr}\!\left[
\rho_{2s}(p)\widetilde F_{\xi_R}^{C}
\right]&=0,\\
F\!\left(
\rho_{2s}(p),
\widehat{\mathcal M}_{\xi_R}^{C}[\rho_{2s}(p)]
\right)&=1.
\end{aligned}
\label{eq:smooth-sector-mixture-loop-order-2d}
\end{equation}
The derivation is given in Appendix~\ref{app:nonAbelianOneFormFidelity}. These equalities hold at the fixed point for every such ribbon and persist as its size increases. The vanishing linear expectation and unit fidelity therefore give the contractible-ribbon diagnostic of $\Rep(G)^{(1)}$-SWSSB. This diagnostic survives arbitrary mixtures of winding sectors: although mixing can weaken noncontractible Wilson-loop symmetries, the contractible Wilson loops that detect the endpoint flux remain strong.

\subsection{Summary of the two-dimensional boundary reductions}
Table~\ref{tab:2d-boundary-summary} summarizes the results. Rough-boundary states preserve electric string order and strong $\Rep(G)^{(1)}$ symmetry. The rough--smooth parent and the invariant rough--rough superposition give strong $G^{(0)}$ symmetry with SWSSB, whereas a fixed connecting holonomy gives only weak $G^{(0)}$ symmetry. Smooth-boundary states preserve strong $\widetilde A_g$ symmetry and the corresponding membrane order. Their contractible Wilson loops remain strong, while noncontractible loops can become weak when winding sectors with different Wilson-loop eigenvalues are mixed. All these smooth-boundary states exhibit $\Rep(G)^{(1)}$-SWSSB, detected by a vanishing linear expectation value and unit fidelity for contractible closed magnetic ribbons.

\begin{table*}[t]
\centering
\small
\setlength{\tabcolsep}{3pt}
\setlength{\aboverulesep}{4pt}
\setlength{\belowrulesep}{4pt}
\renewcommand{\arraystretch}{1.15}
\begin{tabular*}{\textwidth}{@{\extracolsep{\fill}}llccccc@{}}
\toprule
\makecell[l]{Retained / distant\\boundary}
& Parent state
& bRDM
& $G^{(0)}$
& $\Rep(G)^{(1)}$
& \makecell{Surviving\\SPT order}
& SWSSB
\\
\midrule
rough / smooth
& Unique ground state
& $\rho_{2r}^{\mathrm I}$
& Strong
& Strong on all loops
& Electric string
& $G^{(0)}$
\\
\midrule
rough / rough
& \makecell[l]{Fixed connecting\\holonomy $\omega$}
& $\rho_{2r}^{\mathrm{II}}$
& Weak
& Strong on all loops
& Electric string
& ---
\\
\midrule
rough / rough
& \makecell[l]{Invariant logical\\superposition}
& $\rho_{2r}^{\mathrm I}$
& Strong
& Strong on all loops
& Electric string
& $G^{(0)}$
\\
\midrule[0.8pt]
smooth / rough
& Unique ground state
& $\rho_{2s}^{\mathrm{vac}}$
& Strong
& Strong on all loops
& $\widetilde A_g$ membrane
& $\Rep(G)^{(1)}$
\\
\midrule
smooth / smooth
& \makecell[l]{Fixed winding\\sector $\lambda$}
& $\rho_{2s}^{\lambda}$
& Strong
& Strong on all loops
& $\widetilde A_g$ membrane
& $\Rep(G)^{(1)}$
\\
\midrule
smooth / smooth
& \makecell[l]{Winding-sector\\superposition}
& $\rho_{2s}(p)$
& Strong
& \makecell{Contractible: strong\\Winding: strong or weak}
& $\widetilde A_g$ membrane
& $\Rep(G)^{(1)}$
\\
\bottomrule
\end{tabular*}
\caption{Two-dimensional boundary reductions. The boundary-adapted $G^{(0)}$ action is $A_g$ for rough retained boundaries and $\widetilde A_g$ for smooth retained boundaries. A fixed winding sector gives definite Wilson-loop eigenvalues, which need not equal their vacuum values. In a sector mixture, a winding loop remains strong if its eigenvalue is identical in every occupied sector; otherwise, it is only weakly symmetric. Contractible Wilson loops remain strong in all cases. The SWSSB column lists the orders established here: $G^{(0)}$-SWSSB is detected by bilocal charge correlators, while $\Rep(G)^{(1)}$-SWSSB is detected by contractible closed magnetic ribbons. The latter is distinct from the $\widetilde A_g$-resolved membrane order.}
\label{tab:2d-boundary-summary}
\end{table*}

\section{Conclusion and discussion}
\label{sec:discussion}

We have introduced a holographic construction of pure and mixed group-based cluster states from $D(G)$ quantum double ground states in one higher spatial dimension. A unit-width slab with complementary rough and smooth boundaries yields the pure cluster state, while retaining a boundary layer of a thicker slab and tracing out the bulk produces mixed states. The retained boundary determines which local cluster-state constraints survive, while the distant boundary and the chosen bulk ground state determine the additional global constraints. This construction gives a bulk interpretation of the strong and weak symmetries of the boundary mixed states.

For one-dimensional boundaries, rough and smooth boundary conditions preserve complementary string orders and enforce strong $\Rep(G)$ and $G$ symmetries, respectively. Different distant boundaries and bulk logical states can then produce bRDMs with the same local constraints but different strong or weak realizations of the other symmetry. The construction applies to arbitrary finite groups, including non-Abelian groups for which $\Rep(G)$ is non-invertible. In the cases studied here, when both symmetries are strong, our linear and fidelity correlators establish SWSSB in one of the two symmetry sectors.

We further extend the construction to two-dimensional boundary states with $G^{(0)}$ and $\Rep(G)^{(1)}$ symmetries. Rough boundaries preserve electric string order, and their strong-$G^{(0)}$ states exhibit SWSSB. Smooth boundaries preserve magnetic membrane order and exhibit $\Rep(G)^{(1)}$-SWSSB, detected by closed magnetic ribbons. This result holds in every winding sector and survives their mixtures, even when mixing weakens the noncontractible Wilson-loop symmetries.

These results connect mixed-state SPT order and SWSSB to the boundary conditions and logical states of a topologically ordered parent. The one-dimensional boundary states and the two-dimensional boundary states in each fixed winding sector also admit local decoherence constructions, relating the bulk partial trace to processes acting directly on the cluster states. The resulting mixtures of symmetry sectors motivate our commutation-based definition of weak non-invertible symmetry.

More broadly, this work provides a way to understand mixed-state order through the geometry and topological structure of a pure-state parent. It explains how strong and weak symmetries, SPT order, and SWSSB can arise within a common construction, and how their realization can be controlled by boundary conditions and bulk logical states. By extending this picture to non-Abelian groups and higher-form symmetries, our results provide a starting point for exploring mixed-state phases beyond conventional group symmetries.

\begin{acknowledgments}
We thank Tyler Ellison, Andy Lucas, Adrian Po, Xue-Yang Song, and Nat Tantivasadakarn for stimulating discussions. This research was supported in part by the National Science Foundation under Grant No. PHY-2309135 through the Kavli Institute for Theoretical Physics (KITP) and was conducted in part at the Aspen Center for Physics, which is supported by National Science Foundation Grant No. PHY-2210452. J.-H. Z. acknowledges the faculty startup fund from Westlake University and the Croucher Innovation Award CIA25SC02 and the Area of Excellence scheme AoE/P-604/25R-C (to X.-Y. Song). Z.B. acknowledges support from the National Science Foundation under Award No.~DMR-2339319 and partial support from a Quantum SuperSEED grant (ICDS\_QS25\_029093) from the Institute for Computational and Data Sciences at the Pennsylvania State University. Y.Y. acknowledges support from the National Science Foundation under Award No.~DMR-2439118 and from Cottrell Scholar Award No.~CS-CSA-2026-068. We thank OpenAI for providing access through the ChatGPT for Academic Researchers program and acknowledge the use of its tools for scientific discussions and manuscript editing. 
\end{acknowledgments}

\appendix

\section{SymTFT interpretation and unfolding}

\label{sec:slab_symtft}

In this part, we describe the SymTFT description for the 1D $G$-cluster chain. Consider the 2D quantum double model $D(G) \simeq \mathcal Z(\mathrm{Vec}_G) \simeq \mathcal Z(\Rep(G))$, where $\mathrm{Vec}_G$ is the fusion category of $G$-graded vector spaces. Its electric-condensing boundary supports $G$-labeled magnetic defects with fusion category $\mathrm{Vec}_G$, whereas its magnetic-condensing boundary supports electric Wilson lines with fusion category $\Rep(G)$, as in Sec.~\ref{sec:slab_general}.

\begin{figure*}[t]
\centering
\begin{tikzpicture}[scale=0.85]
\node[anchor=west,font=\bfseries] at (-0.3,3.05) {(a)};
\node[anchor=west] at (0.25,3.05) {folded: $D(G)\boxtimes\overline{D(G)}$};
\fill[sheetB] (0,0.35) -- (2.7,0.35) -- ++(\dx,\dy) -- ++(-2.7,0) -- cycle;
\draw[edg]   (0,0.35) -- (2.7,0.35) -- ++(\dx,\dy) -- ++(-2.7,0) -- cycle;
\fill[sheetE]
   (2.7,0.35) .. controls (3.95,0.35) and (3.95,1.75) .. (2.7,1.75)
   -- ++(\dx,\dy)
   .. controls ($(3.95,1.75)+(\dx,\dy)$) and ($(3.95,0.35)+(\dx,\dy)$) .. ($(2.7,0.35)+(\dx,\dy)$)
   -- cycle;
\draw[edg] (2.7,0.35) .. controls (3.95,0.35) and (3.95,1.75) .. (2.7,1.75);
\draw[edg] ($(2.7,0.35)+(\dx,\dy)$) .. controls ($(3.95,0.35)+(\dx,\dy)$) and ($(3.95,1.75)+(\dx,\dy)$) .. ($(2.7,1.75)+(\dx,\dy)$);
\fill[sheetT] (0,1.75) -- (2.7,1.75) -- ++(\dx,\dy) -- ++(-2.7,0) -- cycle;
\draw[edg]   (0,1.75) -- (2.7,1.75) -- ++(\dx,\dy) -- ++(-2.7,0) -- cycle;
\node[font=\footnotesize] at (1.35,1.94) {$D(G)$};
\node[font=\footnotesize] at (1.35,0.52) {$\overline{D(G)}$};
\draw[ebar] (0,1.75) -- ++(\dx,\dy);
\draw[mbar] (0,0.35) -- ++(\dx,\dy);
\node[ebnd,anchor=east,font=\footnotesize] at (-0.12,1.86) {e-cond.};
\node[mbnd,anchor=east,font=\footnotesize] at (-0.12,0.46) {m-cond.};
\node[cpl!85!black,anchor=west,align=left,font=\footnotesize]
      at (4.6,1.05) {cluster state b.c.:\\[-1pt]$\mathcal A_{\mathrm{diag}}=\bigoplus_a a\boxtimes\bar a$};
\draw[-{Latex[length=3mm]},line width=1.1pt,gray] (7.95,1.15) -- (9.15,1.15);
\node[gray!45!black,font=\footnotesize] at (8.55,1.45) {unfold};
\node[anchor=west,font=\bfseries] at (10.4,3.05) {(b)};
\node[anchor=west] at (10.95,3.05) {unfolded: a single $D(G)$};
\fill[sheetT] (10.7,0.95) -- (15.5,0.95) -- ++(\dx,\dy) -- ++(-4.8,0) -- cycle;
\draw[edg]   (10.7,0.95) -- (15.5,0.95) -- ++(\dx,\dy) -- ++(-4.8,0) -- cycle;
\node[font=\footnotesize] at (13.1,1.14) {$D(G)$};
\draw[ebar] (10.7,0.95) -- ++(\dx,\dy);
\draw[mbar] (15.5,0.95) -- ++(\dx,\dy);
\node[ebnd,anchor=east,font=\footnotesize] at (10.58,1.06) {e-cond.};
\node[mbnd,anchor=west,font=\footnotesize] at (16.24,1.35) {m-cond.};
\draw[cpl,dashed,line width=1.0pt] (13.0,0.95) -- ++(\dx,\dy);
\node[cpl!85!black,font=\footnotesize,anchor=north] at (13.0,0.88) {fold};
\end{tikzpicture}
\caption{Folded and unfolded SymTFT descriptions of the
one-dimensional cluster construction. (a) Folding reverses the
orientation of the second layer and gives
$D(G)\boxtimes\overline{D(G)}$. The diagonal boundary condenses
$\mathcal A_{\mathrm{diag}}=\bigoplus_a a\boxtimes\bar a$, with $a$ running
over the simple anyons of $D(G)$. Electric- and magnetic-condensing
boundaries terminate the remaining free ends. (b) Unfolding through the
transparent diagonal boundary gives a single $D(G)$ slab with the same
complementary boundaries as in Fig.~\ref{fig:slab_cluster}.}
\label{fig:folding}
\end{figure*}
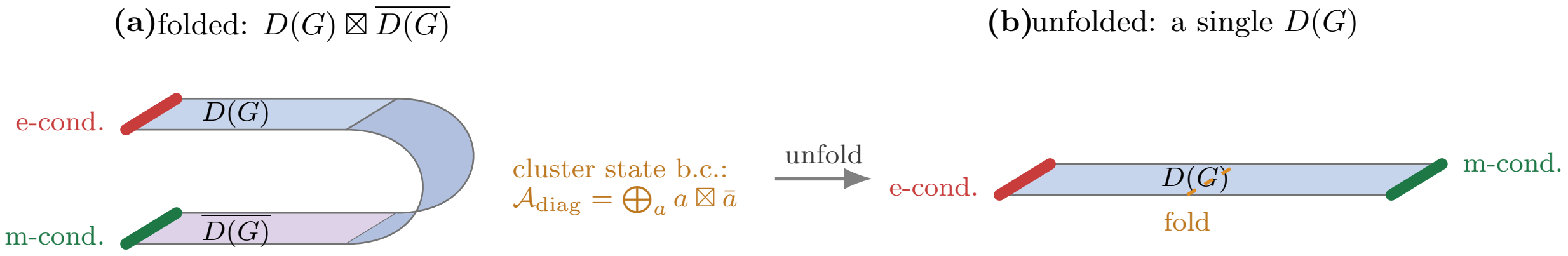

The cluster chain carries the product symmetry $\mathcal S=\mathrm{Vec}_G\boxtimes\Rep(G)$ of
Eq.~\eqref{eq:full_symmetry}. Strictly speaking, its SymTFT bulk is given by
\begin{equation}
    \mathcal Z(\mathcal S)=\mathcal Z(\mathrm{Vec}_G)\boxtimes\mathcal Z(\Rep(G))\simeq D(G)\boxtimes D(G).
\label{eq:doubled-center}
\end{equation}
The strict SymTFT description keeps the $G$ and $\Rep(G)$ sectors explicit as the two topological layers in Fig.~\ref{fig:folding}(a). Folding reverses the orientation of the second layer and turns the bulk into $D(G)\boxtimes\overline{D(G)}$. The symmetry boundary are described by the electric-condensing boundary on the top layer, and magnetic-condensing boundary on the bottom layer. The physical boundary condition which corresponds to the cluster state is the diagonal gapped boundary
\begin{equation}
    \mathcal A_{\mathrm{diag}}=\bigoplus_a a\boxtimes\bar a,
\label{eq:diagonal-condensate}
\end{equation}
where $a$ runs over the simple anyons of $D(G)$ and $\bar a$ is the corresponding antiparticle in the orientation-reversed layer.

The role of the diagonal condensate is particularly clear when the two symmetry sectors are kept on separate layers. In Fig.~\ref{fig:folding}(a), the upper \(D(G)\) layer terminates on an electric-condensing symmetry boundary. Electric charges are condensed there, leaving the \(G\)-labelled magnetic defects that generate the \(\mathrm{Vec}_G\) symmetry. The lower layer terminates on a magnetic-condensing symmetry boundary. Magnetic fluxes are condensed there, leaving the electric Wilson lines labelled by \(\Gamma\in\Rep(G)\). Thus, the \(G\) symmetry is represented by magnetic lines in the upper layer, while the \(\Rep(G)\) symmetry is represented by electric lines in the lower layer. The diagonal condensate makes the interface between the two layers transparent: a topological line approaching from either layer can pass into the other. This transmission allows the symmetry associated with one layer to probe the endpoint of a truncated symmetry line in the other. 

Consider a truncated \(\Rep(G)\) symmetry line in the lower layer. For a fixed representation \(\Gamma\), this is the open electric Wilson line appearing in the symmetry-resolved string-order parameter \(\hat S_Z^{(i,j)}(\Gamma)\) of Eq.~\eqref{eq:SZ1d-resolved}. Its endpoint carries an electric charge in the representation \(\Gamma\). A magnetic line labelled by \(g\), initially in the upper layer, can pass through the diagonal boundary and cross this electric endpoint in the lower layer. The crossing is the usual charge--flux interaction in \(D(G)\): the \(g\)-flux acts on the electric charge through the representation \(\Gamma(g)\). The endpoint of the truncated \(\Rep(G)\) symmetry line therefore carries a nontrivial \(G\) charge. This is the decorated-domain-wall response of the cluster state. The important point is not only that the electric and magnetic lines have a nontrivial crossing, but that the diagonal physical boundary allows lines belonging to the two initially separate symmetry layers to meet. The dual response is obtained by truncating the \(G\) symmetry line in the upper layer. Its endpoints are \(g\)-flux defects. An electric Wilson line labelled by \(\Gamma\) can pass from the lower layer through the diagonal boundary and detect such an endpoint through the same charge--flux action \(\Gamma(g)\). This gives the endpoint response encoded by the symmetry-resolved string $\hat S_{X,S}^{(i,j)}(g)$ introduced in Sec.~\ref{sec:slab_general}. Hence, the endpoint created by truncating either symmetry carries charge under the symmetry supported by the opposite layer. For Abelian \(G\), this response reduces to the character \(\chi_\Gamma(g)\), while for \(G=\mathbb Z_2\) it gives the mutual-braiding sign \(M_{e,m}=-1\) obtained in Sec.~\ref{sec:slab_toric}. For non-Abelian \(G\), the electric endpoint carries a \(d_\Gamma\)-dimensional multiplet on which the transferred \(G\) line acts through \(\Gamma(g)\).

Finally, the transparency of the diagonal boundary allows the folded geometry to be unfolded into the single \(D(G)\) slab shown in Fig.~\ref{fig:folding}(b). After unfolding, the transfer of a line between the upper and lower layers becomes the continuous propagation of that line through the slab. Panel (a) makes the coupling between the \(G\) and \(\Rep(G)\) symmetry sectors explicit, whereas panel (b) gives the corresponding lattice realization developed in Secs.~\ref{sec:slab_toric}--\ref{sec:slab_2d}.

\section{Type-II strange correlator from bulk topological order}\label{sec:sc}

The holographic construction in Sec.~\ref{sec:z2-rough-smooth-trace} realizes $\rho_{\mathrm{I}}$ as the bRDM of a higher-dimensional topologically ordered state with a charge-condensed retained boundary. On the boundary chain, both $S_e$ and $S_m$ are strong symmetries of $\rho_{\mathrm I}$, as shown in Sec.~\ref{sec:z2-rough-smooth-trace}; these symmetries descend from higher-form operators in the topologically ordered bulk. Charge condensation also produces the decorated-domain-wall structure of the mixed-state symmetry-protected topological (mSPT) state. At the fixed point, this order is diagnosed by a long-ranged type-II strange correlator. Its operator structure arises from the projected boundary image of a closed bulk $X$-type Wilson loop.

The mSPT state $\rho_{\mathrm{I}}$ in Eq.~\eqref{eq:roughsmooth-rrdm} can be diagnosed by the type-II strange correlator
\begin{align}\label{eq:sc}
    C_{\mathrm{II}}(r,r')
    =
    \frac{
    \Tr\!\left[
    \rho_{\mathrm{tri}}\,
    X_e(r)X_e(r')\,
    \rho_{\mathrm{I}}\,
    X_e(r)X_e(r')
    \right]
    }{
    \Tr\!\left[
    \rho_{\mathrm{tri}}\rho_{\mathrm{I}}
    \right]
    } .
\end{align}
Here $v$ and $e$ denote the vertical and horizontal qubits of the boundary chain, respectively, and
$\ket{\mathrm{tri}}:=\bigotimes_v\ket{+}_v\otimes\bigotimes_e\ket{0}_e$,
with $X_v\ket{+}_v=\ket{+}_v$ and $Z_e\ket{0}_e=\ket{0}_e$. The reference density matrix is
$\rho_{\mathrm{tri}}:=\ketbra{\mathrm{tri}}{\mathrm{tri}}$ and is invariant under both $S_e$ and $S_m$. Because $S_e=\prod_e Z_e$, a single $X_e(r)$ carries the strong $S_e$ charge, while the pair $X_e(r)X_e(r')$ is neutral.

\begin{figure}
    \centering
\includegraphics[width=0.8\linewidth]{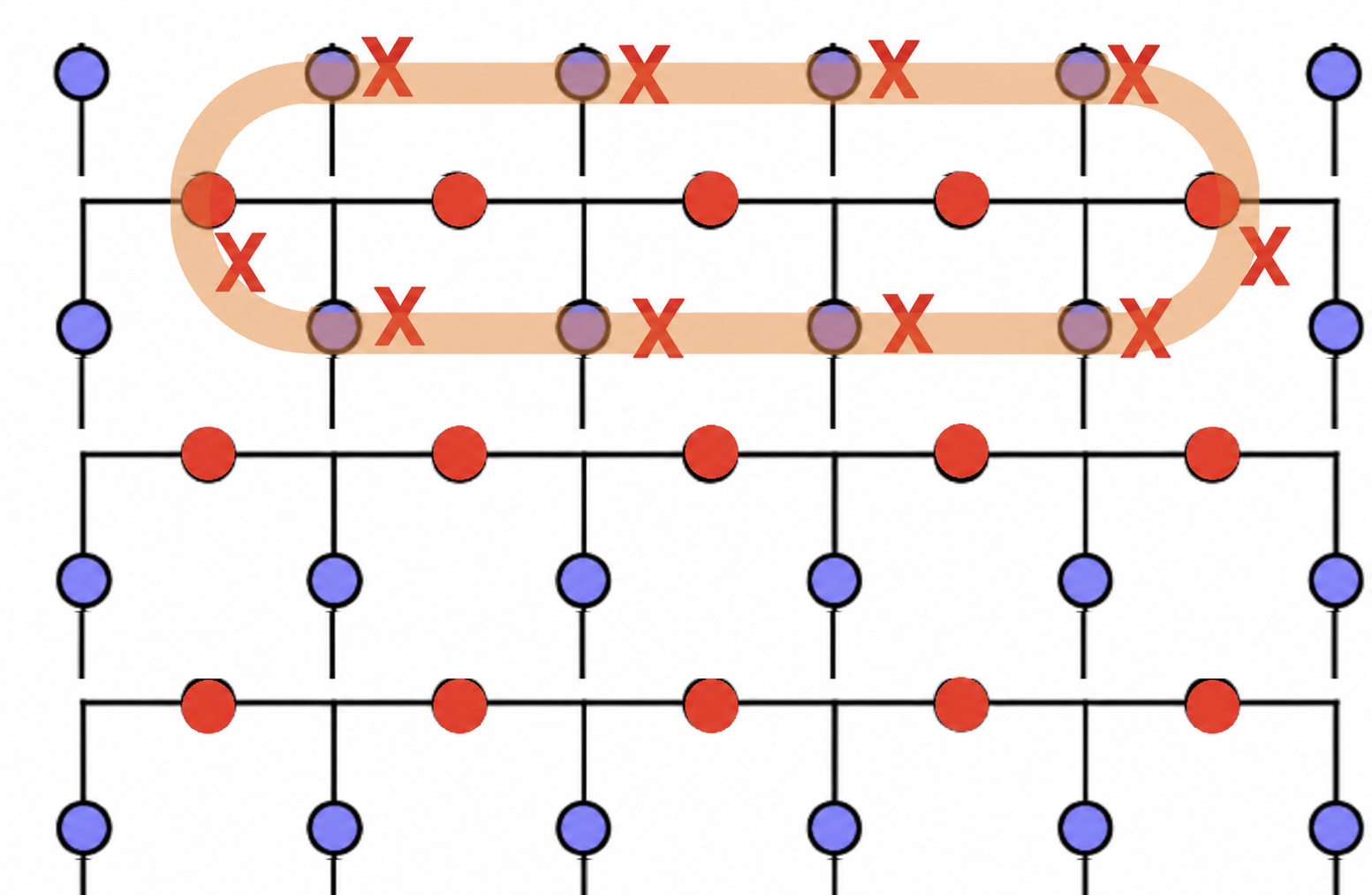}
\caption{A closed bulk $X$-type Wilson loop $W_x$ in the $Z_2$ topological ordered state. This is the pre-projection bulk operator; after the interlayer and boundary projections described below, its doubled insertion has the boundary Wilson-line endpoint image $X_e(r)X_e(r')$ in each Choi layer.}
    \label{loop}
\end{figure}

Let $\gamma_x$ be the closed set of bulk edges shown in Fig.~\ref{loop} and define the bulk Wilson loop
$W_x:=\prod_{e\in\gamma_x}X_e$. Before projection, $W_x$ is a closed operator in the two-dimensional toric-code bulk, not the boundary two-point operator that appears in Eq.~\eqref{eq:sc}. Take $\ket{\Psi_{\mathrm{TC}}}$ to be the unique rough--smooth slab ground state whose boundary reduction is $\rho_{\mathrm{I}}$ in Eq.~\eqref{eq:roughsmooth-rrdm}, and choose $\gamma_x$ so that $\langle\Psi_{\mathrm{TC}}|W_x|\Psi_{\mathrm{TC}}\rangle\neq0$. Write its density matrix as $\rho_{\mathrm{bulk}}:=\ketbra{\Psi_{\mathrm{TC}}}{\Psi_{\mathrm{TC}}}$. Under the Choi isomorphism, its vectorization is the bilayer state
\[
|\rho_{\mathrm{bulk}}\rangle\rangle = |\Psi_{\mathrm{TC}}\rangle^{1} \otimes |\Psi_{\mathrm{TC}}^{*}\rangle^{2},
\]
where superscripts $1$ and $2$ denote the ket and bra layers, respectively. Complex conjugation in the second layer follows from the standard vectorization convention and is immaterial for a toric-code ground state written in a real basis.

For each discarded bulk qubit $q\in T$, define the interlayer EPR state
$\ket{\mathrm{EPR}}_{q^1q^2}:=(\ket{00}+\ket{11})/\sqrt{2}$. Contracting the two Choi layers qudit by qudit with these states implements the bulk trace, up to an overall normalization. Let $V_\partial$ denote the top-row boundary vertex qubits and define
\[
\begin{gathered}
P_T:=\bigotimes_{q\in T}\bra{\mathrm{EPR}}_{q^1q^2},
\\
P_{\partial X}:=\bigotimes_{i=1}^{2}\bigotimes_{v\in V_\partial}\bra{+}_{v^i},
\\
P:=P_{\partial X}P_T
\end{gathered}.
\]
Thus $P_T$ contracts the discarded bulk, while $P_{\partial X}$ fixes the boundary vertex qubits to $X_v^i=1$ in both Choi layers. The resulting, generally unnormalized, post-projection state is
\[
|\widetilde{\rho}_{\mathrm{bulk}}\rangle\rangle = P|\rho_{\mathrm{bulk}}\rangle\rangle .
\]
Let $O:=X_e(r)X_e(r')$, and let $W_x^i$ denote the bulk loop in Choi layer $i$. Under $P$, the paired $X$ operators on discarded qubits are absorbed by the EPR contractions, while the boundary vertex factors are absorbed by the $\langle+|$ contractions. Only the two horizontal endpoint operators remain in each layer. Consequently, 
\begin{equation} 
P(W_x^1W_x^2)=(O\otimes O)P. 
\end{equation}
For the chosen loop, $W_x\rho_{\mathrm{bulk}}W_x=\rho_{\mathrm{bulk}}$, so Eq.~(B2) implies $(O\otimes O)|\widetilde\rho_{\mathrm{bulk}}\rangle\rangle=|\widetilde\rho_{\mathrm{bulk}}\rangle\rangle$. To obtain the strange correlator, we contract the remaining horizontal legs with $|0_H\rangle:=\bigotimes_e|0\rangle_e$, the horizontal component of the reference state. Since the vertical reference factors are already included in $P$, Eq.~(B1) becomes
\begin{equation} 
C_{\mathrm{II}}(r,r')=\frac{\langle0_H|\otimes\langle0_H|(O\otimes O)|\widetilde\rho_{\mathrm{bulk}}\rangle\rangle}{\langle0_H|\otimes\langle0_H|\widetilde\rho_{\mathrm{bulk}}\rangle\rangle}=1. 
\end{equation}
The EPR normalization factors cancel between numerator and denominator. The denominator is nonzero: Eq.~\eqref{eq:roughsmooth-rrdm} gives $\operatorname{Tr}(\rho_{\mathrm{tri}}\rho_{\mathrm I})=2^{2-2L}$ for a periodic chain of $L$ unit cells. Thus the projected bulk-loop identity yields an exactly long-ranged type-II strange correlator at the fixed point.

\section{mSPT on the boundary of higher-dimensional \texorpdfstring{$\mathbb Z_2$}{Z2} topological order}

This appendix illustrates the two-dimensional boundary reductions of Sec.~IV for $G=\mathbb Z_2$. We compare vertex-$X$ and vertex-$Z$ dephasing of the cluster state, emphasizing the surviving symmetry constraints and the decomposition of the vertex-$X$-dephased state into toric-code states with background charges.

We consider the two-dimensional cluster state on a square lattice, with vertex spins $v$ placed on the lattice vertices and edge spins $e$ located at the centers of the links. The corresponding cluster Hamiltonian is
\bea
\label{eq:2dcluster}
H = - \sum_v \left( X_v \prod_{ e \ni v}X_e \right) -\sum_e \left(Z_e \prod_{v\in e} Z_v\right).
\eea
Here $v\in e$ means that $v$ is one of the two endpoints of $e$. The first stabilizer couples a vertex spin to its four incident edge spins, whereas the second couples an edge spin to its two endpoints.

The two protecting symmetries are the global $\mathbb Z_2^{(0)}$ action on the vertex spins and the $\mathbb Z_2^{(1)}$ action on closed loops of edge spins:
\bea
\label{eq:1-formd}
\mathbb Z_2^{(0)} : X_{\text{vertex}} = \prod_v X_v, \\
\mathbb Z_2^{(1)} : Z_\gamma= \prod_{e \in \gamma} Z_e .
\eea
For the local $\mathbb Z_2^{(1)}$ generators considered below, $\gamma$ bounds a collection of plaquettes. When this model is embedded as the retained boundary of a 3D topologically ordered state, the eigenvalues of winding loops are supplied by the bulk logical sector; the intrinsic cluster fixed point used here lies in the trivial-holonomy sector. The ground state of Eq.~\eqref{eq:2dcluster}, denoted by $\ket{\psi_{\mathrm{cl}}}$, is a pure SPT fixed point protected jointly by these symmetries. Let $N_v$ be the number of vertices. The decorated-domain-wall structure is manifest in the normalized wavefunction:
\begin{equation}
\begin{aligned}
|\psi_{\mathrm{cl}}\rangle
&=\frac{1}{2^{N_v/2}}\sum_{\{Z_v\}}
\bigotimes_v|Z_v\rangle\\
&\quad\otimes\bigotimes_e
\left|Z_e=\prod_{v\in e}Z_v\right\rangle.
\end{aligned}
\end{equation}
A vertex configuration fixes its domain walls through $\prod_{v\in e}Z_v$, and the edge spin on $e$ records the corresponding $\mathbb Z_2^{(1)}$ charge.

First apply complete vertex-$X$ dephasing and denote the output by $\rho_X$:
\bea
\rho_X = \mathcal E_X[\ketbra{\psi_{\mathrm{cl}}}{\psi_{\mathrm{cl}}}],
\eea
where
\bea
\label{eq:vertexXdephasing2d}
\mathcal E_X = \prod_v \mathcal E_{v,X}, \qquad
\mathcal E_{v,X}[\rho] = \frac{1}{2}\rho + \frac{1}{2}X_v \rho X_v .
\eea

On the cluster state, vertex-$X$ dephasing is equivalent to dephasing the edge-star operators $\prod_{e\ni v}X_e$. The resulting state retains strong $\mathbb Z_2^{(1)}$ symmetry and exhibits SWSSB, as shown by the loop correlators below. In particular, let $\gamma_y^*$ be a closed path on the dual lattice winding once around the $x$ direction, and define the magnetic loop
\begin{equation} 
W_x(y):=\prod_{e\text{ crossed by }\gamma_y^*}X_e. 
\end{equation}
The product runs over original-lattice edges crossed by the dual path. This operator preserves every plaquette flatness constraint and anticommutes with a transverse winding Wilson loop $Z_\gamma$ that intersects $\gamma_y^*$ once, exhibiting its $\mathbb Z_2^{(1)}$ charge. For two disjoint homologous dual loops bounding a strip $A$, with both $A$ and its complement nonempty, the fixed-point correlators are
\begin{equation} 
\begin{aligned} 
\operatorname{Tr}\!\left[\rho_XW_x(y)W_x(y')\right]&=0,\\ F\!\left(\rho_X,W_x(y)W_x(y')\rho_XW_x(y)W_x(y')\right)&=1. 
\label{eq:oneFormFidelityTest}
\end{aligned} 
\end{equation}
The loop pair equals the product of edge-star operators inside $A$ and leaves $\rho_X$ invariant, giving unit fidelity. Its linear expectation vanishes because the background star eigenvalues are uniformly distributed subject only to their global even-parity constraint. The coexistence of vanishing linear order and long-ranged fidelity order diagnoses $\mathbb Z_2^{(1)}$-SWSSB.

The density matrix has an exact decomposition into vertex-$X$ configurations and conditional toric-code states. Since the product of all edge-star operators on the torus is the identity, only configurations satisfying $\prod_v x_v=1$ occur: 
\begin{equation} \label{eq:1-form} 
\begin{aligned} 
\rho_X={}&\frac{1}{2^{N_v-1}}\sum_{\substack{\{x_v=\pm1\}\\\prod_v x_v=1}}|\{x_v\}\rangle\langle\{x_v\}|_v\\ &\quad\otimes|\mathrm{TC}(\{x_v\})\rangle\langle\mathrm{TC}(\{x_v\})|_e. 
\end{aligned} 
\end{equation}
Here $|\{x_v\}\rangle_v$ is a vertex-spin configuration in the $X$ basis. The normalized state $|\mathrm{TC}(\{x_v\})\rangle_e$ has edge-star eigenvalues $\prod_{e\ni v}X_e=x_v$, trivial plaquette fluxes, and eigenvalue $+1$ for the two fundamental winding Wilson loops. These conditions uniquely specify the conditional edge state. All $2^{N_v-1}$ allowed charge configurations occur with equal weight.

This state is exactly the $G=\mathbb Z_2$ specialization of $\rho_{2s}^{\mathrm{vac}}$ in Sec.~IV~C. It arises from a smooth retained boundary with either a rough distant boundary or a smooth distant boundary in the trivial-winding sector. Both $\mathbb Z_2^{(0)}$ and $\mathbb Z_2^{(1)}$ are strong symmetries, with the latter exhibiting SWSSB as diagnosed by the linear and fidelity correlators above.

Alternatively, one can apply a complete dephasing of vertex-$Z$ to the same cluster fixed point:
\bea
\rho_Z = \mathcal E_Z[\ketbra{\psi_{\mathrm{cl}}}{\psi_{\mathrm{cl}}}],
\eea
where
\bea
\mathcal E_Z = \prod_v \mathcal E_{v,Z},
\qquad
\mathcal E_{v,Z}[\rho] = \frac{1}{2}\rho + \frac{1}{2} Z_v \rho Z_v .
\eea
Each $Z_v$ is charged under $X_{\mathrm{vertex}}$, so this channel converts the $\mathbb Z_2^{(0)}$ symmetry from strong to weak-only, while its commutation with every $Z_\gamma$ preserves the strong $\mathbb Z_2^{(1)}$ symmetry. The resulting mixed-state cluster state is
\begin{equation}
\begin{aligned}
\rho_Z
&=\frac{1}{2^{N_v}}\sum_{\{Z_v\}}
\ketbra{\{Z_v\}}{\{Z_v\}}_v\\
&\quad\otimes\bigotimes_e
\ketbra{Z_e=\prod_{v\in e}Z_v}{Z_e=\prod_{v\in e}Z_v}.
\end{aligned}
\end{equation}
Here $\{Z_v\}$ ranges over classical vertex-spin configurations, and each edge qubit records the corresponding domain wall through $Z_e=\prod_{v\in e}Z_v$.

The state $\rho_Z$ has the same surviving local $Z$ constraints as the Abelian rough-boundary reductions in Sec.~IV. These local constraints alone, however, do not determine the full bRDM: the distant boundary and the bulk logical state determine whether an additional global constraint survives. The vertical-qudit-dephased state $\rho_Z$ corresponds to the fixed-holonomy rough--rough case, with weak $G^{(0)}$ and strong $\Rep(G)^{(1)}$ symmetry. By contrast, both the complementary rough--smooth parent and the invariant rough--rough parent retain an additional strong $G^{(0)}$ constraint and yield the horizontal-qudit-dephased representative. Thus, matching the surviving local projectors must be supplemented by matching the global symmetry constraints.

\section{Two $G$ actions and their boundary realizations}
\label{app:two-G-actions}

The unit-width cluster model admits two $G$ symmetry actions. They are both useful, but their extensions to a finite-width slab have different supports. We explain this distinction here and write out the bulk factors that accompany the boundary operators.

With the conventions of Sec.~\ref{sec:slab_general}, the two actions are
\begin{align}
S_g&=\prod_i\vx_{v_i}^g,\label{eq:app-Sg}\\
\widetilde S_g&=\left(\prod_i\lx_{v_i}^g\right)\left(\prod_i\bx_{h_i}^g\right),
\label{eq:app-Stildeg}
\end{align}
where $\bx^g=\vx^g\lx^g$. In the group basis, $S_g$ sends $a_i\mapsto ga_i$ on the vertical qudits and leaves the horizontal variables unchanged. By contrast, $\widetilde S_g$ sends $a_i\mapsto a_i g^{-1}$ and $h_i\mapsto gh_i g^{-1}$. It is the product of the $g$-resolved vertex transformations around the periodic chain. Both actions preserve the unit-width Hamiltonian and its cluster ground state~\cite{Fechisin2025}.

The two families commute, $[S_g,\widetilde S_k]=0$, because left and right multiplication commute. Their product at the same group element,
\begin{equation}
S_g\widetilde S_g=\prod_i\bx_{v_i}^g\bx_{h_i}^g,
\end{equation}
conjugates all group variables simultaneously. This action is already generated by the two $G$ symmetries and is distinct from the additional controlled $\operatorname{Inn}(G)$ symmetry discussed in Ref.~\cite{Fechisin2025}. For Abelian $G$, conjugation is trivial and $\widetilde S_g=S_{g^{-1}}$.

To describe the finite-width extensions, we use the same local edge conventions as in the unit-width model. For the formulas below, place the rough boundary above the bulk and the smooth boundary below it, with horizontal edges pointing right and vertical edges pointing down. Reflecting the slab and reversing the affected edge variables gives the equivalent description for the other boundary placement.

\paragraph{Rough boundary.}
The retained strip contains the dangling vertical edges $v_i$ and the horizontal edges $h_i$ immediately below them. The action $S_g$ remains a symmetry supported entirely on this strip: it commutes with the adjacent vertex transformations and preserves the boundary flatness constraints.

The extension of $\widetilde S_g$ is seen directly from the vertex terms. At width one, the vertex at the lower end of $v_i$ has only three incident edges. At finite width, it also meets a downward edge $w_i$ entering the bulk, so its transformation becomes
\begin{equation}
X_i^g=\lx_{h_{i-1}}^g\lx_{v_i}^g\vx_{h_i}^g\vx_{w_i}^g.
\end{equation}
Multiplying these transformations around the boundary gives
\begin{equation}
\prod_iX_i^g=\widetilde S_g\left(\prod_i\vx_{w_i}^g\right).
\label{eq:app-rough-completion}
\end{equation}
The factor $\prod_i\vx_{w_i}^g$ acts on the next vertical layer, which belongs to the traced region. Thus, the same vertex-product construction that gives $\widetilde S_g$ at width one acquires an explicit bulk factor at finite width.

\paragraph{Smooth boundary.}
Here the horizontal edges $h_i$ lie on the physical boundary, and the retained vertical edges $v_i$ end on its vertices. These vertices still have only three incident edges, so their transformations remain
\begin{equation}
X_i^g=\lx_{h_{i-1}}^g\lx_{v_i}^g\vx_{h_i}^g.
\end{equation}
Their periodic product is therefore $\widetilde S_g$, with no bulk factor.

To obtain an extension of $S_g$, consider instead the row of bulk vertices at the upper ends of $v_i$. Denote the horizontal edges in this row by $u_i$ and the vertical edges entering it from above by $w_i$. The corresponding vertex transformations are
\begin{equation}
X_{i,\mathrm{bulk}}^g=\lx_{u_{i-1}}^g\lx_{w_i}^g\vx_{u_i}^g\vx_{v_i}^g.
\end{equation}
Their product gives
\begin{equation}
\prod_iX_{i,\mathrm{bulk}}^g=S_g\left(\prod_i\bx_{u_i}^g\lx_{w_i}^g\right).
\label{eq:app-smooth-completion}
\end{equation}
The left actions on $v_i$ reproduce $S_g$, while the remaining factors act on the neighboring bulk row. This is a concrete extension of the unit-width action to a symmetry of the finite-width slab.

These expressions explain the boundary-adapted choices $S_g^{\mathrm r}=S_g$ and $S_g^{\mathrm s}=\widetilde S_g$ used in the main text. The distinction concerns the support needed to realize each action. The bulk extensions above are not unique; in particular, for Abelian $G$, the two boundary actions already coincide up to inversion, so either can be realized without additional bulk support.

\section{Character-resolved zero-form fidelity diagnostic}
\label{app:zeroFormFidelityDerivation}

We now derive the $G^{(0)}$ channel formulas used in Sec.~\ref{sec:2d}. The calculation applies to an arbitrary finite group $G$ and uses the horizontal-qudit dephasing representation of $\rho_{2r}^{\mathrm{I}}$ given there.

Let $N_v:=|\mathsf V|$ be the number of vertical qudits. For a vertical configuration $\bm a=\{a_{\mathbf r}\}$, define its horizontal record by
\begin{equation}
h_{\mathbf r,\mu}(\bm a)
:=a_{\mathbf r}^{-1}a_{\mathbf r+\hat\mu}.
\label{eq:horizontalRecordAppendix}
\end{equation}
Eq.~\eqref{eq:2dClusterGroupBasis} then reads
\begin{equation}
\ket{C_{2d}}
=\frac{1}{|G|^{N_v/2}}
\sum_{\bm a}\ket{\bm a}_{\mathsf V}
\ket{\bm h(\bm a)}_{\mathsf H}.
\label{eq:2dClusterGroupBasisAppendix}
\end{equation}
Complete group-basis dephasing of the horizontal qudits removes a matrix element $\ket{\bm a}\!\bra{\bm b}$ unless $\bm h(\bm a)=\bm h(\bm b)$. On a connected lattice, this equality holds precisely when the two vertical configurations differ by one common left multiplication:
\begin{equation}
\bm h(\bm a)=\bm h(\bm b)
\quad\Longleftrightarrow\quad
\exists\,k\in G:\ b_{\mathbf r}=k a_{\mathbf r}
\quad(\forall\,\mathbf r).
\label{eq:globalLeftOrbitCondition}
\end{equation}
Indeed, equality of the horizontal records on an edge implies
$b_{\mathbf r+\hat\mu}a_{\mathbf r+\hat\mu}^{-1}
=b_{\mathbf r}a_{\mathbf r}^{-1}$; connectedness propagates the same $k$ across the lattice.

Let $\mathcal H_{\mathrm{flat}}:=\{\bm h(\bm a)\}$ be the set of horizontal records. It has $|G|^{N_v-1}$ elements. For each $\bm h\in\mathcal H_{\mathrm{flat}}$, choose one representative $\bm a(\bm h)$ and define the normalized orbit state
\begin{equation}
\ket{\Omega_{\bm h}}
:=\frac{1}{\sqrt{|G|}}\sum_{k\in G}
\ket{k\bm a(\bm h)}_{\mathsf V}.
\label{eq:globalLeftOrbitState}
\end{equation}
The bRDM therefore has the orthogonal block decomposition
\begin{equation}
\rho_{2r}^{\mathrm{I}}
=\frac{1}{|\mathcal H_{\mathrm{flat}}|}
\sum_{\bm h\in\mathcal H_{\mathrm{flat}}}
\ketbra{\Omega_{\bm h}}{\Omega_{\bm h}}_{\mathsf V}
\otimes\ketbra{\bm h}{\bm h}_{\mathsf H}.
\label{eq:rough2dChannelBlockDecomposition}
\end{equation}

For distinct vertical qudits $x$ and $y$, set
$u(\bm a):=a_xa_y^{-1}$ and
$f_\Gamma(u):=\chi_\Gamma(u)/d_\Gamma$. Under a common left multiplication, $u\mapsto kuk^{-1}$, so the character is constant on each block in Eq.~\eqref{eq:rough2dChannelBlockDecomposition}. If $u_{\bm h}:=u(\bm a(\bm h))$, then
\begin{equation}
Q_\Gamma(x,y)
\ket{\Omega_{\bm h}}_{\mathsf V}\ket{\bm h}_{\mathsf H}
=f_\Gamma(u_{\bm h})
\ket{\Omega_{\bm h}}_{\mathsf V}\ket{\bm h}_{\mathsf H}.
\label{eq:QGammaActsOnOrbitBlock}
\end{equation}
The different $\bm h$ blocks are mutually orthogonal. Consequently,
\begin{align}
\Tr\!\left[\rho_{2r}^{\mathrm{I}}Q_\Gamma(x,y)\right]
&=\frac{1}{|\mathcal H_{\mathrm{flat}}|}
\sum_{\bm h}f_\Gamma(u_{\bm h}),
\label{eq:zeroFormBlockLinear}\\
\left\lVert
\sqrt{\rho_{2r}^{\mathrm{I}}}
Q_\Gamma(x,y)
\sqrt{\rho_{2r}^{\mathrm{I}}}
\right\rVert_1
&=\frac{1}{|\mathcal H_{\mathrm{flat}}|}
\sum_{\bm h}|f_\Gamma(u_{\bm h})|.
\label{eq:zeroFormBlockTraceNorm}
\end{align}

Every horizontal record has exactly $|G|$ representatives, and $f_\Gamma$ is constant on those representatives. We may therefore replace either block average by a uniform average over all vertical configurations. For fixed $x\ne y$, the map $\bm a\mapsto u=a_xa_y^{-1}$ takes every value in $G$ equally often. Eqs.~\eqref{eq:zeroFormBlockLinear} and \eqref{eq:zeroFormBlockTraceNorm} reduce to
\begin{align}
\Tr\!\left[\rho_{2r}^{\mathrm{I}}Q_\Gamma(x,y)\right]
&=\frac{1}{|G|d_\Gamma}\sum_{u\in G}\chi_\Gamma(u)=0,
\label{eq:zeroFormLinearAppendix}\\
\left\lVert
\sqrt{\rho_{2r}^{\mathrm{I}}}
Q_\Gamma(x,y)
\sqrt{\rho_{2r}^{\mathrm{I}}}
\right\rVert_1^2
&=\left[
\frac{1}{|G|d_\Gamma}\sum_{u\in G}|\chi_\Gamma(u)|
\right]^2>0.
\label{eq:zeroFormFidelityAppendix}
\end{align}
The first equality follows from character orthogonality for every nontrivial irrep. The second is positive because the identity element contributes $|\chi_\Gamma(1_G)|=d_\Gamma$. Neither expression depends on the separation between $x$ and $y$.

For a one-dimensional irrep, $Q_\Gamma(x,y)$ is unitary and Eq.~\eqref{eq:zeroFormFidelityAppendix} is the squared Uhlmann fidelity between $\rho_{2r}^{\mathrm{I}}$ and its conjugated image. For $d_\Gamma>1$, $Q_\Gamma$ is generally nonunitary, and the same expression is the unnormalized trace-norm fidelity correlator defined in Eq.~\eqref{eq:nonAbelianGfidelity2d}. 

More generally, we can show that the ordinary correlation function vanishes at large separations for any local operators carrying a nontrivial $G$ charge. Recall that both $\rho_{\mathrm I}$ and $\rho_{2r}^{\mathrm I}$ are obtained by independently dephasing the horizontal qudits of the corresponding pure cluster states. The latter can be prepared from a product state by a finite-depth local unitary circuit, where the vertical qudits are initialized in $|G|^{-1/2}\sum_{a\in G}\ket{a}$ and the horizontal qudits in $\ket{1_G}$, followed by controlled multiplications that generate the horizontal labels $a_r^{-1}a_s$. Since the subsequent dephasing also acts locally and independently, the correlation function of any two sufficiently separated local operators factorizes,
\begin{equation}
\langle O_x O_y^\dagger\rangle=\langle O_x\rangle\langle O_y^\dagger\rangle.
\end{equation}
For operators transforming under a nontrivial irrep of $G$, the one-point functions vanish by $G$ symmetry. Together with the nonzero long-distance fidelity correlators obtained above, this establishes the fixed-point $G$-SWSSB diagnostic in both one and two dimensions.

\section{Closed-ribbon fidelity and open-ribbon endpoint response for non-invertible 1-form symmetry}
\label{app:nonAbelianOneFormFidelity}

This appendix derives the magnetic-ribbon responses used in Sec.~\ref{sec:2d}. We first obtain the vacuum bRDM from the bulk wavefunction and express it as a uniform mixture of flat boundary connections. In this basis, the normalized closed-ribbon channel preserves the state, while the coherent ribbon has vanishing expectation value. We then extend these results to arbitrary winding sectors and their mixtures. Finally, we derive the Wilson-loop response to an open ribbon and show that its endpoint excitations give zero fidelity with the original flat state.

\paragraph{Boundary reduction and the local twirl.}
Let $\mathcal G$ be the connected cubic graph of the slab, with vertex set $\mathcal V_{\mathrm{slab}}$. Gauge averaging the all-identity edge configuration gives the canonical trivial-holonomy ground state
\begin{equation}
\ket{\widetilde\Phi_{\mathrm{vac}}}
=\frac{1}{|G|^{(|\mathcal V_{\mathrm{slab}}|-1)/2}}
\sum_{[\bm x]\in G^{\mathcal V_{\mathrm{slab}}}/G}
\bigotimes_{e:r\to s}\ket{x_r^{-1}x_s}_e.
\label{eq:pureGaugeVacuumWavefunction}
\end{equation}
The quotient identifies vertex potentials related by a common left multiplication, $\bm x\mapsto k\bm x$. Since $\mathcal G$ is connected, distinct orbits give distinct edge configurations, fixing the normalization above. The state satisfies every vertex constraint and has trivial holonomy around all plaquette and winding loops. Conversely, requiring the vacuum Wilson-loop eigenvalues $\chi_\Gamma(g)=d_\Gamma$ for every irrep forces a winding holonomy $g$ to be the identity, since
\begin{equation}
|G|\delta_{g,1_G}
=\sum_{\Gamma\in\Rep(G)}d_\Gamma\chi_\Gamma(g)
=\sum_{\Gamma\in\Rep(G)}d_\Gamma^2
=|G|.
\label{eq:regularCharacterDetectsIdentity}
\end{equation}

We split the vertex potentials according to the entanglement cut. The retained boundary graph is connected, as is the discarded subgraph containing the first traced layer and the remaining bulk vertices. Write $a_{\mathbf r}$ for the potentials adjacent to the retained horizontal edges, $t_{\mathbf r}$ for those on the first traced layer, and $\bm b$ for the remaining discarded potentials. The retained edge labels are
\begin{equation}
q_{\mathbf r}=t_{\mathbf r}^{-1}a_{\mathbf r},
\qquad
h_{\mathbf r\mathbf s}=a_{\mathbf r}^{-1}a_{\mathbf s}.
\label{eq:smoothCutPotentialLabels}
\end{equation}
For fixed $\bm t$, summing over the $a$ variables gives the normalized retained state $\ket{\Phi_{\bm t}}$ defined in Eq.~\eqref{eq:smoothVacuumSchmidtBlocks}. If $N_T$ is the number of potentials in $\bm b$, the corresponding discarded state is
\begin{equation}
\ket{\Xi_{\bm t}}
:=\frac{1}{|G|^{N_T/2}}
\sum_{\bm b}\ket{\mathcal E_T(\bm t,\bm b)},
\label{eq:discardedSchmidtState}
\end{equation}
where $\mathcal E_T(\bm t,\bm b)$ denotes the complete group-basis edge configuration in the discarded region.

Two discarded edge configurations agree precisely when their vertex potentials differ by a common left multiplication:
\begin{equation}
(\bm t',\bm b')=k(\bm t,\bm b)
\label{eq:discardedFrameOrbitCondition}
\end{equation}
for some $k\in G$. This follows by propagating the equality of edge labels through the connected discarded graph. Thus, $\ket{\Xi_{\bm t}}$ and $\ket{\Xi_{\bm t'}}$ have disjoint support for distinct orbits $[\bm t]$, and are identical within the same orbit after relabelling $\bm b$:
\begin{equation}
\langle\Xi_{\bm t'}|\Xi_{\bm t}\rangle
=\delta_{[\bm t'],[\bm t]}.
\label{eq:discardedSchmidtOrthogonality}
\end{equation}
Together with the orthogonality of the retained states, this gives the Schmidt decomposition
\begin{equation}
\ket{\widetilde\Phi_{\mathrm{vac}}}
=\frac{1}{|G|^{(N-1)/2}}
\sum_{[\bm t]}
\ket{\Phi_{\bm t}}_R\ket{\Xi_{\bm t}}_{\mathsf T},
\label{eq:smoothVacuumSchmidtDecomposition}
\end{equation}
where $N=|\mathsf V|$ is the number of retained vertical qudits. Tracing out $\mathsf T$ yields the uniform mixture in Eq.~\eqref{eq:smoothVacuumSchmidtBlocks}.

Each retained state can also be obtained by left multiplication on the vertical qudits of the pure cluster state:
\begin{equation}
\ket{\Phi_{\bm t}}
=\left(
\prod_{\mathbf r}
\vx_{v_{\mathbf r}}^{t_{\mathbf r}^{-1}}
\right)\ket{C_{2d}}.
\label{eq:smoothSchmidtBlockAsLeftAction}
\end{equation}
The independent twirl in Eq.~\eqref{eq:Xdecoherence2d} counts each common-left-multiplication orbit $|G|$ times and therefore produces the same normalized bRDM. Moreover, $[\vx^s,\lx^g]=0$ on each vertical qudit, so every Kraus operator preserves the surviving vertex constraints.

\paragraph{Flat-connection basis and ribbon components.}
To evaluate the ribbon responses, introduce a vertex-invariant variable on each oriented horizontal edge:
\begin{equation}
u_{\mathbf r\mathbf s}
:=q_{\mathbf r}h_{\mathbf r\mathbf s}q_{\mathbf s}^{-1}.
\label{eq:openRibbonBoundaryConnection}
\end{equation}
For fixed $\bm q$, the map between $\bm h$ and $\bm u$ is bijective. It therefore defines a unitary change of basis,
\begin{equation}
W\ket{\bm q,\bm h}
:=\ket{\bm q,\bm u}.
\label{eq:openRibbonBasisTransformation}
\end{equation}
Using Eq.~\eqref{eq:smoothCutPotentialLabels}, we obtain
\begin{equation}
\begin{aligned}
u_{\mathbf r\mathbf s}
&=t_{\mathbf r}^{-1}t_{\mathbf s},\\
W\ket{\Phi_{\bm t}}
&=\ket{+_G}_{\mathsf V}^{\otimes N}
\otimes\ket{\bm u(\bm t)}_{\mathsf H},
\end{aligned}
\label{eq:openRibbonTransformedSchmidtBlock}
\end{equation}
where $\ket{+_G}:=|G|^{-1/2}\sum_{g\in G}\ket g$. The bRDM consequently factorizes as
\begin{equation}
\begin{aligned}
W\rho_{2s}^{\mathrm{vac}}W^\dagger
&=\ketbra{+_G}{+_G}_{\mathsf V}^{\otimes N}
\otimes\rho_{\mathrm{flat},0},\\
\rho_{\mathrm{flat},0}
&:=\frac{1}{|G|^{N-1}}
\sum_{[\bm t]}
\ketbra{\bm u(\bm t)}{\bm u(\bm t)}.
\end{aligned}
\label{eq:openRibbonFlatStateFactorization}
\end{equation}
The horizontal factor is a uniform mixture of connections with trivial holonomy around every contractible and winding loop.

We use the standard pure-magnetic ribbon components~\cite{Kitaev2003,BombinMartinDelgado2008,SongZhang2025HigherFormSWSSB}. For a conjugacy class $C$, choose a representative $r_C$ and define
\begin{equation}
Z_C:=\{k\in G:kr_C=r_Ck\}.
\label{eq:ribbonCentralizer}
\end{equation}
Choose $p_i\in G$ such that $c_i=p_i r_Cp_i^{-1}$ runs over the elements of $C$. For an open or closed ribbon $\zeta$, let $F_\zeta^{h,g}$ be Kitaev's elementary ribbon operator acting on the horizontal $u$ variables. Its labels specify the magnetic and electric ribbon data. The pure-magnetic components are
\begin{equation}
F^C_{\zeta,ii'}
:=\frac{1}{|Z_C|}
\sum_{k\in Z_C}
F_\zeta^{\,c_i^{-1},\,p_i k p_{i'}^{-1}},
\qquad i,i'=1,\ldots,|C|.
\label{eq:ribbonComponents}
\end{equation}
Their action on the original boundary variables is obtained by undoing the basis transformation:
\begin{equation}
\widetilde F^C_{\zeta,ii'}
:=W^\dagger\!\left(
\mathbb I_{\mathsf V}\otimes F^C_{\zeta,ii'}
\right)W.
\label{eq:ribbonBoundaryPullback}
\end{equation}
This transformation supplies the dependence on the vertical labels required for a non-Abelian group.

For a fixed $i$, the group element $p_i k p_{i'}^{-1}$ in Eq.~\eqref{eq:ribbonComponents} runs over all elements of $G$ exactly once as we sum over $i'$ and $k\in Z_C$. To see this, for any $g\in G$, the relation $g=p_i k p_{i'}^{-1}$ uniquely determines $i'$ through $c_{i'}=g^{-1}c_i g$ and hence fixes $k=p_i^{-1}gp_{i'}\in Z_C$. Using the orthogonality of the elementary ribbon operators, we obtain
\begin{equation}
\sum_{i'}\left(F^C_{\zeta,ii'}\right)^\dagger F^C_{\zeta,ii'}=\frac{1}{|Z_C|^2}\sum_{g\in G}F_\zeta^{1_G,g}=\frac{1}{|Z_C|^2}\mathbb I.
\end{equation}
The same result holds when we reverse the order of the two ribbon operators. Summing over the $|C|$ choices of $i$ therefore gives
\begin{equation}
\begin{aligned}
\sum_{i,i'}
\left(F^C_{\zeta,ii'}\right)^\dagger
F^C_{\zeta,ii'}
&=\frac{|C|}{|Z_C|^2}\mathbb I,\\
\sum_{i,i'}
F^C_{\zeta,ii'}
\left(F^C_{\zeta,ii'}\right)^\dagger
&=\frac{|C|}{|Z_C|^2}\mathbb I.
\end{aligned}
\label{eq:ribbonComponentCompleteness}
\end{equation}
Hence the normalized component map
\begin{equation}
\widehat{\mathcal M}_\zeta^C[\sigma]
:=\frac{|Z_C|^2}{|C|}
\sum_{i,i'}
\widetilde F^C_{\zeta,ii'}\,
\sigma\,
\left(\widetilde F^C_{\zeta,ii'}\right)^\dagger
\label{eq:normalizedRibbonChannel}
\end{equation}
is completely positive, trace preserving, and unital.

\paragraph{Closed-ribbon response.}
Let $\xi_R$ be a closed ribbon bounding a proper nonempty disk. Denote by $P_{\mathrm{flat},0}$ the projector onto the flat, trivial-winding configurations in Eq.~\eqref{eq:openRibbonFlatStateFactorization}, so that
\begin{equation}
\rho_{\mathrm{flat},0}
=\frac{P_{\mathrm{flat},0}}
{\Tr P_{\mathrm{flat},0}}.
\label{eq:flatStateProjectorForm}
\end{equation}
On this support, the direct-loop holonomy is trivial, so only elementary ribbon operators with second label $1_G$ contribute. The condition $p_i k p_{i'}^{-1}=1_G$, with $k\in Z_C$, requires $i=i'$ and $k=1_G$. Thus,
\begin{equation}
\begin{aligned}
F^C_{\xi_R,ii'}P_{\mathrm{flat},0}
&=\frac{\delta_{ii'}}{|Z_C|}
U_iP_{\mathrm{flat},0},\\
U_i&:=F_{\xi_R}^{c_i^{-1},1_G}.
\end{aligned}
\label{eq:closedRibbonRestrictedAction}
\end{equation}
Since the connection is flat and $\xi_R$ is contractible, we can choose a gauge in which all link variables on and inside the loop are $1_G$. In this gauge, the closed magnetic ribbon acts as a uniform gauge transformation on the vertices inside the loop. The actions on the two ends of each internal link cancel, leaving only the links crossing the loop modified. This operation preserves the flatness condition and can be undone by inserting the inverse flux. Moreover, both winding loops can be chosen outside $\xi_R$, so their holonomies remain unchanged. Thus, each $U_i$ permutes the flat configurations within the same winding sector. In particular, $U_iP_{\mathrm{flat},0}U_i^\dagger=P_{\mathrm{flat},0}$. The normalized component map in the $u$ variables therefore satisfies
\begin{equation}
\begin{aligned}
&\frac{|Z_C|^2}{|C|}
\sum_{i,i'}
F^C_{\xi_R,ii'}P_{\mathrm{flat},0}
\left(F^C_{\xi_R,ii'}\right)^\dagger\\
&\qquad=\frac{1}{|C|}
\sum_iU_iP_{\mathrm{flat},0}U_i^\dagger
=P_{\mathrm{flat},0}.
\end{aligned}
\label{eq:closedRibbonFixesFlatProjector}
\end{equation}
Combining this identity with Eqs.~\eqref{eq:openRibbonFlatStateFactorization} and \eqref{eq:ribbonBoundaryPullback} gives
\begin{equation}
\widehat{\mathcal M}_{\xi_R}^C
[\rho_{2s}^{\mathrm{vac}}]
=\rho_{2s}^{\mathrm{vac}}.
\label{eq:closedRibbonFixesBRDMAppendix}
\end{equation}
The closed-ribbon fidelity is therefore unity in the vacuum sector.

The coherent ribbon has a different response. Define $F_{\xi_R}^C:=\sum_iF_{\xi_R,ii}^C$. For $C\neq\{1_G\}$, each $c_i$ is nontrivial, and $U_i$ changes at least one boundary-edge label by multiplication with a conjugate of $c_i^{-1}$. It therefore has no fixed group-basis configuration in the flat subspace. Equation~\eqref{eq:closedRibbonRestrictedAction} then implies
\begin{equation}
\begin{aligned}
\Tr\!\left[
\rho_{2s}^{\mathrm{vac}}
\widetilde F_{\xi_R}^{C}
\right]&=0,\\
\widetilde F_{\xi_R}^{C}
&:=W^\dagger
\left(\mathbb I_{\mathsf V}\otimes F_{\xi_R}^{C}\right)W.
\end{aligned}
\label{eq:closedRibbonLinearZeroAppendix}
\end{equation}
In fact, the vanishing linear expectation and unit fidelity can also be seen directly for each individual ribbon component. Recall that for $C\neq\{1_G\}$, each $U_i$ permutes the flat configurations without leaving any configuration unchanged. Since $\rho_{\mathrm{flat},0}$ is a uniform mixture of these configurations, we have
\begin{equation}
\begin{aligned}
\Tr\!\left[\rho_{\mathrm{flat},0}U_i\right]&=0,\\
F\!\left(\rho_{\mathrm{flat},0},U_i\rho_{\mathrm{flat},0}U_i^\dagger\right)&=1.
\end{aligned}
\end{equation}
Thus, the same ribbon component exhibits both a vanishing linear expectation value and unit fidelity at arbitrary loop size.

The argument extends to any winding sector $\lambda$. Let $P_{\mathrm{flat},\lambda}$ project onto the flat $u$-connections in that sector. Since $\xi_R$ is contractible, its direct-loop holonomy remains trivial, and Eq.~\eqref{eq:closedRibbonRestrictedAction} holds with $P_{\mathrm{flat},0}$ replaced by $P_{\mathrm{flat},\lambda}$. Each $U_i$ permutes the configurations within that sector and has no fixed configurations for nontrivial $C$. The channel therefore preserves the normalized sector state, while the coherent expectation remains zero. By linearity, both properties extend to arbitrary mixtures of sectors. Channel invariance then gives unit fidelity, proving all three relations in Eq.~\eqref{eq:smooth-sector-mixture-loop-order-2d}.

\paragraph{Open-ribbon endpoint response.}
Cutting the ribbon open gives $\eta:s_0\to s_1$, whose components create point-like fluxes in $C$ and $C^{-1}$ at the two endpoints. Let $\ell_0$ enclose only $s_0$, oriented to measure $C$. The $q$ factors in Eq.~\eqref{eq:openRibbonBoundaryConnection} cancel around the closed contour up to conjugation, so $B_\Gamma(\ell_0)$ measures the character of the $u$-holonomy. If $P_{\mathrm{vac}}$ projects onto the flat, trivial-winding sector in the original boundary variables, the ribbon algebra gives
\begin{equation}
\frac{B_\Gamma(\ell_0)}{d_\Gamma}
\widetilde F^C_{\eta,ii'}P_{\mathrm{vac}}
=
\frac{\chi_\Gamma(C)}{d_\Gamma}
\widetilde F^C_{\eta,ii'}P_{\mathrm{vac}}.
\label{eq:openRibbonCrossingAppendix}
\end{equation}
Reversing the contour orientation replaces $C$ by $C^{-1}$. For nontrivial $C$, at least one irrep has $\chi_\Gamma(C)\neq d_\Gamma$, so the Wilson-loop response detects the endpoint flux. This proves Eq.~\eqref{eq:openRibbonWilsonCrossing}.

For completeness, the endpoint excitations also determine the open-ribbon fidelity. Every component maps the flux-free input into an orthogonal endpoint-flux sector, implying
\begin{equation}
\sqrt{\rho_{2s}^{\mathrm{vac}}}\,
\widehat{\mathcal M}_\eta^C
[\rho_{2s}^{\mathrm{vac}}]\,
\sqrt{\rho_{2s}^{\mathrm{vac}}}=0.
\label{eq:openRibbonZeroOverlap}
\end{equation}
The Uhlmann fidelity therefore vanishes:
\begin{equation}
F\!\left(
\rho_{2s}^{\mathrm{vac}},
\widehat{\mathcal M}_\eta^C
[\rho_{2s}^{\mathrm{vac}}]
\right)=0,
\qquad C\neq\{1_G\}.
\label{eq:openRibbonFidelityZero}
\end{equation}
This zero overlap reflects the endpoint flux excitations. It is consistent with the unit closed-ribbon fidelity: the closed ribbon has no endpoints, and its channel preserves the uniform mixture within each flat winding sector.

\paragraph{Abelian check.}
For $G=\mathbb Z_2$ and its nontrivial conjugacy class, the ribbon has a single component:
\begin{equation}
F^C_{\zeta,11}=\frac{1}{2}X_\zeta,
\qquad
\widehat{\mathcal M}_\zeta^C[\sigma]
=X_\zeta\sigma X_\zeta.
\label{eq:ZTwoRibbonReduction}
\end{equation}
Here $X_\zeta$ acts on the horizontal $u$ qudits, with the channel on the original boundary variables obtained by conjugating with $W$. A contractible closed $X$ ribbon preserves flatness and the winding sector, giving unit fidelity. An open $X$ ribbon flips the two endpoint flatness eigenvalues and gives zero fidelity. The construction thus reproduces the open- and closed-ribbon responses of the toric-code diagnostic in Ref.~\cite{SangLessaMongGroverWangHsieh2025}. 
\bibliography{references}

\begin{thebibliography}{108}%
\makeatletter
\providecommand \@ifxundefined [1]{%
 \@ifx{#1\undefined}
}%
\providecommand \@ifnum [1]{%
 \ifnum #1\expandafter \@firstoftwo
 \else \expandafter \@secondoftwo
 \fi
}%
\providecommand \@ifx [1]{%
 \ifx #1\expandafter \@firstoftwo
 \else \expandafter \@secondoftwo
 \fi
}%
\providecommand \natexlab [1]{#1}%
\providecommand \enquote  [1]{``#1''}%
\providecommand \bibnamefont  [1]{#1}%
\providecommand \bibfnamefont [1]{#1}%
\providecommand \citenamefont [1]{#1}%
\providecommand \href@noop [0]{\@secondoftwo}%
\providecommand \href [0]{\begingroup \@sanitize@url \@href}%
\providecommand \@href[1]{\@@startlink{#1}\@@href}%
\providecommand \@@href[1]{\endgroup#1\@@endlink}%
\providecommand \@sanitize@url [0]{\catcode `\\12\catcode `\$12\catcode
  `\&12\catcode `\#12\catcode `\^12\catcode `\_12\catcode `\%12\relax}%
\providecommand \@@startlink[1]{}%
\providecommand \@@endlink[0]{}%
\providecommand \url  [0]{\begingroup\@sanitize@url \@url }%
\providecommand \@url [1]{\endgroup\@href {#1}{\urlprefix }}%
\providecommand \urlprefix  [0]{URL }%
\providecommand \Eprint [0]{\href }%
\providecommand \doibase [0]{https://doi.org/}%
\providecommand \selectlanguage [0]{\@gobble}%
\providecommand \bibinfo  [0]{\@secondoftwo}%
\providecommand \bibfield  [0]{\@secondoftwo}%
\providecommand \translation [1]{[#1]}%
\providecommand \BibitemOpen [0]{}%
\providecommand \bibitemStop [0]{}%
\providecommand \bibitemNoStop [0]{.\EOS\space}%
\providecommand \EOS [0]{\spacefactor3000\relax}%
\providecommand \BibitemShut  [1]{\csname bibitem#1\endcsname}%
\let\auto@bib@innerbib\@empty
%</preamble>
\bibitem [{\citenamefont {Gu}\ and\ \citenamefont {Wen}(2009)}]{GuWen2009}%
  \BibitemOpen
  \bibfield  {author} {\bibinfo {author} {\bibfnamefont {Z.-C.}\ \bibnamefont
  {Gu}}\ and\ \bibinfo {author} {\bibfnamefont {X.-G.}\ \bibnamefont {Wen}},\
  }\bibfield  {title} {\bibinfo {title} {Tensor-entanglement-filtering
  renormalization approach and symmetry-protected topological order},\ }\href
  {https://doi.org/10.1103/PhysRevB.80.155131} {\bibfield  {journal} {\bibinfo
  {journal} {Physical Review B}\ }\textbf {\bibinfo {volume} {80}},\ \bibinfo
  {pages} {155131} (\bibinfo {year} {2009})},\ \Eprint
  {https://arxiv.org/abs/0903.1069} {arXiv:0903.1069 [cond-mat.str-el]}
  \BibitemShut {NoStop}%
\bibitem [{\citenamefont {Pollmann}\ \emph {et~al.}(2010)\citenamefont
  {Pollmann}, \citenamefont {Turner}, \citenamefont {Berg},\ and\ \citenamefont
  {Oshikawa}}]{Pollmann2010}%
  \BibitemOpen
  \bibfield  {author} {\bibinfo {author} {\bibfnamefont {F.}~\bibnamefont
  {Pollmann}}, \bibinfo {author} {\bibfnamefont {A.~M.}\ \bibnamefont
  {Turner}}, \bibinfo {author} {\bibfnamefont {E.}~\bibnamefont {Berg}},\ and\
  \bibinfo {author} {\bibfnamefont {M.}~\bibnamefont {Oshikawa}},\ }\bibfield
  {title} {\bibinfo {title} {Entanglement spectrum of a topological phase in
  one dimension},\ }\href {https://doi.org/10.1103/PhysRevB.81.064439}
  {\bibfield  {journal} {\bibinfo  {journal} {Physical Review B}\ }\textbf
  {\bibinfo {volume} {81}},\ \bibinfo {pages} {064439} (\bibinfo {year}
  {2010})},\ \Eprint {https://arxiv.org/abs/0910.1811} {arXiv:0910.1811
  [cond-mat.str-el]} \BibitemShut {NoStop}%
\bibitem [{\citenamefont {Chen}\ \emph {et~al.}(2011)\citenamefont {Chen},
  \citenamefont {Gu},\ and\ \citenamefont {Wen}}]{ChenGuWen2011}%
  \BibitemOpen
  \bibfield  {author} {\bibinfo {author} {\bibfnamefont {X.}~\bibnamefont
  {Chen}}, \bibinfo {author} {\bibfnamefont {Z.-C.}\ \bibnamefont {Gu}},\ and\
  \bibinfo {author} {\bibfnamefont {X.-G.}\ \bibnamefont {Wen}},\ }\bibfield
  {title} {\bibinfo {title} {Classification of gapped symmetric phases in
  one-dimensional spin systems},\ }\href
  {https://doi.org/10.1103/PhysRevB.83.035107} {\bibfield  {journal} {\bibinfo
  {journal} {Physical Review B}\ }\textbf {\bibinfo {volume} {83}},\ \bibinfo
  {pages} {035107} (\bibinfo {year} {2011})},\ \Eprint
  {https://arxiv.org/abs/1008.3745} {arXiv:1008.3745 [cond-mat.str-el]}
  \BibitemShut {NoStop}%
\bibitem [{\citenamefont {Pollmann}\ \emph {et~al.}(2012)\citenamefont
  {Pollmann}, \citenamefont {Berg}, \citenamefont {Turner},\ and\ \citenamefont
  {Oshikawa}}]{Pollmann2012}%
  \BibitemOpen
  \bibfield  {author} {\bibinfo {author} {\bibfnamefont {F.}~\bibnamefont
  {Pollmann}}, \bibinfo {author} {\bibfnamefont {E.}~\bibnamefont {Berg}},
  \bibinfo {author} {\bibfnamefont {A.~M.}\ \bibnamefont {Turner}},\ and\
  \bibinfo {author} {\bibfnamefont {M.}~\bibnamefont {Oshikawa}},\ }\bibfield
  {title} {\bibinfo {title} {Symmetry protection of topological phases in
  one-dimensional quantum spin systems},\ }\href
  {https://doi.org/10.1103/PhysRevB.85.075125} {\bibfield  {journal} {\bibinfo
  {journal} {Physical Review B}\ }\textbf {\bibinfo {volume} {85}},\ \bibinfo
  {pages} {075125} (\bibinfo {year} {2012})},\ \Eprint
  {https://arxiv.org/abs/0909.4059} {arXiv:0909.4059 [cond-mat.str-el]}
  \BibitemShut {NoStop}%
\bibitem [{\citenamefont {Chen}\ \emph {et~al.}(2013)\citenamefont {Chen},
  \citenamefont {Gu}, \citenamefont {Liu},\ and\ \citenamefont
  {Wen}}]{ChenGuLiuWen2013}%
  \BibitemOpen
  \bibfield  {author} {\bibinfo {author} {\bibfnamefont {X.}~\bibnamefont
  {Chen}}, \bibinfo {author} {\bibfnamefont {Z.-C.}\ \bibnamefont {Gu}},
  \bibinfo {author} {\bibfnamefont {Z.-X.}\ \bibnamefont {Liu}},\ and\ \bibinfo
  {author} {\bibfnamefont {X.-G.}\ \bibnamefont {Wen}},\ }\bibfield  {title}
  {\bibinfo {title} {Symmetry-protected topological orders and the group
  cohomology of their symmetry group},\ }\href
  {https://doi.org/10.1103/PhysRevB.87.155114} {\bibfield  {journal} {\bibinfo
  {journal} {Physical Review B}\ }\textbf {\bibinfo {volume} {87}},\ \bibinfo
  {pages} {155114} (\bibinfo {year} {2013})},\ \Eprint
  {https://arxiv.org/abs/1106.4772} {arXiv:1106.4772 [cond-mat.str-el]}
  \BibitemShut {NoStop}%
\bibitem [{\citenamefont {Bhardwaj}\ and\ \citenamefont
  {Tachikawa}(2018)}]{BhardwajTachikawa2018}%
  \BibitemOpen
  \bibfield  {author} {\bibinfo {author} {\bibfnamefont {L.}~\bibnamefont
  {Bhardwaj}}\ and\ \bibinfo {author} {\bibfnamefont {Y.}~\bibnamefont
  {Tachikawa}},\ }\bibfield  {title} {\bibinfo {title} {On finite symmetries
  and their gauging in two dimensions},\ }\href
  {https://doi.org/10.1007/JHEP03(2018)189} {\bibfield  {journal} {\bibinfo
  {journal} {Journal of High Energy Physics}\ }\textbf {\bibinfo {volume}
  {2018}},\ \bibinfo {pages} {189} (\bibinfo {year} {2018})},\ \Eprint
  {https://arxiv.org/abs/1704.02330} {arXiv:1704.02330 [hep-th]} \BibitemShut
  {NoStop}%
\bibitem [{\citenamefont {Chang}\ \emph {et~al.}(2019)\citenamefont {Chang},
  \citenamefont {Lin}, \citenamefont {Shao}, \citenamefont {Wang},\ and\
  \citenamefont {Yin}}]{Chang2019}%
  \BibitemOpen
  \bibfield  {author} {\bibinfo {author} {\bibfnamefont {C.-M.}\ \bibnamefont
  {Chang}}, \bibinfo {author} {\bibfnamefont {Y.-H.}\ \bibnamefont {Lin}},
  \bibinfo {author} {\bibfnamefont {S.-H.}\ \bibnamefont {Shao}}, \bibinfo
  {author} {\bibfnamefont {Y.}~\bibnamefont {Wang}},\ and\ \bibinfo {author}
  {\bibfnamefont {X.}~\bibnamefont {Yin}},\ }\bibfield  {title} {\bibinfo
  {title} {Topological defect lines and renormalization group flows in two
  dimensions},\ }\href {https://doi.org/10.1007/JHEP01(2019)026} {\bibfield
  {journal} {\bibinfo  {journal} {Journal of High Energy Physics}\ }\textbf
  {\bibinfo {volume} {2019}},\ \bibinfo {pages} {026} (\bibinfo {year}
  {2019})},\ \Eprint {https://arxiv.org/abs/1802.04445} {arXiv:1802.04445
  [hep-th]} \BibitemShut {NoStop}%
\bibitem [{\citenamefont {Thorngren}\ and\ \citenamefont
  {Wang}(2024)}]{ThorngrenWang2019}%
  \BibitemOpen
  \bibfield  {author} {\bibinfo {author} {\bibfnamefont {R.}~\bibnamefont
  {Thorngren}}\ and\ \bibinfo {author} {\bibfnamefont {Y.}~\bibnamefont
  {Wang}},\ }\bibfield  {title} {\bibinfo {title} {Fusion category symmetry.
  part i. anomaly in-flow and gapped phases},\ }\href
  {https://doi.org/10.1007/JHEP04(2024)132} {\bibfield  {journal} {\bibinfo
  {journal} {Journal of High Energy Physics}\ }\textbf {\bibinfo {volume}
  {2024}},\ \bibinfo {pages} {132} (\bibinfo {year} {2024})},\ \Eprint
  {https://arxiv.org/abs/1912.02817} {arXiv:1912.02817 [hep-th]} \BibitemShut
  {NoStop}%
\bibitem [{\citenamefont {Ji}\ and\ \citenamefont {Wen}(2020)}]{JiWen2019}%
  \BibitemOpen
  \bibfield  {author} {\bibinfo {author} {\bibfnamefont {W.}~\bibnamefont
  {Ji}}\ and\ \bibinfo {author} {\bibfnamefont {X.-G.}\ \bibnamefont {Wen}},\
  }\bibfield  {title} {\bibinfo {title} {Categorical symmetry and noninvertible
  anomaly in symmetry-breaking and topological phase transitions},\ }\href
  {https://doi.org/10.1103/PhysRevResearch.2.033417} {\bibfield  {journal}
  {\bibinfo  {journal} {Physical Review Research}\ }\textbf {\bibinfo {volume}
  {2}},\ \bibinfo {pages} {033417} (\bibinfo {year} {2020})},\ \Eprint
  {https://arxiv.org/abs/1912.13492} {arXiv:1912.13492 [cond-mat.str-el]}
  \BibitemShut {NoStop}%
\bibitem [{\citenamefont {Aasen}\ \emph {et~al.}(2020)\citenamefont {Aasen},
  \citenamefont {Fendley},\ and\ \citenamefont {Mong}}]{AasenFendleyMong2020}%
  \BibitemOpen
  \bibfield  {author} {\bibinfo {author} {\bibfnamefont {D.}~\bibnamefont
  {Aasen}}, \bibinfo {author} {\bibfnamefont {P.}~\bibnamefont {Fendley}},\
  and\ \bibinfo {author} {\bibfnamefont {R.~S.~K.}\ \bibnamefont {Mong}},\
  }\href {https://doi.org/10.48550/arXiv.2008.08598} {\bibinfo {title}
  {Topological defects on the lattice: Dualities and degeneracies}} (\bibinfo
  {year} {2020}),\ \Eprint {https://arxiv.org/abs/2008.08598} {arXiv:2008.08598
  [cond-mat.stat-mech]} \BibitemShut {NoStop}%
\bibitem [{\citenamefont {McDonough}\ \emph {et~al.}(2026)\citenamefont
  {McDonough}, \citenamefont {Zhang}, \citenamefont {Albert},\ and\
  \citenamefont {Lucas}}]{McDonough_2026}%
  \BibitemOpen
  \bibfield  {author} {\bibinfo {author} {\bibfnamefont {B.~T.}\ \bibnamefont
  {McDonough}}, \bibinfo {author} {\bibfnamefont {J.-H.}\ \bibnamefont
  {Zhang}}, \bibinfo {author} {\bibfnamefont {V.~V.}\ \bibnamefont {Albert}},\
  and\ \bibinfo {author} {\bibfnamefont {A.}~\bibnamefont {Lucas}},\
  }\href@noop {} {\bibinfo {title} {Calderbank–shor–steane codes on
  group-valued qudits}} (\bibinfo {year} {2026}),\ \Eprint
  {https://arxiv.org/abs/to appear} {to appear} \BibitemShut {NoStop}%
\bibitem [{\citenamefont {Radhakrishnan}\ \emph {et~al.}(2025)\citenamefont
  {Radhakrishnan}, \citenamefont {Sharon},\ and\ \citenamefont
  {Tantivasadakarn}}]{RadhakrishnanSharonTantivasadakarn2025}%
  \BibitemOpen
  \bibfield  {author} {\bibinfo {author} {\bibfnamefont {R.}~\bibnamefont
  {Radhakrishnan}}, \bibinfo {author} {\bibfnamefont {A.}~\bibnamefont
  {Sharon}},\ and\ \bibinfo {author} {\bibfnamefont {N.}~\bibnamefont
  {Tantivasadakarn}},\ }\href {https://doi.org/10.48550/arXiv.2510.09565}
  {\bibinfo {title} {Unveiling dynamical quantum error correcting codes via
  non-invertible symmetries}} (\bibinfo {year} {2025}),\ \Eprint
  {https://arxiv.org/abs/2510.09565} {arXiv:2510.09565 [quant-ph]} \BibitemShut
  {NoStop}%
\bibitem [{\citenamefont {Kibe}\ \emph {et~al.}(2024)\citenamefont {Kibe},
  \citenamefont {Mukhopadhyay},\ and\ \citenamefont
  {Padmanabhan}}]{KibeMukhopadhyayPadmanabhan2024}%
  \BibitemOpen
  \bibfield  {author} {\bibinfo {author} {\bibfnamefont {T.}~\bibnamefont
  {Kibe}}, \bibinfo {author} {\bibfnamefont {A.}~\bibnamefont {Mukhopadhyay}},\
  and\ \bibinfo {author} {\bibfnamefont {P.}~\bibnamefont {Padmanabhan}},\
  }\bibfield  {title} {\bibinfo {title} {Stabilizer code model with
  noninvertible symmetries: Strange fractons, confinement, and noncommutative
  and non-abelian fusion rules},\ }\href
  {https://doi.org/10.1103/PhysRevD.110.105019} {\bibfield  {journal} {\bibinfo
   {journal} {Physical Review D}\ }\textbf {\bibinfo {volume} {110}},\ \bibinfo
  {pages} {105019} (\bibinfo {year} {2024})},\ \Eprint
  {https://arxiv.org/abs/2309.10037} {arXiv:2309.10037 [hep-th]} \BibitemShut
  {NoStop}%
\bibitem [{\citenamefont {Hsin}\ and\ \citenamefont
  {Kobayashi}(2025)}]{HsinKobayashi2025}%
  \BibitemOpen
  \bibfield  {author} {\bibinfo {author} {\bibfnamefont {P.-S.}\ \bibnamefont
  {Hsin}}\ and\ \bibinfo {author} {\bibfnamefont {R.}~\bibnamefont
  {Kobayashi}},\ }\href {https://doi.org/10.48550/arXiv.2511.15783} {\bibinfo
  {title} {Automorphism in gauge theories: Higher symmetries and transversal
  non-clifford logical gates}} (\bibinfo {year} {2025}),\ \Eprint
  {https://arxiv.org/abs/2511.15783} {arXiv:2511.15783 [cond-mat.str-el]}
  \BibitemShut {NoStop}%
\bibitem [{\citenamefont {Fechisin}\ \emph {et~al.}(2025)\citenamefont
  {Fechisin}, \citenamefont {Tantivasadakarn},\ and\ \citenamefont
  {Albert}}]{Fechisin2025}%
  \BibitemOpen
  \bibfield  {author} {\bibinfo {author} {\bibfnamefont {C.}~\bibnamefont
  {Fechisin}}, \bibinfo {author} {\bibfnamefont {N.}~\bibnamefont
  {Tantivasadakarn}},\ and\ \bibinfo {author} {\bibfnamefont {V.~V.}\
  \bibnamefont {Albert}},\ }\bibfield  {title} {\bibinfo {title} {Noninvertible
  symmetry-protected topological order in a group-based cluster state},\ }\href
  {https://doi.org/10.1103/PhysRevX.15.011058} {\bibfield  {journal} {\bibinfo
  {journal} {Physical Review X}\ }\textbf {\bibinfo {volume} {15}},\ \bibinfo
  {pages} {011058} (\bibinfo {year} {2025})},\ \Eprint
  {https://arxiv.org/abs/2312.09272} {arXiv:2312.09272 [cond-mat.str-el]}
  \BibitemShut {NoStop}%
\bibitem [{\citenamefont {Jia}(2024)}]{Jia2024HopfCluster}%
  \BibitemOpen
  \bibfield  {author} {\bibinfo {author} {\bibfnamefont {Z.}~\bibnamefont
  {Jia}},\ }\bibfield  {title} {\bibinfo {title} {Generalized cluster states
  from hopf algebras: non-invertible symmetry and hopf tensor network
  representation},\ }\href {https://doi.org/10.1007/JHEP09(2024)147} {\bibfield
   {journal} {\bibinfo  {journal} {Journal of High Energy Physics}\ }\textbf
  {\bibinfo {volume} {2024}},\ \bibinfo {pages} {147} (\bibinfo {year}
  {2024})},\ \Eprint {https://arxiv.org/abs/2405.09277} {arXiv:2405.09277
  [quant-ph]} \BibitemShut {NoStop}%
\bibitem [{\citenamefont {Barkeshli}\ \emph {et~al.}(2024)\citenamefont
  {Barkeshli}, \citenamefont {Hsin},\ and\ \citenamefont
  {Kobayashi}}]{BarkeshliHsinKobayashi2024}%
  \BibitemOpen
  \bibfield  {author} {\bibinfo {author} {\bibfnamefont {M.}~\bibnamefont
  {Barkeshli}}, \bibinfo {author} {\bibfnamefont {P.-S.}\ \bibnamefont
  {Hsin}},\ and\ \bibinfo {author} {\bibfnamefont {R.}~\bibnamefont
  {Kobayashi}},\ }\bibfield  {title} {\bibinfo {title} {Higher-group symmetry
  of $(3+1)$d fermionic $\mathbb{Z}_2$ gauge theory: logical ccz, cs, and t
  gates from higher symmetry},\ }\href
  {https://doi.org/10.21468/SciPostPhys.16.5.122} {\bibfield  {journal}
  {\bibinfo  {journal} {SciPost Physics}\ }\textbf {\bibinfo {volume} {16}},\
  \bibinfo {pages} {122} (\bibinfo {year} {2024})},\ \Eprint
  {https://arxiv.org/abs/2311.05674} {arXiv:2311.05674 [cond-mat.str-el]}
  \BibitemShut {NoStop}%
\bibitem [{\citenamefont {Kobayashi}\ and\ \citenamefont
  {Zhu}(2024)}]{KobayashiZhu2024CrossCap}%
  \BibitemOpen
  \bibfield  {author} {\bibinfo {author} {\bibfnamefont {R.}~\bibnamefont
  {Kobayashi}}\ and\ \bibinfo {author} {\bibfnamefont {G.}~\bibnamefont
  {Zhu}},\ }\bibfield  {title} {\bibinfo {title} {Cross-cap defects and
  fault-tolerant logical gates in the surface code and the honeycomb floquet
  code},\ }\href {https://doi.org/10.1103/PRXQuantum.5.020360} {\bibfield
  {journal} {\bibinfo  {journal} {PRX Quantum}\ }\textbf {\bibinfo {volume}
  {5}},\ \bibinfo {pages} {020360} (\bibinfo {year} {2024})},\ \Eprint
  {https://arxiv.org/abs/2310.06917} {arXiv:2310.06917 [quant-ph]} \BibitemShut
  {NoStop}%
\bibitem [{\citenamefont {Ellison}\ \emph {et~al.}(2023)\citenamefont
  {Ellison}, \citenamefont {Sullivan},\ and\ \citenamefont
  {Dua}}]{EllisonSullivanDua2023}%
  \BibitemOpen
  \bibfield  {author} {\bibinfo {author} {\bibfnamefont {T.~D.}\ \bibnamefont
  {Ellison}}, \bibinfo {author} {\bibfnamefont {J.}~\bibnamefont {Sullivan}},\
  and\ \bibinfo {author} {\bibfnamefont {A.}~\bibnamefont {Dua}},\ }\href
  {https://doi.org/10.48550/arXiv.2306.08027} {\bibinfo {title} {Floquet codes
  with a twist}} (\bibinfo {year} {2023}),\ \Eprint
  {https://arxiv.org/abs/2306.08027} {arXiv:2306.08027 [quant-ph]} \BibitemShut
  {NoStop}%
\bibitem [{\citenamefont {Kesselring}\ \emph {et~al.}(2018)\citenamefont
  {Kesselring}, \citenamefont {Pastawski}, \citenamefont {Eisert},\ and\
  \citenamefont {Brown}}]{KesselringPastawskiEisertBrown2018}%
  \BibitemOpen
  \bibfield  {author} {\bibinfo {author} {\bibfnamefont {M.~S.}\ \bibnamefont
  {Kesselring}}, \bibinfo {author} {\bibfnamefont {F.}~\bibnamefont
  {Pastawski}}, \bibinfo {author} {\bibfnamefont {J.}~\bibnamefont {Eisert}},\
  and\ \bibinfo {author} {\bibfnamefont {B.~J.}\ \bibnamefont {Brown}},\
  }\bibfield  {title} {\bibinfo {title} {The boundaries and twist defects of
  the color code and their applications to topological quantum computation},\
  }\href {https://doi.org/10.22331/q-2018-10-19-101} {\bibfield  {journal}
  {\bibinfo  {journal} {Quantum}\ }\textbf {\bibinfo {volume} {2}},\ \bibinfo
  {pages} {101} (\bibinfo {year} {2018})}\BibitemShut {NoStop}%
\bibitem [{\citenamefont {Bombin}(2010)}]{Bombin2010Twist}%
  \BibitemOpen
  \bibfield  {author} {\bibinfo {author} {\bibfnamefont {H.}~\bibnamefont
  {Bombin}},\ }\bibfield  {title} {\bibinfo {title} {Topological order with a
  twist: Ising anyons from an abelian model},\ }\href
  {https://doi.org/10.1103/PhysRevLett.105.030403} {\bibfield  {journal}
  {\bibinfo  {journal} {Physical Review Letters}\ }\textbf {\bibinfo {volume}
  {105}},\ \bibinfo {pages} {030403} (\bibinfo {year} {2010})},\ \Eprint
  {https://arxiv.org/abs/1004.1838} {arXiv:1004.1838 [cond-mat.str-el]}
  \BibitemShut {NoStop}%
\bibitem [{\citenamefont {Bombin}(2011)}]{Bombin2011CodeDeformation}%
  \BibitemOpen
  \bibfield  {author} {\bibinfo {author} {\bibfnamefont {H.}~\bibnamefont
  {Bombin}},\ }\bibfield  {title} {\bibinfo {title} {Clifford gates by code
  deformation},\ }\href {https://doi.org/10.1088/1367-2630/13/4/043005}
  {\bibfield  {journal} {\bibinfo  {journal} {New Journal of Physics}\ }\textbf
  {\bibinfo {volume} {13}},\ \bibinfo {pages} {043005} (\bibinfo {year}
  {2011})},\ \Eprint {https://arxiv.org/abs/1006.5260} {arXiv:1006.5260
  [quant-ph]} \BibitemShut {NoStop}%
\bibitem [{\citenamefont {Webster}\ \emph {et~al.}(2020)\citenamefont
  {Webster}, \citenamefont {Bartlett},\ and\ \citenamefont
  {Poulin}}]{WebsterBartlettPoulin2020}%
  \BibitemOpen
  \bibfield  {author} {\bibinfo {author} {\bibfnamefont {P.}~\bibnamefont
  {Webster}}, \bibinfo {author} {\bibfnamefont {S.~D.}\ \bibnamefont
  {Bartlett}},\ and\ \bibinfo {author} {\bibfnamefont {D.}~\bibnamefont
  {Poulin}},\ }\bibfield  {title} {\bibinfo {title} {Fault-tolerant quantum
  gates with defects in topological stabilizer codes},\ }\href
  {https://doi.org/10.1103/PhysRevA.102.022403} {\bibfield  {journal} {\bibinfo
   {journal} {Physical Review A}\ }\textbf {\bibinfo {volume} {102}},\ \bibinfo
  {pages} {022403} (\bibinfo {year} {2020})},\ \Eprint
  {https://arxiv.org/abs/2004.10278} {arXiv:2004.10278 [quant-ph]} \BibitemShut
  {NoStop}%
\bibitem [{\citenamefont {Mousa}\ \emph {et~al.}(2025)\citenamefont {Mousa},
  \citenamefont {Jamadagni},\ and\ \citenamefont
  {Dumitrescu}}]{MousaJamadagniDumitrescu2025}%
  \BibitemOpen
  \bibfield  {author} {\bibinfo {author} {\bibfnamefont {M.}~\bibnamefont
  {Mousa}}, \bibinfo {author} {\bibfnamefont {A.}~\bibnamefont {Jamadagni}},\
  and\ \bibinfo {author} {\bibfnamefont {E.~F.}\ \bibnamefont {Dumitrescu}},\
  }\href {https://doi.org/10.48550/arXiv.2508.19245} {\bibinfo {title} {New
  twists on topological quantum error correcting codes}} (\bibinfo {year}
  {2025}),\ \Eprint {https://arxiv.org/abs/2508.19245} {arXiv:2508.19245
  [quant-ph]} \BibitemShut {NoStop}%
\bibitem [{\citenamefont {Sajith}\ \emph {et~al.}(2026)\citenamefont {Sajith},
  \citenamefont {Song}, \citenamefont {Roberts}, \citenamefont {Menon},\ and\
  \citenamefont {Li}}]{SajithSongRobertsMenonLi2026}%
  \BibitemOpen
  \bibfield  {author} {\bibinfo {author} {\bibfnamefont {R.}~\bibnamefont
  {Sajith}}, \bibinfo {author} {\bibfnamefont {Z.}~\bibnamefont {Song}},
  \bibinfo {author} {\bibfnamefont {B.}~\bibnamefont {Roberts}}, \bibinfo
  {author} {\bibfnamefont {V.}~\bibnamefont {Menon}},\ and\ \bibinfo {author}
  {\bibfnamefont {Y.}~\bibnamefont {Li}},\ }\bibfield  {title} {\bibinfo
  {title} {Non-clifford gates between stabilizer codes via non-abelian
  topological order},\ }\bibfield  {journal} {\bibinfo  {journal} {Physical
  Review Letters}\ }\href {https://doi.org/10.1103/qttm-y8t1}
  {10.1103/qttm-y8t1} (\bibinfo {year} {2026}),\ \Eprint
  {https://arxiv.org/abs/2505.18265} {arXiv:2505.18265 [quant-ph]} \BibitemShut
  {NoStop}%
\bibitem [{\citenamefont {Bauer}(2025)}]{Bauer2025}%
  \BibitemOpen
  \bibfield  {author} {\bibinfo {author} {\bibfnamefont {A.}~\bibnamefont
  {Bauer}},\ }\bibfield  {title} {\bibinfo {title} {Low-overhead non-clifford
  fault-tolerant circuits for all non-chiral abelian topological phases},\
  }\href {https://doi.org/10.22331/q-2025-03-25-1673} {\bibfield  {journal}
  {\bibinfo  {journal} {Quantum}\ }\textbf {\bibinfo {volume} {9}},\ \bibinfo
  {pages} {1673} (\bibinfo {year} {2025})},\ \Eprint
  {https://arxiv.org/abs/2403.12119} {arXiv:2403.12119 [quant-ph]} \BibitemShut
  {NoStop}%
\bibitem [{\citenamefont {Kobayashi}\ \emph {et~al.}(2025)\citenamefont
  {Kobayashi}, \citenamefont {Zhu},\ and\ \citenamefont
  {Hsin}}]{KobayashiZhuHsin2025}%
  \BibitemOpen
  \bibfield  {author} {\bibinfo {author} {\bibfnamefont {R.}~\bibnamefont
  {Kobayashi}}, \bibinfo {author} {\bibfnamefont {G.}~\bibnamefont {Zhu}},\
  and\ \bibinfo {author} {\bibfnamefont {P.-S.}\ \bibnamefont {Hsin}},\ }\href
  {https://doi.org/10.48550/arXiv.2511.02900} {\bibinfo {title} {Clifford
  hierarchy stabilizer codes: Transversal non-clifford gates and magic}}
  (\bibinfo {year} {2025}),\ \Eprint {https://arxiv.org/abs/2511.02900}
  {arXiv:2511.02900 [quant-ph]} \BibitemShut {NoStop}%
\bibitem [{\citenamefont {Davydova}\ \emph {et~al.}(2025)\citenamefont
  {Davydova}, \citenamefont {Bauer}, \citenamefont {Magdalena de~la Fuente},
  \citenamefont {Webster}, \citenamefont {Williamson},\ and\ \citenamefont
  {Brown}}]{DavydovaBauerMagdalenaDeLaFuenteWebsterWilliamsonBrown2025}%
  \BibitemOpen
  \bibfield  {author} {\bibinfo {author} {\bibfnamefont {M.}~\bibnamefont
  {Davydova}}, \bibinfo {author} {\bibfnamefont {A.}~\bibnamefont {Bauer}},
  \bibinfo {author} {\bibfnamefont {J.~C.}\ \bibnamefont {Magdalena de~la
  Fuente}}, \bibinfo {author} {\bibfnamefont {M.}~\bibnamefont {Webster}},
  \bibinfo {author} {\bibfnamefont {D.~J.}\ \bibnamefont {Williamson}},\ and\
  \bibinfo {author} {\bibfnamefont {B.~J.}\ \bibnamefont {Brown}},\ }\href
  {https://doi.org/10.48550/arXiv.2503.15751} {\bibinfo {title} {Universal
  fault tolerant quantum computation in 2d without getting tied in knots}}
  (\bibinfo {year} {2025}),\ \Eprint {https://arxiv.org/abs/2503.15751}
  {arXiv:2503.15751 [quant-ph]} \BibitemShut {NoStop}%
\bibitem [{\citenamefont {Zang}\ \emph {et~al.}(2026)\citenamefont {Zang},
  \citenamefont {Li},\ and\ \citenamefont {Jiang}}]{zang2026topological}%
  \BibitemOpen
  \bibfield  {author} {\bibinfo {author} {\bibfnamefont {Y.}~\bibnamefont
  {Zang}}, \bibinfo {author} {\bibfnamefont {Y.-B.}\ \bibnamefont {Li}},\ and\
  \bibinfo {author} {\bibfnamefont {S.}~\bibnamefont {Jiang}},\ }\bibfield
  {title} {\bibinfo {title} {From topological order to mixed-state phases: A
  ground-state probe of fractionalized excitations},\ }\href@noop {} {\bibfield
   {journal} {\bibinfo  {journal} {arXiv preprint arXiv:2606.12132}\ }
  (\bibinfo {year} {2026})}\BibitemShut {NoStop}%
\bibitem [{\citenamefont {de~Groot}\ \emph {et~al.}(2022)\citenamefont
  {de~Groot}, \citenamefont {Turzillo},\ and\ \citenamefont
  {Schuch}}]{deGroot2022}%
  \BibitemOpen
  \bibfield  {author} {\bibinfo {author} {\bibfnamefont {C.}~\bibnamefont
  {de~Groot}}, \bibinfo {author} {\bibfnamefont {A.}~\bibnamefont {Turzillo}},\
  and\ \bibinfo {author} {\bibfnamefont {N.}~\bibnamefont {Schuch}},\
  }\bibfield  {title} {\bibinfo {title} {Symmetry protected topological order
  in open quantum systems},\ }\href {https://doi.org/10.22331/q-2022-11-10-856}
  {\bibfield  {journal} {\bibinfo  {journal} {Quantum}\ }\textbf {\bibinfo
  {volume} {6}},\ \bibinfo {pages} {856} (\bibinfo {year} {2022})},\ \Eprint
  {https://arxiv.org/abs/2112.04483} {arXiv:2112.04483 [quant-ph]} \BibitemShut
  {NoStop}%
\bibitem [{\citenamefont {Ma}\ and\ \citenamefont {Wang}(2023)}]{MaWang2023}%
  \BibitemOpen
  \bibfield  {author} {\bibinfo {author} {\bibfnamefont {R.}~\bibnamefont
  {Ma}}\ and\ \bibinfo {author} {\bibfnamefont {C.}~\bibnamefont {Wang}},\
  }\bibfield  {title} {\bibinfo {title} {Average symmetry-protected topological
  phases},\ }\href {https://doi.org/10.1103/PhysRevX.13.031016} {\bibfield
  {journal} {\bibinfo  {journal} {Physical Review X}\ }\textbf {\bibinfo
  {volume} {13}},\ \bibinfo {pages} {031016} (\bibinfo {year} {2023})},\
  \Eprint {https://arxiv.org/abs/2209.02723} {arXiv:2209.02723
  [cond-mat.str-el]} \BibitemShut {NoStop}%
\bibitem [{\citenamefont {Zhang}\ \emph
  {et~al.}(2026{\natexlab{a}})\citenamefont {Zhang}, \citenamefont {Qi},\ and\
  \citenamefont {Bi}}]{ZhangQiBi2026FSC}%
  \BibitemOpen
  \bibfield  {author} {\bibinfo {author} {\bibfnamefont {J.-H.}\ \bibnamefont
  {Zhang}}, \bibinfo {author} {\bibfnamefont {Y.}~\bibnamefont {Qi}},\ and\
  \bibinfo {author} {\bibfnamefont {Z.}~\bibnamefont {Bi}},\ }\bibfield
  {title} {\bibinfo {title} {Fidelity strange correlators for average
  symmetry-protected topological phases},\ }\href
  {https://doi.org/10.1016/j.scib.2025.12.041} {\bibfield  {journal} {\bibinfo
  {journal} {Science Bulletin}\ }\textbf {\bibinfo {volume} {71}},\ \bibinfo
  {pages} {688} (\bibinfo {year} {2026}{\natexlab{a}})},\ \Eprint
  {https://arxiv.org/abs/2210.17485} {arXiv:2210.17485 [cond-mat.str-el]}
  \BibitemShut {NoStop}%
\bibitem [{\citenamefont {Ma}\ \emph {et~al.}(2025)\citenamefont {Ma},
  \citenamefont {Zhang}, \citenamefont {Bi}, \citenamefont {Cheng},\ and\
  \citenamefont {Wang}}]{MaZhangBiChengWang2025}%
  \BibitemOpen
  \bibfield  {author} {\bibinfo {author} {\bibfnamefont {R.}~\bibnamefont
  {Ma}}, \bibinfo {author} {\bibfnamefont {J.-H.}\ \bibnamefont {Zhang}},
  \bibinfo {author} {\bibfnamefont {Z.}~\bibnamefont {Bi}}, \bibinfo {author}
  {\bibfnamefont {M.}~\bibnamefont {Cheng}},\ and\ \bibinfo {author}
  {\bibfnamefont {C.}~\bibnamefont {Wang}},\ }\bibfield  {title} {\bibinfo
  {title} {Topological phases with average symmetries: The decohered, the
  disordered, and the intrinsic},\ }\href
  {https://doi.org/10.1103/PhysRevX.15.021062} {\bibfield  {journal} {\bibinfo
  {journal} {Physical Review X}\ }\textbf {\bibinfo {volume} {15}},\ \bibinfo
  {pages} {021062} (\bibinfo {year} {2025})},\ \Eprint
  {https://arxiv.org/abs/2305.16399} {arXiv:2305.16399 [cond-mat.str-el]}
  \BibitemShut {NoStop}%
\bibitem [{\citenamefont {Zhang}\ \emph {et~al.}(2023)\citenamefont {Zhang},
  \citenamefont {Ding}, \citenamefont {Yang},\ and\ \citenamefont
  {Bi}}]{ZhangDingYangBi2023}%
  \BibitemOpen
  \bibfield  {author} {\bibinfo {author} {\bibfnamefont {J.-H.}\ \bibnamefont
  {Zhang}}, \bibinfo {author} {\bibfnamefont {K.}~\bibnamefont {Ding}},
  \bibinfo {author} {\bibfnamefont {S.}~\bibnamefont {Yang}},\ and\ \bibinfo
  {author} {\bibfnamefont {Z.}~\bibnamefont {Bi}},\ }\bibfield  {title}
  {\bibinfo {title} {Fractonic higher-order topological phases in open quantum
  systems},\ }\href {https://doi.org/10.1103/PhysRevB.108.155123} {\bibfield
  {journal} {\bibinfo  {journal} {Physical Review B}\ }\textbf {\bibinfo
  {volume} {108}},\ \bibinfo {pages} {155123} (\bibinfo {year} {2023})},\
  \Eprint {https://arxiv.org/abs/2307.05474} {arXiv:2307.05474 [quant-ph]}
  \BibitemShut {NoStop}%
\bibitem [{\citenamefont {Lee}\ \emph {et~al.}(2025)\citenamefont {Lee},
  \citenamefont {You},\ and\ \citenamefont {Xu}}]{LeeYouXu2025}%
  \BibitemOpen
  \bibfield  {author} {\bibinfo {author} {\bibfnamefont {J.~Y.}\ \bibnamefont
  {Lee}}, \bibinfo {author} {\bibfnamefont {Y.-Z.}\ \bibnamefont {You}},\ and\
  \bibinfo {author} {\bibfnamefont {C.}~\bibnamefont {Xu}},\ }\bibfield
  {title} {\bibinfo {title} {Symmetry protected topological phases under
  decoherence},\ }\href {https://doi.org/10.22331/q-2025-01-23-1607} {\bibfield
   {journal} {\bibinfo  {journal} {Quantum}\ }\textbf {\bibinfo {volume} {9}},\
  \bibinfo {pages} {1607} (\bibinfo {year} {2025})},\ \Eprint
  {https://arxiv.org/abs/2210.16323} {arXiv:2210.16323 [cond-mat.str-el]}
  \BibitemShut {NoStop}%
\bibitem [{\citenamefont {Sun}\ \emph {et~al.}(2025)\citenamefont {Sun},
  \citenamefont {Zhang}, \citenamefont {Bi},\ and\ \citenamefont
  {You}}]{SunZhangBiYou2025}%
  \BibitemOpen
  \bibfield  {author} {\bibinfo {author} {\bibfnamefont {S.}~\bibnamefont
  {Sun}}, \bibinfo {author} {\bibfnamefont {J.-H.}\ \bibnamefont {Zhang}},
  \bibinfo {author} {\bibfnamefont {Z.}~\bibnamefont {Bi}},\ and\ \bibinfo
  {author} {\bibfnamefont {Y.}~\bibnamefont {You}},\ }\bibfield  {title}
  {\bibinfo {title} {Holographic view of mixed-state symmetry-protected
  topological phases in open quantum systems},\ }\href
  {https://doi.org/10.1103/PRXQuantum.6.020333} {\bibfield  {journal} {\bibinfo
   {journal} {PRX Quantum}\ }\textbf {\bibinfo {volume} {6}},\ \bibinfo {pages}
  {020333} (\bibinfo {year} {2025})},\ \Eprint
  {https://arxiv.org/abs/2410.08205} {arXiv:2410.08205 [quant-ph]} \BibitemShut
  {NoStop}%
\bibitem [{\citenamefont {Luo}\ \emph {et~al.}(2025)\citenamefont {Luo},
  \citenamefont {Wang},\ and\ \citenamefont {Bi}}]{LuoWangBi2025}%
  \BibitemOpen
  \bibfield  {author} {\bibinfo {author} {\bibfnamefont {R.}~\bibnamefont
  {Luo}}, \bibinfo {author} {\bibfnamefont {Y.-N.}\ \bibnamefont {Wang}},\ and\
  \bibinfo {author} {\bibfnamefont {Z.}~\bibnamefont {Bi}},\ }\bibfield
  {title} {\bibinfo {title} {Topological holography for mixed-state phases and
  phase transitions},\ }\href {https://doi.org/10.1103/9kmh-gjf8} {\bibfield
  {journal} {\bibinfo  {journal} {PRX Quantum}\ }\textbf {\bibinfo {volume}
  {6}},\ \bibinfo {pages} {040358} (\bibinfo {year} {2025})},\ \Eprint
  {https://arxiv.org/abs/2507.06218} {arXiv:2507.06218 [quant-ph]} \BibitemShut
  {NoStop}%
\bibitem [{\citenamefont {Srinivasan}\ \emph {et~al.}(2025)\citenamefont
  {Srinivasan}, \citenamefont {Zhang}, \citenamefont {Qi},\ and\ \citenamefont
  {Bi}}]{SrinivasanZhangQiBi2025}%
  \BibitemOpen
  \bibfield  {author} {\bibinfo {author} {\bibfnamefont {S.}~\bibnamefont
  {Srinivasan}}, \bibinfo {author} {\bibfnamefont {J.-H.}\ \bibnamefont
  {Zhang}}, \bibinfo {author} {\bibfnamefont {Y.}~\bibnamefont {Qi}},\ and\
  \bibinfo {author} {\bibfnamefont {Z.}~\bibnamefont {Bi}},\ }\href
  {https://doi.org/10.48550/arXiv.2508.02661} {\bibinfo {title} {Classification
  of average crystalline topological superconductors through a generalized
  real-space construction}} (\bibinfo {year} {2025}),\ \Eprint
  {https://arxiv.org/abs/2508.02661} {arXiv:2508.02661 [cond-mat.str-el]}
  \BibitemShut {NoStop}%
\bibitem [{\citenamefont {Qi}\ \emph {et~al.}(2025)\citenamefont {Qi},
  \citenamefont {Sohal}, \citenamefont {Chen}, \citenamefont {Stephen},\ and\
  \citenamefont {Prem}}]{QiSohalChenStephenPrem2025}%
  \BibitemOpen
  \bibfield  {author} {\bibinfo {author} {\bibfnamefont {M.}~\bibnamefont
  {Qi}}, \bibinfo {author} {\bibfnamefont {R.}~\bibnamefont {Sohal}}, \bibinfo
  {author} {\bibfnamefont {X.}~\bibnamefont {Chen}}, \bibinfo {author}
  {\bibfnamefont {D.~T.}\ \bibnamefont {Stephen}},\ and\ \bibinfo {author}
  {\bibfnamefont {A.}~\bibnamefont {Prem}},\ }\href
  {https://doi.org/10.48550/arXiv.2507.05335} {\bibinfo {title} {The symmetry
  taco: Equivalences between gapped, gapless, and mixed-state spts}} (\bibinfo
  {year} {2025}),\ \Eprint {https://arxiv.org/abs/2507.05335} {arXiv:2507.05335
  [cond-mat.str-el]} \BibitemShut {NoStop}%
\bibitem [{\citenamefont {Zhang}\ \emph
  {et~al.}(2025{\natexlab{a}})\citenamefont {Zhang}, \citenamefont {Agrawal},\
  and\ \citenamefont {Vijay}}]{ZhangAgrawalVijay2025}%
  \BibitemOpen
  \bibfield  {author} {\bibinfo {author} {\bibfnamefont {Z.}~\bibnamefont
  {Zhang}}, \bibinfo {author} {\bibfnamefont {U.}~\bibnamefont {Agrawal}},\
  and\ \bibinfo {author} {\bibfnamefont {S.}~\bibnamefont {Vijay}},\ }\bibfield
   {title} {\bibinfo {title} {Quantum communication and mixed-state order in
  decohered symmetry-protected topological states},\ }\href
  {https://doi.org/10.1103/PhysRevB.111.115141} {\bibfield  {journal} {\bibinfo
   {journal} {Physical Review B}\ }\textbf {\bibinfo {volume} {111}},\ \bibinfo
  {pages} {115141} (\bibinfo {year} {2025}{\natexlab{a}})},\ \Eprint
  {https://arxiv.org/abs/2405.05965} {arXiv:2405.05965 [quant-ph]} \BibitemShut
  {NoStop}%
\bibitem [{\citenamefont {Wang}\ and\ \citenamefont {Li}(2025)}]{WangLi2025}%
  \BibitemOpen
  \bibfield  {author} {\bibinfo {author} {\bibfnamefont {Z.}~\bibnamefont
  {Wang}}\ and\ \bibinfo {author} {\bibfnamefont {L.}~\bibnamefont {Li}},\
  }\bibfield  {title} {\bibinfo {title} {Anomaly in open quantum systems and
  its implications on mixed-state quantum phases},\ }\href
  {https://doi.org/10.1103/PRXQuantum.6.010347} {\bibfield  {journal} {\bibinfo
   {journal} {PRX Quantum}\ }\textbf {\bibinfo {volume} {6}},\ \bibinfo {pages}
  {010347} (\bibinfo {year} {2025})},\ \Eprint
  {https://arxiv.org/abs/2403.14533} {arXiv:2403.14533 [quant-ph]} \BibitemShut
  {NoStop}%
\bibitem [{\citenamefont {Manjunath}\ \emph {et~al.}(2025)\citenamefont
  {Manjunath}, \citenamefont {Turzillo},\ and\ \citenamefont
  {Wang}}]{ManjunathTurzilloWang2025}%
  \BibitemOpen
  \bibfield  {author} {\bibinfo {author} {\bibfnamefont {N.}~\bibnamefont
  {Manjunath}}, \bibinfo {author} {\bibfnamefont {A.}~\bibnamefont
  {Turzillo}},\ and\ \bibinfo {author} {\bibfnamefont {C.}~\bibnamefont
  {Wang}},\ }\href {https://doi.org/10.48550/arXiv.2507.00127} {\bibinfo
  {title} {Detection of 2d spt phases under decoherence}} (\bibinfo {year}
  {2025}),\ \Eprint {https://arxiv.org/abs/2507.00127} {arXiv:2507.00127
  [cond-mat.str-el]} \BibitemShut {NoStop}%
\bibitem [{\citenamefont {Chirame}\ \emph
  {et~al.}(2025{\natexlab{a}})\citenamefont {Chirame}, \citenamefont {Burnell},
  \citenamefont {Gopalakrishnan},\ and\ \citenamefont
  {Prem}}]{ChirameBurnellGopalakrishnanPrem2025}%
  \BibitemOpen
  \bibfield  {author} {\bibinfo {author} {\bibfnamefont {S.}~\bibnamefont
  {Chirame}}, \bibinfo {author} {\bibfnamefont {F.~J.}\ \bibnamefont
  {Burnell}}, \bibinfo {author} {\bibfnamefont {S.}~\bibnamefont
  {Gopalakrishnan}},\ and\ \bibinfo {author} {\bibfnamefont {A.}~\bibnamefont
  {Prem}},\ }\bibfield  {title} {\bibinfo {title} {Stable symmetry-protected
  topological phases in systems with heralded noise},\ }\href
  {https://doi.org/10.1103/PhysRevLett.134.010403} {\bibfield  {journal}
  {\bibinfo  {journal} {Physical Review Letters}\ }\textbf {\bibinfo {volume}
  {134}},\ \bibinfo {pages} {010403} (\bibinfo {year} {2025}{\natexlab{a}})},\
  \Eprint {https://arxiv.org/abs/2404.16962} {arXiv:2404.16962 [quant-ph]}
  \BibitemShut {NoStop}%
\bibitem [{\citenamefont {Lu}\ \emph {et~al.}(2024)\citenamefont {Lu},
  \citenamefont {Zhu},\ and\ \citenamefont {Lu}}]{LuZhuLu2024}%
  \BibitemOpen
  \bibfield  {author} {\bibinfo {author} {\bibfnamefont {S.}~\bibnamefont
  {Lu}}, \bibinfo {author} {\bibfnamefont {P.}~\bibnamefont {Zhu}},\ and\
  \bibinfo {author} {\bibfnamefont {Y.-M.}\ \bibnamefont {Lu}},\ }\href
  {https://doi.org/10.48550/arXiv.2411.07174} {\bibinfo {title} {Bilayer
  construction for mixed state phenomena with strong, weak symmetries and
  symmetry breakings}} (\bibinfo {year} {2024}),\ \Eprint
  {https://arxiv.org/abs/2411.07174} {arXiv:2411.07174 [cond-mat.str-el]}
  \BibitemShut {NoStop}%
\bibitem [{\citenamefont {Yue}\ \emph {et~al.}(2025)\citenamefont {Yue},
  \citenamefont {Mao}, \citenamefont {Liang}, \citenamefont {Hua},
  \citenamefont {Ge}, \citenamefont {Chao}, \citenamefont {Li}, \citenamefont
  {Jia}, \citenamefont {Tey}, \citenamefont {Xu},\ and\ \citenamefont
  {You}}]{YueMaoLiangHuaGeChaoLiJiaTeyXuYou2025}%
  \BibitemOpen
  \bibfield  {author} {\bibinfo {author} {\bibfnamefont {Z.}~\bibnamefont
  {Yue}}, \bibinfo {author} {\bibfnamefont {Y.-F.}\ \bibnamefont {Mao}},
  \bibinfo {author} {\bibfnamefont {X.}~\bibnamefont {Liang}}, \bibinfo
  {author} {\bibfnamefont {Z.-X.}\ \bibnamefont {Hua}}, \bibinfo {author}
  {\bibfnamefont {P.}~\bibnamefont {Ge}}, \bibinfo {author} {\bibfnamefont
  {Y.-X.}\ \bibnamefont {Chao}}, \bibinfo {author} {\bibfnamefont
  {K.}~\bibnamefont {Li}}, \bibinfo {author} {\bibfnamefont {C.}~\bibnamefont
  {Jia}}, \bibinfo {author} {\bibfnamefont {M.~K.}\ \bibnamefont {Tey}},
  \bibinfo {author} {\bibfnamefont {Y.}~\bibnamefont {Xu}},\ and\ \bibinfo
  {author} {\bibfnamefont {L.}~\bibnamefont {You}},\ }\href
  {https://doi.org/10.48550/arXiv.2505.06286} {\bibinfo {title} {Observation of
  average topological phase in disordered rydberg atom array}} (\bibinfo {year}
  {2025}),\ \Eprint {https://arxiv.org/abs/2505.06286} {arXiv:2505.06286
  [cond-mat.quant-gas]} \BibitemShut {NoStop}%
\bibitem [{\citenamefont {Negari}\ \emph {et~al.}(2024)\citenamefont {Negari},
  \citenamefont {Ellison},\ and\ \citenamefont
  {Hsieh}}]{NegariEllisonHsieh2024}%
  \BibitemOpen
  \bibfield  {author} {\bibinfo {author} {\bibfnamefont {A.-R.}\ \bibnamefont
  {Negari}}, \bibinfo {author} {\bibfnamefont {T.~D.}\ \bibnamefont
  {Ellison}},\ and\ \bibinfo {author} {\bibfnamefont {T.~H.}\ \bibnamefont
  {Hsieh}},\ }\href {https://doi.org/10.48550/arXiv.2412.00193} {\bibinfo
  {title} {Spacetime markov length: a diagnostic for fault tolerance via
  mixed-state phases}} (\bibinfo {year} {2024}),\ \Eprint
  {https://arxiv.org/abs/2412.00193} {arXiv:2412.00193 [quant-ph]} \BibitemShut
  {NoStop}%
\bibitem [{\citenamefont {Stephen}\ \emph {et~al.}(2025)\citenamefont
  {Stephen}, \citenamefont {Nandkishore},\ and\ \citenamefont
  {Zhang}}]{StephenNandkishoreZhang2025}%
  \BibitemOpen
  \bibfield  {author} {\bibinfo {author} {\bibfnamefont {D.~T.}\ \bibnamefont
  {Stephen}}, \bibinfo {author} {\bibfnamefont {R.}~\bibnamefont
  {Nandkishore}},\ and\ \bibinfo {author} {\bibfnamefont {J.-H.}\ \bibnamefont
  {Zhang}},\ }\bibfield  {title} {\bibinfo {title} {Many-body quantum catalysts
  for transforming between phases of matter},\ }\href
  {https://doi.org/10.1103/PRXQuantum.6.020353} {\bibfield  {journal} {\bibinfo
   {journal} {PRX Quantum}\ }\textbf {\bibinfo {volume} {6}},\ \bibinfo {pages}
  {020353} (\bibinfo {year} {2025})},\ \Eprint
  {https://arxiv.org/abs/2410.23354} {arXiv:2410.23354 [quant-ph]} \BibitemShut
  {NoStop}%
\bibitem [{\citenamefont {Schafer-Nameki}\ \emph {et~al.}(2025)\citenamefont
  {Schafer-Nameki}, \citenamefont {Tiwari}, \citenamefont {Warman},\ and\
  \citenamefont {Zhang}}]{SchaferNamekiTiwariWarmanZhang2025}%
  \BibitemOpen
  \bibfield  {author} {\bibinfo {author} {\bibfnamefont {S.}~\bibnamefont
  {Schafer-Nameki}}, \bibinfo {author} {\bibfnamefont {A.}~\bibnamefont
  {Tiwari}}, \bibinfo {author} {\bibfnamefont {A.}~\bibnamefont {Warman}},\
  and\ \bibinfo {author} {\bibfnamefont {C.}~\bibnamefont {Zhang}},\ }\href
  {https://doi.org/10.48550/arXiv.2507.05350} {\bibinfo {title} {Symtft
  approach for mixed states with non-invertible symmetries}} (\bibinfo {year}
  {2025}),\ \Eprint {https://arxiv.org/abs/2507.05350} {arXiv:2507.05350
  [quant-ph]} \BibitemShut {NoStop}%
\bibitem [{\citenamefont {Guo}\ \emph {et~al.}(2025)\citenamefont {Guo},
  \citenamefont {Zhang}, \citenamefont {Zhang}, \citenamefont {Yang},\ and\
  \citenamefont {Bi}}]{GuoZhangZhangYangBi2025}%
  \BibitemOpen
  \bibfield  {author} {\bibinfo {author} {\bibfnamefont {Y.}~\bibnamefont
  {Guo}}, \bibinfo {author} {\bibfnamefont {J.-H.}\ \bibnamefont {Zhang}},
  \bibinfo {author} {\bibfnamefont {H.-R.}\ \bibnamefont {Zhang}}, \bibinfo
  {author} {\bibfnamefont {S.}~\bibnamefont {Yang}},\ and\ \bibinfo {author}
  {\bibfnamefont {Z.}~\bibnamefont {Bi}},\ }\bibfield  {title} {\bibinfo
  {title} {Locally purified density operators for symmetry-protected
  topological phases in mixed states},\ }\href
  {https://doi.org/10.1103/PhysRevX.15.021060} {\bibfield  {journal} {\bibinfo
  {journal} {Physical Review X}\ }\textbf {\bibinfo {volume} {15}},\ \bibinfo
  {pages} {021060} (\bibinfo {year} {2025})},\ \Eprint
  {https://arxiv.org/abs/2403.16978} {arXiv:2403.16978 [cond-mat.str-el]}
  \BibitemShut {NoStop}%
\bibitem [{\citenamefont {Xue}\ \emph {et~al.}(2024)\citenamefont {Xue},
  \citenamefont {Lee},\ and\ \citenamefont {Bao}}]{XueLeeBao2024}%
  \BibitemOpen
  \bibfield  {author} {\bibinfo {author} {\bibfnamefont {H.}~\bibnamefont
  {Xue}}, \bibinfo {author} {\bibfnamefont {J.~Y.}\ \bibnamefont {Lee}},\ and\
  \bibinfo {author} {\bibfnamefont {Y.}~\bibnamefont {Bao}},\ }\href
  {https://doi.org/10.48550/arXiv.2403.17069} {\bibinfo {title} {Tensor network
  formulation of symmetry protected topological phases in mixed states}}
  (\bibinfo {year} {2024}),\ \Eprint {https://arxiv.org/abs/2403.17069}
  {arXiv:2403.17069 [cond-mat.str-el]} \BibitemShut {NoStop}%
\bibitem [{\citenamefont {Ma}\ and\ \citenamefont
  {Turzillo}(2025)}]{MaTurzillo2025}%
  \BibitemOpen
  \bibfield  {author} {\bibinfo {author} {\bibfnamefont {R.}~\bibnamefont
  {Ma}}\ and\ \bibinfo {author} {\bibfnamefont {A.}~\bibnamefont {Turzillo}},\
  }\bibfield  {title} {\bibinfo {title} {Symmetry-protected topological phases
  of mixed states in the doubled space},\ }\href
  {https://doi.org/10.1103/PRXQuantum.6.010348} {\bibfield  {journal} {\bibinfo
   {journal} {PRX Quantum}\ }\textbf {\bibinfo {volume} {6}},\ \bibinfo {pages}
  {010348} (\bibinfo {year} {2025})},\ \Eprint
  {https://arxiv.org/abs/2403.13280} {arXiv:2403.13280 [quant-ph]} \BibitemShut
  {NoStop}%
\bibitem [{\citenamefont {Gopalakrishnan}\ \emph {et~al.}(2026)\citenamefont
  {Gopalakrishnan}, \citenamefont {Liu}, \citenamefont {Lu}, \citenamefont
  {Pollmann},\ and\ \citenamefont {You}}]{gopalakrishnan2026lieb}%
  \BibitemOpen
  \bibfield  {author} {\bibinfo {author} {\bibfnamefont {S.}~\bibnamefont
  {Gopalakrishnan}}, \bibinfo {author} {\bibfnamefont {Y.-J.}\ \bibnamefont
  {Liu}}, \bibinfo {author} {\bibfnamefont {T.-C.}\ \bibnamefont {Lu}},
  \bibinfo {author} {\bibfnamefont {F.}~\bibnamefont {Pollmann}},\ and\
  \bibinfo {author} {\bibfnamefont {Y.}~\bibnamefont {You}},\ }\bibfield
  {title} {\bibinfo {title} {Lieb-schultz-mattis constraints for quantum
  channels: A spacetime-duality view},\ }\href@noop {} {\bibfield  {journal}
  {\bibinfo  {journal} {arXiv preprint arXiv:2608.26266}\ } (\bibinfo {year}
  {2026})}\BibitemShut {NoStop}%
\bibitem [{\citenamefont {Castelnovo}(2013)}]{Castelnovo2013}%
  \BibitemOpen
  \bibfield  {author} {\bibinfo {author} {\bibfnamefont {C.}~\bibnamefont
  {Castelnovo}},\ }\bibfield  {title} {\bibinfo {title} {Negativity and
  topological order in the toric code},\ }\href
  {https://doi.org/10.1103/PhysRevA.88.042319} {\bibfield  {journal} {\bibinfo
  {journal} {Physical Review A}\ }\textbf {\bibinfo {volume} {88}},\ \bibinfo
  {pages} {042319} (\bibinfo {year} {2013})},\ \Eprint
  {https://arxiv.org/abs/1306.4990} {arXiv:1306.4990 [quant-ph]} \BibitemShut
  {NoStop}%
\bibitem [{\citenamefont {Lu}\ \emph {et~al.}(2020)\citenamefont {Lu},
  \citenamefont {Hsieh},\ and\ \citenamefont {Grover}}]{LuHsiehGrover2020}%
  \BibitemOpen
  \bibfield  {author} {\bibinfo {author} {\bibfnamefont {T.-C.}\ \bibnamefont
  {Lu}}, \bibinfo {author} {\bibfnamefont {T.~H.}\ \bibnamefont {Hsieh}},\ and\
  \bibinfo {author} {\bibfnamefont {T.}~\bibnamefont {Grover}},\ }\bibfield
  {title} {\bibinfo {title} {Detecting topological order at finite temperature
  using entanglement negativity},\ }\href
  {https://doi.org/10.1103/PhysRevLett.125.116801} {\bibfield  {journal}
  {\bibinfo  {journal} {Physical Review Letters}\ }\textbf {\bibinfo {volume}
  {125}},\ \bibinfo {pages} {116801} (\bibinfo {year} {2020})},\ \Eprint
  {https://arxiv.org/abs/1912.04293} {arXiv:1912.04293 [cond-mat.str-el]}
  \BibitemShut {NoStop}%
\bibitem [{\citenamefont {Fan}\ \emph {et~al.}(2024)\citenamefont {Fan},
  \citenamefont {Bao}, \citenamefont {Altman},\ and\ \citenamefont
  {Vishwanath}}]{FanBaoAltmanVishwanath2024}%
  \BibitemOpen
  \bibfield  {author} {\bibinfo {author} {\bibfnamefont {R.}~\bibnamefont
  {Fan}}, \bibinfo {author} {\bibfnamefont {Y.}~\bibnamefont {Bao}}, \bibinfo
  {author} {\bibfnamefont {E.}~\bibnamefont {Altman}},\ and\ \bibinfo {author}
  {\bibfnamefont {A.}~\bibnamefont {Vishwanath}},\ }\bibfield  {title}
  {\bibinfo {title} {Diagnostics of mixed-state topological order and breakdown
  of quantum memory},\ }\href {https://doi.org/10.1103/PRXQuantum.5.020343}
  {\bibfield  {journal} {\bibinfo  {journal} {PRX Quantum}\ }\textbf {\bibinfo
  {volume} {5}},\ \bibinfo {pages} {020343} (\bibinfo {year} {2024})},\ \Eprint
  {https://arxiv.org/abs/2301.05689} {arXiv:2301.05689 [quant-ph]} \BibitemShut
  {NoStop}%
\bibitem [{\citenamefont {Bao}\ \emph {et~al.}(2023)\citenamefont {Bao},
  \citenamefont {Fan}, \citenamefont {Vishwanath},\ and\ \citenamefont
  {Altman}}]{BaoFanVishwanathAltman2023}%
  \BibitemOpen
  \bibfield  {author} {\bibinfo {author} {\bibfnamefont {Y.}~\bibnamefont
  {Bao}}, \bibinfo {author} {\bibfnamefont {R.}~\bibnamefont {Fan}}, \bibinfo
  {author} {\bibfnamefont {A.}~\bibnamefont {Vishwanath}},\ and\ \bibinfo
  {author} {\bibfnamefont {E.}~\bibnamefont {Altman}},\ }\href
  {https://doi.org/10.48550/arXiv.2301.05687} {\bibinfo {title} {Mixed-state
  topological order and the errorfield double formulation of
  decoherence-induced transitions}} (\bibinfo {year} {2023}),\ \Eprint
  {https://arxiv.org/abs/2301.05687} {arXiv:2301.05687 [quant-ph]} \BibitemShut
  {NoStop}%
\bibitem [{\citenamefont {Wang}\ \emph
  {et~al.}(2025{\natexlab{a}})\citenamefont {Wang}, \citenamefont {Wu},\ and\
  \citenamefont {Wang}}]{WangWuWang2025}%
  \BibitemOpen
  \bibfield  {author} {\bibinfo {author} {\bibfnamefont {Z.}~\bibnamefont
  {Wang}}, \bibinfo {author} {\bibfnamefont {Z.}~\bibnamefont {Wu}},\ and\
  \bibinfo {author} {\bibfnamefont {Z.}~\bibnamefont {Wang}},\ }\bibfield
  {title} {\bibinfo {title} {Intrinsic mixed-state topological order},\ }\href
  {https://doi.org/10.1103/PRXQuantum.6.010314} {\bibfield  {journal} {\bibinfo
   {journal} {PRX Quantum}\ }\textbf {\bibinfo {volume} {6}},\ \bibinfo {pages}
  {010314} (\bibinfo {year} {2025}{\natexlab{a}})},\ \Eprint
  {https://arxiv.org/abs/2307.13758} {arXiv:2307.13758 [quant-ph]} \BibitemShut
  {NoStop}%
\bibitem [{\citenamefont {Chen}\ and\ \citenamefont
  {Grover}(2024{\natexlab{a}})}]{ChenGrover2024}%
  \BibitemOpen
  \bibfield  {author} {\bibinfo {author} {\bibfnamefont {Y.-H.}\ \bibnamefont
  {Chen}}\ and\ \bibinfo {author} {\bibfnamefont {T.}~\bibnamefont {Grover}},\
  }\bibfield  {title} {\bibinfo {title} {Separability transitions in
  topological states induced by local decoherence},\ }\href
  {https://doi.org/10.1103/PhysRevLett.132.170602} {\bibfield  {journal}
  {\bibinfo  {journal} {Physical Review Letters}\ }\textbf {\bibinfo {volume}
  {132}},\ \bibinfo {pages} {170602} (\bibinfo {year} {2024}{\natexlab{a}})},\
  \Eprint {https://arxiv.org/abs/2309.11879} {arXiv:2309.11879 [quant-ph]}
  \BibitemShut {NoStop}%
\bibitem [{\citenamefont {Sala}\ \emph {et~al.}(2026)\citenamefont {Sala},
  \citenamefont {Pollmann}, \citenamefont {Oshikawa},\ and\ \citenamefont
  {You}}]{sala2026entanglement}%
  \BibitemOpen
  \bibfield  {author} {\bibinfo {author} {\bibfnamefont {P.}~\bibnamefont
  {Sala}}, \bibinfo {author} {\bibfnamefont {F.}~\bibnamefont {Pollmann}},
  \bibinfo {author} {\bibfnamefont {M.}~\bibnamefont {Oshikawa}},\ and\
  \bibinfo {author} {\bibfnamefont {Y.}~\bibnamefont {You}},\ }\bibfield
  {title} {\bibinfo {title} {Entanglement holography in quantum phases via
  twisted r{\'e}nyi-n correlators},\ }\href@noop {} {\bibfield  {journal}
  {\bibinfo  {journal} {Quantum Science and Technology}\ }\textbf {\bibinfo
  {volume} {11}},\ \bibinfo {pages} {025017} (\bibinfo {year}
  {2026})}\BibitemShut {NoStop}%
\bibitem [{\citenamefont {Yin}\ and\ \citenamefont {Liu}(2023)}]{YinLiu2023}%
  \BibitemOpen
  \bibfield  {author} {\bibinfo {author} {\bibfnamefont {C.}~\bibnamefont
  {Yin}}\ and\ \bibinfo {author} {\bibfnamefont {S.}~\bibnamefont {Liu}},\
  }\bibfield  {title} {\bibinfo {title} {Mixed-state entanglement measures in
  topological order},\ }\href {https://doi.org/10.1103/PhysRevB.108.035152}
  {\bibfield  {journal} {\bibinfo  {journal} {Physical Review B}\ }\textbf
  {\bibinfo {volume} {108}},\ \bibinfo {pages} {035152} (\bibinfo {year}
  {2023})},\ \Eprint {https://arxiv.org/abs/2301.08207} {arXiv:2301.08207
  [cond-mat.str-el]} \BibitemShut {NoStop}%
\bibitem [{\citenamefont {Sohal}\ and\ \citenamefont
  {Prem}(2025)}]{SohalPrem2025}%
  \BibitemOpen
  \bibfield  {author} {\bibinfo {author} {\bibfnamefont {R.}~\bibnamefont
  {Sohal}}\ and\ \bibinfo {author} {\bibfnamefont {A.}~\bibnamefont {Prem}},\
  }\bibfield  {title} {\bibinfo {title} {Noisy approach to intrinsically
  mixed-state topological order},\ }\href
  {https://doi.org/10.1103/PRXQuantum.6.010313} {\bibfield  {journal} {\bibinfo
   {journal} {PRX Quantum}\ }\textbf {\bibinfo {volume} {6}},\ \bibinfo {pages}
  {010313} (\bibinfo {year} {2025})},\ \Eprint
  {https://arxiv.org/abs/2403.13879} {arXiv:2403.13879 [quant-ph]} \BibitemShut
  {NoStop}%
\bibitem [{\citenamefont {Ellison}\ and\ \citenamefont
  {Cheng}(2025)}]{EllisonCheng2025}%
  \BibitemOpen
  \bibfield  {author} {\bibinfo {author} {\bibfnamefont {T.~D.}\ \bibnamefont
  {Ellison}}\ and\ \bibinfo {author} {\bibfnamefont {M.}~\bibnamefont
  {Cheng}},\ }\bibfield  {title} {\bibinfo {title} {Toward a classification of
  mixed-state topological orders in two dimensions},\ }\href
  {https://doi.org/10.1103/PRXQuantum.6.010315} {\bibfield  {journal} {\bibinfo
   {journal} {PRX Quantum}\ }\textbf {\bibinfo {volume} {6}},\ \bibinfo {pages}
  {010315} (\bibinfo {year} {2025})},\ \Eprint
  {https://arxiv.org/abs/2405.02390} {arXiv:2405.02390 [cond-mat.str-el]}
  \BibitemShut {NoStop}%
\bibitem [{\citenamefont {Wang}\ \emph
  {et~al.}(2025{\natexlab{b}})\citenamefont {Wang}, \citenamefont {Song},
  \citenamefont {Meng},\ and\ \citenamefont {Grover}}]{WangSongMengGrover2025}%
  \BibitemOpen
  \bibfield  {author} {\bibinfo {author} {\bibfnamefont {T.-T.}\ \bibnamefont
  {Wang}}, \bibinfo {author} {\bibfnamefont {M.}~\bibnamefont {Song}}, \bibinfo
  {author} {\bibfnamefont {Z.~Y.}\ \bibnamefont {Meng}},\ and\ \bibinfo
  {author} {\bibfnamefont {T.}~\bibnamefont {Grover}},\ }\bibfield  {title}
  {\bibinfo {title} {Analog of topological entanglement entropy for mixed
  states},\ }\href {https://doi.org/10.1103/PRXQuantum.6.010358} {\bibfield
  {journal} {\bibinfo  {journal} {PRX Quantum}\ }\textbf {\bibinfo {volume}
  {6}},\ \bibinfo {pages} {010358} (\bibinfo {year} {2025}{\natexlab{b}})},\
  \Eprint {https://arxiv.org/abs/2407.20500} {arXiv:2407.20500 [quant-ph]}
  \BibitemShut {NoStop}%
\bibitem [{\citenamefont {Kuno}\ \emph {et~al.}(2025)\citenamefont {Kuno},
  \citenamefont {Orito},\ and\ \citenamefont
  {Ichinose}}]{KunoOritoIchinose2025IMTO}%
  \BibitemOpen
  \bibfield  {author} {\bibinfo {author} {\bibfnamefont {Y.}~\bibnamefont
  {Kuno}}, \bibinfo {author} {\bibfnamefont {T.}~\bibnamefont {Orito}},\ and\
  \bibinfo {author} {\bibfnamefont {I.}~\bibnamefont {Ichinose}},\ }\bibfield
  {title} {\bibinfo {title} {Intrinsic mixed-state topological order in a
  stabilizer system under stochastic decoherence: Strong-to-weak spontaneous
  symmetry breaking from a percolation point of view},\ }\href
  {https://doi.org/10.1103/PhysRevB.111.064111} {\bibfield  {journal} {\bibinfo
   {journal} {Physical Review B}\ }\textbf {\bibinfo {volume} {111}},\ \bibinfo
  {pages} {064111} (\bibinfo {year} {2025})},\ \Eprint
  {https://arxiv.org/abs/2410.14258} {arXiv:2410.14258 [quant-ph]} \BibitemShut
  {NoStop}%
\bibitem [{\citenamefont {Lessa}\ \emph
  {et~al.}(2025{\natexlab{a}})\citenamefont {Lessa}, \citenamefont {Sang},
  \citenamefont {Lu}, \citenamefont {Hsieh},\ and\ \citenamefont
  {Wang}}]{LessaSangLuHsiehWang2025}%
  \BibitemOpen
  \bibfield  {author} {\bibinfo {author} {\bibfnamefont {L.~A.}\ \bibnamefont
  {Lessa}}, \bibinfo {author} {\bibfnamefont {S.}~\bibnamefont {Sang}},
  \bibinfo {author} {\bibfnamefont {T.-C.}\ \bibnamefont {Lu}}, \bibinfo
  {author} {\bibfnamefont {T.~H.}\ \bibnamefont {Hsieh}},\ and\ \bibinfo
  {author} {\bibfnamefont {C.}~\bibnamefont {Wang}},\ }\href
  {https://doi.org/10.48550/arXiv.2503.12792} {\bibinfo {title} {Higher-form
  anomaly and long-range entanglement of mixed states}} (\bibinfo {year}
  {2025}{\natexlab{a}}),\ \Eprint {https://arxiv.org/abs/2503.12792}
  {arXiv:2503.12792 [quant-ph]} \BibitemShut {NoStop}%
\bibitem [{\citenamefont {Aldossari}\ \emph {et~al.}(2025)\citenamefont
  {Aldossari}, \citenamefont {Blinov},\ and\ \citenamefont
  {Luo}}]{AldossariBlinovLuo2025}%
  \BibitemOpen
  \bibfield  {author} {\bibinfo {author} {\bibfnamefont {B.}~\bibnamefont
  {Aldossari}}, \bibinfo {author} {\bibfnamefont {S.}~\bibnamefont {Blinov}},\
  and\ \bibinfo {author} {\bibfnamefont {Z.-X.}\ \bibnamefont {Luo}},\ }\href
  {https://doi.org/10.48550/arXiv.2507.22989} {\bibinfo {title} {Tensor network
  representations for intrinsically mixed-state topological orders}} (\bibinfo
  {year} {2025}),\ \Eprint {https://arxiv.org/abs/2507.22989} {arXiv:2507.22989
  [cond-mat.str-el]} \BibitemShut {NoStop}%
\bibitem [{\citenamefont {Sang}\ \emph {et~al.}(2024)\citenamefont {Sang},
  \citenamefont {Zou},\ and\ \citenamefont {Hsieh}}]{SangZouHsieh2024}%
  \BibitemOpen
  \bibfield  {author} {\bibinfo {author} {\bibfnamefont {S.}~\bibnamefont
  {Sang}}, \bibinfo {author} {\bibfnamefont {Y.}~\bibnamefont {Zou}},\ and\
  \bibinfo {author} {\bibfnamefont {T.~H.}\ \bibnamefont {Hsieh}},\ }\bibfield
  {title} {\bibinfo {title} {Mixed-state quantum phases: Renormalization and
  quantum error correction},\ }\href
  {https://doi.org/10.1103/PhysRevX.14.031044} {\bibfield  {journal} {\bibinfo
  {journal} {Physical Review X}\ }\textbf {\bibinfo {volume} {14}},\ \bibinfo
  {pages} {031044} (\bibinfo {year} {2024})},\ \Eprint
  {https://arxiv.org/abs/2310.08639} {arXiv:2310.08639 [quant-ph]} \BibitemShut
  {NoStop}%
\bibitem [{\citenamefont {Sang}\ and\ \citenamefont
  {Hsieh}(2025)}]{SangHsieh2025}%
  \BibitemOpen
  \bibfield  {author} {\bibinfo {author} {\bibfnamefont {S.}~\bibnamefont
  {Sang}}\ and\ \bibinfo {author} {\bibfnamefont {T.~H.}\ \bibnamefont
  {Hsieh}},\ }\bibfield  {title} {\bibinfo {title} {Stability of mixed-state
  quantum phases via finite markov length},\ }\href
  {https://doi.org/10.1103/PhysRevLett.134.070403} {\bibfield  {journal}
  {\bibinfo  {journal} {Physical Review Letters}\ }\textbf {\bibinfo {volume}
  {134}},\ \bibinfo {pages} {070403} (\bibinfo {year} {2025})},\ \Eprint
  {https://arxiv.org/abs/2404.07251} {arXiv:2404.07251 [quant-ph]} \BibitemShut
  {NoStop}%
\bibitem [{\citenamefont {Lu}(2024)}]{Lu2024BoundaryDecoherence}%
  \BibitemOpen
  \bibfield  {author} {\bibinfo {author} {\bibfnamefont {T.-C.}\ \bibnamefont
  {Lu}},\ }\bibfield  {title} {\bibinfo {title} {Disentangling transitions in
  topological order induced by boundary decoherence},\ }\href
  {https://doi.org/10.1103/PhysRevB.110.125145} {\bibfield  {journal} {\bibinfo
   {journal} {Physical Review B}\ }\textbf {\bibinfo {volume} {110}},\ \bibinfo
  {pages} {125145} (\bibinfo {year} {2024})},\ \Eprint
  {https://arxiv.org/abs/2404.06514} {arXiv:2404.06514 [quant-ph]} \BibitemShut
  {NoStop}%
\bibitem [{\citenamefont {Chen}\ and\ \citenamefont
  {Grover}(2024{\natexlab{b}})}]{ChenGrover2024Unconventional}%
  \BibitemOpen
  \bibfield  {author} {\bibinfo {author} {\bibfnamefont {Y.-H.}\ \bibnamefont
  {Chen}}\ and\ \bibinfo {author} {\bibfnamefont {T.}~\bibnamefont {Grover}},\
  }\bibfield  {title} {\bibinfo {title} {Unconventional topological mixed-state
  transition and critical phase induced by self-dual coherent errors},\ }\href
  {https://doi.org/10.1103/PhysRevB.110.125152} {\bibfield  {journal} {\bibinfo
   {journal} {Physical Review B}\ }\textbf {\bibinfo {volume} {110}},\ \bibinfo
  {pages} {125152} (\bibinfo {year} {2024}{\natexlab{b}})},\ \Eprint
  {https://arxiv.org/abs/2403.06553} {arXiv:2403.06553 [quant-ph]} \BibitemShut
  {NoStop}%
\bibitem [{\citenamefont {Lu}\ and\ \citenamefont {Vijay}(2023)}]{LuVijay2023}%
  \BibitemOpen
  \bibfield  {author} {\bibinfo {author} {\bibfnamefont {T.-C.}\ \bibnamefont
  {Lu}}\ and\ \bibinfo {author} {\bibfnamefont {S.}~\bibnamefont {Vijay}},\
  }\bibfield  {title} {\bibinfo {title} {Characterizing long-range entanglement
  in a mixed state through an emergent order on the entangling surface},\
  }\href {https://doi.org/10.1103/PhysRevResearch.5.033031} {\bibfield
  {journal} {\bibinfo  {journal} {Physical Review Research}\ }\textbf {\bibinfo
  {volume} {5}},\ \bibinfo {pages} {033031} (\bibinfo {year} {2023})},\ \Eprint
  {https://arxiv.org/abs/2201.07792} {arXiv:2201.07792 [cond-mat.str-el]}
  \BibitemShut {NoStop}%
\bibitem [{\citenamefont {Kim}\ \emph {et~al.}(2025{\natexlab{a}})\citenamefont
  {Kim}, \citenamefont {Lavasani},\ and\ \citenamefont
  {Vijay}}]{KimLavasaniVijay2025}%
  \BibitemOpen
  \bibfield  {author} {\bibinfo {author} {\bibfnamefont {Y.}~\bibnamefont
  {Kim}}, \bibinfo {author} {\bibfnamefont {A.}~\bibnamefont {Lavasani}},\ and\
  \bibinfo {author} {\bibfnamefont {S.}~\bibnamefont {Vijay}},\ }\bibfield
  {title} {\bibinfo {title} {Persistent topological negativity in a
  high-temperature mixed state},\ }\href {https://doi.org/10.1103/66pk-1byg}
  {\bibfield  {journal} {\bibinfo  {journal} {Physical Review B}\ }\textbf
  {\bibinfo {volume} {112}},\ \bibinfo {pages} {L060304} (\bibinfo {year}
  {2025}{\natexlab{a}})},\ \Eprint {https://arxiv.org/abs/2408.00066}
  {arXiv:2408.00066 [quant-ph]} \BibitemShut {NoStop}%
\bibitem [{\citenamefont {Huang}\ \emph
  {et~al.}(2025{\natexlab{a}})\citenamefont {Huang}, \citenamefont
  {Colmenarez}, \citenamefont {M{\"u}ller},\ and\ \citenamefont
  {Diehl}}]{HuangColmenarezMullerDiehl2025}%
  \BibitemOpen
  \bibfield  {author} {\bibinfo {author} {\bibfnamefont {Z.-M.}\ \bibnamefont
  {Huang}}, \bibinfo {author} {\bibfnamefont {L.}~\bibnamefont {Colmenarez}},
  \bibinfo {author} {\bibfnamefont {M.}~\bibnamefont {M{\"u}ller}},\ and\
  \bibinfo {author} {\bibfnamefont {S.}~\bibnamefont {Diehl}},\ }\bibfield
  {title} {\bibinfo {title} {Coherent information as a mixed-state topological
  order parameter of fermions},\ }\href {https://doi.org/10.1103/fx56-8nvy}
  {\bibfield  {journal} {\bibinfo  {journal} {Physical Review Research}\
  }\textbf {\bibinfo {volume} {7}},\ \bibinfo {pages} {043009} (\bibinfo {year}
  {2025}{\natexlab{a}})},\ \Eprint {https://arxiv.org/abs/2412.12279}
  {arXiv:2412.12279 [quant-ph]} \BibitemShut {NoStop}%
\bibitem [{\citenamefont {Wang}\ \emph {et~al.}(2024)\citenamefont {Wang},
  \citenamefont {Dai}, \citenamefont {Wang},\ and\ \citenamefont
  {Wang}}]{WangDaiWangWang2024}%
  \BibitemOpen
  \bibfield  {author} {\bibinfo {author} {\bibfnamefont {Z.}~\bibnamefont
  {Wang}}, \bibinfo {author} {\bibfnamefont {X.-D.}\ \bibnamefont {Dai}},
  \bibinfo {author} {\bibfnamefont {H.-R.}\ \bibnamefont {Wang}},\ and\
  \bibinfo {author} {\bibfnamefont {Z.}~\bibnamefont {Wang}},\ }\bibfield
  {title} {\bibinfo {title} {Topologically ordered steady states in open
  quantum systems},\ }\href {https://doi.org/10.21468/SciPostPhys.17.6.167}
  {\bibfield  {journal} {\bibinfo  {journal} {SciPost Physics}\ }\textbf
  {\bibinfo {volume} {17}},\ \bibinfo {pages} {167} (\bibinfo {year} {2024})},\
  \Eprint {https://arxiv.org/abs/2306.12482} {arXiv:2306.12482 [quant-ph]}
  \BibitemShut {NoStop}%
\bibitem [{\citenamefont {Tang}\ and\ \citenamefont {Bao}(2025)}]{TangBao2025}%
  \BibitemOpen
  \bibfield  {author} {\bibinfo {author} {\bibfnamefont {Y.}~\bibnamefont
  {Tang}}\ and\ \bibinfo {author} {\bibfnamefont {Y.}~\bibnamefont {Bao}},\
  }\bibfield  {title} {\bibinfo {title} {Phases of floquet code under local
  decoherence},\ }\href {https://doi.org/10.1103/PhysRevA.112.062437}
  {\bibfield  {journal} {\bibinfo  {journal} {Physical Review A}\ }\textbf
  {\bibinfo {volume} {112}},\ \bibinfo {pages} {062437} (\bibinfo {year}
  {2025})},\ \Eprint {https://arxiv.org/abs/2504.19041} {arXiv:2504.19041
  [quant-ph]} \BibitemShut {NoStop}%
\bibitem [{\citenamefont {Zou}\ \emph {et~al.}(2023)\citenamefont {Zou},
  \citenamefont {Sang},\ and\ \citenamefont {Hsieh}}]{ZouSangHsieh2023}%
  \BibitemOpen
  \bibfield  {author} {\bibinfo {author} {\bibfnamefont {Y.}~\bibnamefont
  {Zou}}, \bibinfo {author} {\bibfnamefont {S.}~\bibnamefont {Sang}},\ and\
  \bibinfo {author} {\bibfnamefont {T.~H.}\ \bibnamefont {Hsieh}},\ }\bibfield
  {title} {\bibinfo {title} {Channeling quantum criticality},\ }\href
  {https://doi.org/10.1103/PhysRevLett.130.250403} {\bibfield  {journal}
  {\bibinfo  {journal} {Physical Review Letters}\ }\textbf {\bibinfo {volume}
  {130}},\ \bibinfo {pages} {250403} (\bibinfo {year} {2023})},\ \Eprint
  {https://arxiv.org/abs/2301.07141} {arXiv:2301.07141 [quant-ph]} \BibitemShut
  {NoStop}%
\bibitem [{\citenamefont {Sala}\ and\ \citenamefont
  {Verresen}(2025)}]{SalaVerresen2025}%
  \BibitemOpen
  \bibfield  {author} {\bibinfo {author} {\bibfnamefont {P.}~\bibnamefont
  {Sala}}\ and\ \bibinfo {author} {\bibfnamefont {R.}~\bibnamefont
  {Verresen}},\ }\bibfield  {title} {\bibinfo {title} {Stability and loop
  models from decohering non-abelian topological order},\ }\href
  {https://doi.org/10.1103/fy9r-hpcw} {\bibfield  {journal} {\bibinfo
  {journal} {Physical Review Letters}\ }\textbf {\bibinfo {volume} {134}},\
  \bibinfo {pages} {250403} (\bibinfo {year} {2025})},\ \Eprint
  {https://arxiv.org/abs/2409.12230} {arXiv:2409.12230 [quant-ph]} \BibitemShut
  {NoStop}%
\bibitem [{\citenamefont {Sala}\ \emph {et~al.}(2025)\citenamefont {Sala},
  \citenamefont {Alicea},\ and\ \citenamefont
  {Verresen}}]{SalaAliceaVerresen2025}%
  \BibitemOpen
  \bibfield  {author} {\bibinfo {author} {\bibfnamefont {P.}~\bibnamefont
  {Sala}}, \bibinfo {author} {\bibfnamefont {J.}~\bibnamefont {Alicea}},\ and\
  \bibinfo {author} {\bibfnamefont {R.}~\bibnamefont {Verresen}},\ }\bibfield
  {title} {\bibinfo {title} {Decoherence and wave-function deformation of
  {$D_4$} non-abelian topological order},\ }\href
  {https://doi.org/10.1103/5ywn-6d3q} {\bibfield  {journal} {\bibinfo
  {journal} {Physical Review X}\ }\textbf {\bibinfo {volume} {15}},\ \bibinfo
  {pages} {031002} (\bibinfo {year} {2025})},\ \Eprint
  {https://arxiv.org/abs/2409.12948} {arXiv:2409.12948 [quant-ph]} \BibitemShut
  {NoStop}%
\bibitem [{\citenamefont {Chirame}\ \emph
  {et~al.}(2025{\natexlab{b}})\citenamefont {Chirame}, \citenamefont {Prem},
  \citenamefont {Gopalakrishnan},\ and\ \citenamefont
  {Burnell}}]{ChiramePremGopalakrishnanBurnell2025}%
  \BibitemOpen
  \bibfield  {author} {\bibinfo {author} {\bibfnamefont {S.}~\bibnamefont
  {Chirame}}, \bibinfo {author} {\bibfnamefont {A.}~\bibnamefont {Prem}},
  \bibinfo {author} {\bibfnamefont {S.}~\bibnamefont {Gopalakrishnan}},\ and\
  \bibinfo {author} {\bibfnamefont {F.~J.}\ \bibnamefont {Burnell}},\
  }\bibfield  {title} {\bibinfo {title} {Stabilizing non-abelian topological
  order against heralded noise via local lindbladian dynamics},\ }\href
  {https://doi.org/10.1103/zf7y-hxtq} {\bibfield  {journal} {\bibinfo
  {journal} {PRX Quantum}\ }\textbf {\bibinfo {volume} {6}},\ \bibinfo {pages}
  {030363} (\bibinfo {year} {2025}{\natexlab{b}})},\ \Eprint
  {https://arxiv.org/abs/2410.21402} {arXiv:2410.21402 [quant-ph]} \BibitemShut
  {NoStop}%
\bibitem [{\citenamefont {Xu}\ and\ \citenamefont {Jian}(2025)}]{XuJian2025}%
  \BibitemOpen
  \bibfield  {author} {\bibinfo {author} {\bibfnamefont {Y.}~\bibnamefont
  {Xu}}\ and\ \bibinfo {author} {\bibfnamefont {C.-M.}\ \bibnamefont {Jian}},\
  }\bibfield  {title} {\bibinfo {title} {Average-exact mixed anomalies and
  compatible phases},\ }\href {https://doi.org/10.1103/PhysRevB.111.125128}
  {\bibfield  {journal} {\bibinfo  {journal} {Physical Review B}\ }\textbf
  {\bibinfo {volume} {111}},\ \bibinfo {pages} {125128} (\bibinfo {year}
  {2025})},\ \Eprint {https://arxiv.org/abs/2406.07417} {arXiv:2406.07417
  [cond-mat.str-el]} \BibitemShut {NoStop}%
\bibitem [{\citenamefont {Lu}\ \emph {et~al.}(2026)\citenamefont {Lu},
  \citenamefont {Silveira},\ and\ \citenamefont {You}}]{lu2026nonequilibrium}%
  \BibitemOpen
  \bibfield  {author} {\bibinfo {author} {\bibfnamefont {S.}~\bibnamefont
  {Lu}}, \bibinfo {author} {\bibfnamefont {L.~Q.}\ \bibnamefont {Silveira}},\
  and\ \bibinfo {author} {\bibfnamefont {Y.}~\bibnamefont {You}},\ }\bibfield
  {title} {\bibinfo {title} {Nonequilibrium topological response under charge
  dephasing},\ }\href@noop {} {\bibfield  {journal} {\bibinfo  {journal} {arXiv
  preprint arXiv:2602.23484}\ } (\bibinfo {year} {2026})}\BibitemShut {NoStop}%
\bibitem [{\citenamefont {Ziereis}\ \emph {et~al.}(2025)\citenamefont
  {Ziereis}, \citenamefont {Moudgalya},\ and\ \citenamefont
  {Knap}}]{ziereis2025strong}%
  \BibitemOpen
  \bibfield  {author} {\bibinfo {author} {\bibfnamefont {N.}~\bibnamefont
  {Ziereis}}, \bibinfo {author} {\bibfnamefont {S.}~\bibnamefont {Moudgalya}},\
  and\ \bibinfo {author} {\bibfnamefont {M.}~\bibnamefont {Knap}},\ }\bibfield
  {title} {\bibinfo {title} {Strong-to-weak symmetry breaking phases in steady
  states of quantum operations},\ }\href@noop {} {\bibfield  {journal}
  {\bibinfo  {journal} {arXiv preprint arXiv:2509.09669}\ } (\bibinfo {year}
  {2025})}\BibitemShut {NoStop}%
\bibitem [{\citenamefont {Zhang}\ \emph
  {et~al.}(2026{\natexlab{b}})\citenamefont {Zhang}, \citenamefont {Li},
  \citenamefont {Bi}, \citenamefont {Wei},\ and\ \citenamefont
  {Song}}]{Zhang2026Decohering}%
  \BibitemOpen
  \bibfield  {author} {\bibinfo {author} {\bibfnamefont {S.}~\bibnamefont
  {Zhang}}, \bibinfo {author} {\bibfnamefont {L.}~\bibnamefont {Li}}, \bibinfo
  {author} {\bibfnamefont {Z.}~\bibnamefont {Bi}}, \bibinfo {author}
  {\bibfnamefont {T.-C.}\ \bibnamefont {Wei}},\ and\ \bibinfo {author}
  {\bibfnamefont {Z.}~\bibnamefont {Song}},\ }\bibfield  {title} {\bibinfo
  {title} {Decohering kitaev's sixteenfold way: A holographic approach},\
  }\href@noop {} {\bibfield  {journal} {\bibinfo  {journal} {arXiv preprint
  arXiv:2610.03610}\ } (\bibinfo {year} {2026}{\natexlab{b}})}\BibitemShut
  {NoStop}%
\bibitem [{\citenamefont {Lee}\ \emph {et~al.}(2023)\citenamefont {Lee},
  \citenamefont {Jian},\ and\ \citenamefont {Xu}}]{LeeJianXu2023}%
  \BibitemOpen
  \bibfield  {author} {\bibinfo {author} {\bibfnamefont {J.~Y.}\ \bibnamefont
  {Lee}}, \bibinfo {author} {\bibfnamefont {C.-M.}\ \bibnamefont {Jian}},\ and\
  \bibinfo {author} {\bibfnamefont {C.}~\bibnamefont {Xu}},\ }\bibfield
  {title} {\bibinfo {title} {Quantum criticality under decoherence or weak
  measurement},\ }\href {https://doi.org/10.1103/PRXQuantum.4.030317}
  {\bibfield  {journal} {\bibinfo  {journal} {PRX Quantum}\ }\textbf {\bibinfo
  {volume} {4}},\ \bibinfo {pages} {030317} (\bibinfo {year} {2023})},\ \Eprint
  {https://arxiv.org/abs/2301.05238} {arXiv:2301.05238 [cond-mat.str-el]}
  \BibitemShut {NoStop}%
\bibitem [{\citenamefont {Sala}\ \emph {et~al.}(2024)\citenamefont {Sala},
  \citenamefont {Gopalakrishnan}, \citenamefont {Oshikawa},\ and\ \citenamefont
  {You}}]{Sala2024}%
  \BibitemOpen
  \bibfield  {author} {\bibinfo {author} {\bibfnamefont {P.}~\bibnamefont
  {Sala}}, \bibinfo {author} {\bibfnamefont {S.}~\bibnamefont
  {Gopalakrishnan}}, \bibinfo {author} {\bibfnamefont {M.}~\bibnamefont
  {Oshikawa}},\ and\ \bibinfo {author} {\bibfnamefont {Y.}~\bibnamefont
  {You}},\ }\bibfield  {title} {\bibinfo {title} {Spontaneous strong symmetry
  breaking in open systems: Purification perspective},\ }\href
  {https://doi.org/10.1103/PhysRevB.110.155150} {\bibfield  {journal} {\bibinfo
   {journal} {Physical Review B}\ }\textbf {\bibinfo {volume} {110}},\ \bibinfo
  {pages} {155150} (\bibinfo {year} {2024})},\ \Eprint
  {https://arxiv.org/abs/2405.02402} {arXiv:2405.02402 [quant-ph]} \BibitemShut
  {NoStop}%
\bibitem [{\citenamefont {Lessa}\ \emph
  {et~al.}(2025{\natexlab{b}})\citenamefont {Lessa}, \citenamefont {Ma},
  \citenamefont {Zhang}, \citenamefont {Bi}, \citenamefont {Cheng},\ and\
  \citenamefont {Wang}}]{Lessa2025SWSSB}%
  \BibitemOpen
  \bibfield  {author} {\bibinfo {author} {\bibfnamefont {L.~A.}\ \bibnamefont
  {Lessa}}, \bibinfo {author} {\bibfnamefont {R.}~\bibnamefont {Ma}}, \bibinfo
  {author} {\bibfnamefont {J.-H.}\ \bibnamefont {Zhang}}, \bibinfo {author}
  {\bibfnamefont {Z.}~\bibnamefont {Bi}}, \bibinfo {author} {\bibfnamefont
  {M.}~\bibnamefont {Cheng}},\ and\ \bibinfo {author} {\bibfnamefont
  {C.}~\bibnamefont {Wang}},\ }\bibfield  {title} {\bibinfo {title}
  {Strong-to-weak spontaneous symmetry breaking in mixed quantum states},\
  }\href {https://doi.org/10.1103/PRXQuantum.6.010344} {\bibfield  {journal}
  {\bibinfo  {journal} {PRX Quantum}\ }\textbf {\bibinfo {volume} {6}},\
  \bibinfo {pages} {010344} (\bibinfo {year} {2025}{\natexlab{b}})},\ \Eprint
  {https://arxiv.org/abs/2405.03639} {arXiv:2405.03639 [quant-ph]} \BibitemShut
  {NoStop}%
\bibitem [{\citenamefont {Huang}\ \emph
  {et~al.}(2025{\natexlab{b}})\citenamefont {Huang}, \citenamefont {Qi},
  \citenamefont {Zhang},\ and\ \citenamefont {Lucas}}]{HuangQiZhangLucas2025}%
  \BibitemOpen
  \bibfield  {author} {\bibinfo {author} {\bibfnamefont {X.}~\bibnamefont
  {Huang}}, \bibinfo {author} {\bibfnamefont {M.}~\bibnamefont {Qi}}, \bibinfo
  {author} {\bibfnamefont {J.-H.}\ \bibnamefont {Zhang}},\ and\ \bibinfo
  {author} {\bibfnamefont {A.}~\bibnamefont {Lucas}},\ }\bibfield  {title}
  {\bibinfo {title} {Hydrodynamics as the effective field theory of
  strong-to-weak spontaneous symmetry breaking},\ }\href
  {https://doi.org/10.1103/PhysRevB.111.125147} {\bibfield  {journal} {\bibinfo
   {journal} {Physical Review B}\ }\textbf {\bibinfo {volume} {111}},\ \bibinfo
  {pages} {125147} (\bibinfo {year} {2025}{\natexlab{b}})},\ \Eprint
  {https://arxiv.org/abs/2407.08760} {arXiv:2407.08760 [cond-mat.str-el]}
  \BibitemShut {NoStop}%
\bibitem [{\citenamefont {Gu}\ \emph {et~al.}(2025)\citenamefont {Gu},
  \citenamefont {Wang},\ and\ \citenamefont {Wang}}]{GuWangWang2025}%
  \BibitemOpen
  \bibfield  {author} {\bibinfo {author} {\bibfnamefont {D.}~\bibnamefont
  {Gu}}, \bibinfo {author} {\bibfnamefont {Z.}~\bibnamefont {Wang}},\ and\
  \bibinfo {author} {\bibfnamefont {Z.}~\bibnamefont {Wang}},\ }\bibfield
  {title} {\bibinfo {title} {Spontaneous symmetry breaking in open quantum
  systems: Strong, weak, and strong-to-weak},\ }\href
  {https://doi.org/10.1103/3g6d-gn7b} {\bibfield  {journal} {\bibinfo
  {journal} {Physical Review B}\ }\textbf {\bibinfo {volume} {112}},\ \bibinfo
  {pages} {245123} (\bibinfo {year} {2025})},\ \Eprint
  {https://arxiv.org/abs/2406.19381} {arXiv:2406.19381 [quant-ph]} \BibitemShut
  {NoStop}%
\bibitem [{\citenamefont {Kuno}\ \emph {et~al.}(2024)\citenamefont {Kuno},
  \citenamefont {Orito},\ and\ \citenamefont
  {Ichinose}}]{KunoOritoIchinose2024}%
  \BibitemOpen
  \bibfield  {author} {\bibinfo {author} {\bibfnamefont {Y.}~\bibnamefont
  {Kuno}}, \bibinfo {author} {\bibfnamefont {T.}~\bibnamefont {Orito}},\ and\
  \bibinfo {author} {\bibfnamefont {I.}~\bibnamefont {Ichinose}},\ }\bibfield
  {title} {\bibinfo {title} {Strong-to-weak symmetry breaking states in
  stochastic dephasing stabilizer circuits},\ }\href
  {https://doi.org/10.1103/PhysRevB.110.094106} {\bibfield  {journal} {\bibinfo
   {journal} {Physical Review B}\ }\textbf {\bibinfo {volume} {110}},\ \bibinfo
  {pages} {094106} (\bibinfo {year} {2024})},\ \Eprint
  {https://arxiv.org/abs/2408.04241} {arXiv:2408.04241 [quant-ph]} \BibitemShut
  {NoStop}%
\bibitem [{\citenamefont {Liu}\ \emph {et~al.}(2025)\citenamefont {Liu},
  \citenamefont {Chen}, \citenamefont {Zhang}, \citenamefont {Zhou},\ and\
  \citenamefont {Zhang}}]{LiuChenZhangZhouZhang2025}%
  \BibitemOpen
  \bibfield  {author} {\bibinfo {author} {\bibfnamefont {Z.}~\bibnamefont
  {Liu}}, \bibinfo {author} {\bibfnamefont {L.}~\bibnamefont {Chen}}, \bibinfo
  {author} {\bibfnamefont {Y.}~\bibnamefont {Zhang}}, \bibinfo {author}
  {\bibfnamefont {S.}~\bibnamefont {Zhou}},\ and\ \bibinfo {author}
  {\bibfnamefont {P.}~\bibnamefont {Zhang}},\ }\bibfield  {title} {\bibinfo
  {title} {Diagnosing strong-to-weak symmetry breaking via wightman
  correlators},\ }\href {https://doi.org/10.1038/s42005-025-02199-7} {\bibfield
   {journal} {\bibinfo  {journal} {Communications Physics}\ }\textbf {\bibinfo
  {volume} {8}},\ \bibinfo {pages} {274} (\bibinfo {year} {2025})},\ \Eprint
  {https://arxiv.org/abs/2410.09327} {arXiv:2410.09327 [quant-ph]} \BibitemShut
  {NoStop}%
\bibitem [{\citenamefont {Weinstein}(2025)}]{Weinstein2025}%
  \BibitemOpen
  \bibfield  {author} {\bibinfo {author} {\bibfnamefont {Z.}~\bibnamefont
  {Weinstein}},\ }\bibfield  {title} {\bibinfo {title} {Efficient detection of
  strong-to-weak spontaneous symmetry breaking via the r{\\'e}nyi-1
  correlator},\ }\href {https://doi.org/10.1103/PhysRevLett.134.150405}
  {\bibfield  {journal} {\bibinfo  {journal} {Physical Review Letters}\
  }\textbf {\bibinfo {volume} {134}},\ \bibinfo {pages} {150405} (\bibinfo
  {year} {2025})},\ \Eprint {https://arxiv.org/abs/2410.23512}
  {arXiv:2410.23512 [quant-ph]} \BibitemShut {NoStop}%
\bibitem [{\citenamefont {Feng}\ \emph {et~al.}(2025)\citenamefont {Feng},
  \citenamefont {Cheng},\ and\ \citenamefont
  {Ippoliti}}]{FengChengIppoliti2025}%
  \BibitemOpen
  \bibfield  {author} {\bibinfo {author} {\bibfnamefont {X.}~\bibnamefont
  {Feng}}, \bibinfo {author} {\bibfnamefont {Z.}~\bibnamefont {Cheng}},\ and\
  \bibinfo {author} {\bibfnamefont {M.}~\bibnamefont {Ippoliti}},\ }\bibfield
  {title} {\bibinfo {title} {Hardness of observing strong-to-weak symmetry
  breaking},\ }\href {https://doi.org/10.1103/1xzd-g9s5} {\bibfield  {journal}
  {\bibinfo  {journal} {Physical Review Letters}\ }\textbf {\bibinfo {volume}
  {135}},\ \bibinfo {pages} {200402} (\bibinfo {year} {2025})},\ \Eprint
  {https://arxiv.org/abs/2504.12233} {arXiv:2504.12233 [quant-ph]} \BibitemShut
  {NoStop}%
\bibitem [{\citenamefont {Wang}\ \emph {et~al.}(2026)\citenamefont {Wang},
  \citenamefont {Kiely}, \citenamefont {Tell}, \citenamefont {Obermeyer},
  \citenamefont {Barendregt}, \citenamefont {Bojovi{\\'c}}, \citenamefont
  {Preiss}, \citenamefont {Sarma}, \citenamefont {Franz}, \citenamefont
  {Fisher}, \citenamefont {Xu},\ and\ \citenamefont
  {Bloch}}]{WangKielyTellObermeyerBarendregtBojovicPreissSarmaFranzFisherXuBloch2026}%
  \BibitemOpen
  \bibfield  {author} {\bibinfo {author} {\bibfnamefont {S.}~\bibnamefont
  {Wang}}, \bibinfo {author} {\bibfnamefont {T.~G.}\ \bibnamefont {Kiely}},
  \bibinfo {author} {\bibfnamefont {D.}~\bibnamefont {Tell}}, \bibinfo {author}
  {\bibfnamefont {J.}~\bibnamefont {Obermeyer}}, \bibinfo {author}
  {\bibfnamefont {M.}~\bibnamefont {Barendregt}}, \bibinfo {author}
  {\bibfnamefont {P.}~\bibnamefont {Bojovi{\\'c}}}, \bibinfo {author}
  {\bibfnamefont {P.~M.}\ \bibnamefont {Preiss}}, \bibinfo {author}
  {\bibfnamefont {A.}~\bibnamefont {Sarma}}, \bibinfo {author} {\bibfnamefont
  {T.}~\bibnamefont {Franz}}, \bibinfo {author} {\bibfnamefont {M.~P.~A.}\
  \bibnamefont {Fisher}}, \bibinfo {author} {\bibfnamefont {C.}~\bibnamefont
  {Xu}},\ and\ \bibinfo {author} {\bibfnamefont {I.}~\bibnamefont {Bloch}},\
  }\href {https://doi.org/10.48550/arXiv.2604.16137} {\bibinfo {title}
  {Observation of strong-to-weak spontaneous symmetry breaking in a dephased
  fermi gas}} (\bibinfo {year} {2026}),\ \Eprint
  {https://arxiv.org/abs/2604.16137} {arXiv:2604.16137 [cond-mat.quant-gas]}
  \BibitemShut {NoStop}%
\bibitem [{\citenamefont {Hauser}\ \emph {et~al.}(2026)\citenamefont {Hauser},
  \citenamefont {Su}, \citenamefont {Ha}, \citenamefont {Lloyd}, \citenamefont
  {Kiely}, \citenamefont {Vasseur}, \citenamefont {Gopalakrishnan},
  \citenamefont {Xu},\ and\ \citenamefont
  {Fisher}}]{HauserSuHaLloydKielyVasseurGopalakrishnanXuFisher2026}%
  \BibitemOpen
  \bibfield  {author} {\bibinfo {author} {\bibfnamefont {J.}~\bibnamefont
  {Hauser}}, \bibinfo {author} {\bibfnamefont {K.}~\bibnamefont {Su}}, \bibinfo
  {author} {\bibfnamefont {H.}~\bibnamefont {Ha}}, \bibinfo {author}
  {\bibfnamefont {J.}~\bibnamefont {Lloyd}}, \bibinfo {author} {\bibfnamefont
  {T.~G.}\ \bibnamefont {Kiely}}, \bibinfo {author} {\bibfnamefont
  {R.}~\bibnamefont {Vasseur}}, \bibinfo {author} {\bibfnamefont
  {S.}~\bibnamefont {Gopalakrishnan}}, \bibinfo {author} {\bibfnamefont
  {C.}~\bibnamefont {Xu}},\ and\ \bibinfo {author} {\bibfnamefont {M.~P.~A.}\
  \bibnamefont {Fisher}},\ }\href {https://doi.org/10.48550/arXiv.2602.16045}
  {\bibinfo {title} {Strong-to-weak symmetry breaking in open quantum systems:
  From discrete particles to continuum hydrodynamics}} (\bibinfo {year}
  {2026}),\ \Eprint {https://arxiv.org/abs/2602.16045} {arXiv:2602.16045
  [quant-ph]} \BibitemShut {NoStop}%
\bibitem [{\citenamefont {Kim}\ \emph {et~al.}(2025{\natexlab{b}})\citenamefont
  {Kim}, \citenamefont {You},\ and\ \citenamefont
  {Han}}]{kim2025noninvertible}%
  \BibitemOpen
  \bibfield  {author} {\bibinfo {author} {\bibfnamefont {J.}~\bibnamefont
  {Kim}}, \bibinfo {author} {\bibfnamefont {Y.}~\bibnamefont {You}},\ and\
  \bibinfo {author} {\bibfnamefont {J.~H.}\ \bibnamefont {Han}},\ }\bibfield
  {title} {\bibinfo {title} {Noninvertible symmetry and topological holography
  for modulated spt in one dimension},\ }\href@noop {} {\bibfield  {journal}
  {\bibinfo  {journal} {SciPost Physics}\ }\textbf {\bibinfo {volume} {19}},\
  \bibinfo {pages} {110} (\bibinfo {year} {2025}{\natexlab{b}})}\BibitemShut
  {NoStop}%
\bibitem [{\citenamefont {Lu}\ \emph {et~al.}(2025)\citenamefont {Lu},
  \citenamefont {Liu}, \citenamefont {Gopalakrishnan},\ and\ \citenamefont
  {You}}]{lu2025holographic}%
  \BibitemOpen
  \bibfield  {author} {\bibinfo {author} {\bibfnamefont {T.-C.}\ \bibnamefont
  {Lu}}, \bibinfo {author} {\bibfnamefont {Y.-J.}\ \bibnamefont {Liu}},
  \bibinfo {author} {\bibfnamefont {S.}~\bibnamefont {Gopalakrishnan}},\ and\
  \bibinfo {author} {\bibfnamefont {Y.}~\bibnamefont {You}},\ }\bibfield
  {title} {\bibinfo {title} {Holographic duality between bulk topological order
  and boundary mixed-state order},\ }\href@noop {} {\bibfield  {journal}
  {\bibinfo  {journal} {arXiv preprint arXiv:2511.19597}\ } (\bibinfo {year}
  {2025})}\BibitemShut {NoStop}%
\bibitem [{\citenamefont {Brell}(2015)}]{Brell2015}%
  \BibitemOpen
  \bibfield  {author} {\bibinfo {author} {\bibfnamefont {C.~G.}\ \bibnamefont
  {Brell}},\ }\bibfield  {title} {\bibinfo {title} {Generalized cluster states
  based on finite groups},\ }\href
  {https://doi.org/10.1088/1367-2630/17/2/023029} {\bibfield  {journal}
  {\bibinfo  {journal} {New Journal of Physics}\ }\textbf {\bibinfo {volume}
  {17}},\ \bibinfo {pages} {023029} (\bibinfo {year} {2015})},\ \Eprint
  {https://arxiv.org/abs/1408.6237} {arXiv:1408.6237 [quant-ph]} \BibitemShut
  {NoStop}%
\bibitem [{\citenamefont {Kitaev}(2003)}]{Kitaev2003}%
  \BibitemOpen
  \bibfield  {author} {\bibinfo {author} {\bibfnamefont {A.~Y.}\ \bibnamefont
  {Kitaev}},\ }\bibfield  {title} {\bibinfo {title} {Fault-tolerant quantum
  computation by anyons},\ }\href
  {https://doi.org/10.1016/S0003-4916(02)00018-0} {\bibfield  {journal}
  {\bibinfo  {journal} {Annals of Physics}\ }\textbf {\bibinfo {volume}
  {303}},\ \bibinfo {pages} {2} (\bibinfo {year} {2003})},\ \Eprint
  {https://arxiv.org/abs/quant-ph/9707021} {arXiv:quant-ph/9707021}
  \BibitemShut {NoStop}%
\bibitem [{\citenamefont {Bombin}\ and\ \citenamefont
  {Martin-Delgado}(2008)}]{BombinMartinDelgado2008}%
  \BibitemOpen
  \bibfield  {author} {\bibinfo {author} {\bibfnamefont {H.}~\bibnamefont
  {Bombin}}\ and\ \bibinfo {author} {\bibfnamefont {M.~A.}\ \bibnamefont
  {Martin-Delgado}},\ }\bibfield  {title} {\bibinfo {title} {Family of
  non-abelian kitaev models on a lattice: Topological condensation and
  confinement},\ }\href {https://doi.org/10.1103/PhysRevB.78.115421} {\bibfield
   {journal} {\bibinfo  {journal} {Physical Review B}\ }\textbf {\bibinfo
  {volume} {78}},\ \bibinfo {pages} {115421} (\bibinfo {year} {2008})},\
  \Eprint {https://arxiv.org/abs/0712.0190} {arXiv:0712.0190} \BibitemShut
  {NoStop}%
\bibitem [{\citenamefont {Bombin}\ and\ \citenamefont
  {Martin-Delgado}(2011)}]{BombinMartinDelgado2011Nested}%
  \BibitemOpen
  \bibfield  {author} {\bibinfo {author} {\bibfnamefont {H.}~\bibnamefont
  {Bombin}}\ and\ \bibinfo {author} {\bibfnamefont {M.~A.}\ \bibnamefont
  {Martin-Delgado}},\ }\bibfield  {title} {\bibinfo {title} {Nested topological
  order},\ }\href {https://doi.org/10.1088/1367-2630/13/12/125001} {\bibfield
  {journal} {\bibinfo  {journal} {New Journal of Physics}\ }\textbf {\bibinfo
  {volume} {13}},\ \bibinfo {pages} {125001} (\bibinfo {year} {2011})},\
  \Eprint {https://arxiv.org/abs/0803.4299} {arXiv:0803.4299} \BibitemShut
  {NoStop}%
\bibitem [{\citenamefont {Coste}\ \emph {et~al.}(2000)\citenamefont {Coste},
  \citenamefont {Gannon},\ and\ \citenamefont
  {Ruelle}}]{CosteGannonRuelle2000}%
  \BibitemOpen
  \bibfield  {author} {\bibinfo {author} {\bibfnamefont {A.}~\bibnamefont
  {Coste}}, \bibinfo {author} {\bibfnamefont {T.}~\bibnamefont {Gannon}},\ and\
  \bibinfo {author} {\bibfnamefont {P.}~\bibnamefont {Ruelle}},\ }\bibfield
  {title} {\bibinfo {title} {Finite group modular data},\ }\href
  {https://doi.org/10.1016/S0550-3213(00)00285-6} {\bibfield  {journal}
  {\bibinfo  {journal} {Nuclear Physics B}\ }\textbf {\bibinfo {volume}
  {581}},\ \bibinfo {pages} {679} (\bibinfo {year} {2000})},\ \Eprint
  {https://arxiv.org/abs/hep-th/0001158} {arXiv:hep-th/0001158 [hep-th]}
  \BibitemShut {NoStop}%
\bibitem [{\citenamefont {Beigi}\ \emph {et~al.}(2011)\citenamefont {Beigi},
  \citenamefont {Shor},\ and\ \citenamefont {Whalen}}]{BeigiShorWhalen2011}%
  \BibitemOpen
  \bibfield  {author} {\bibinfo {author} {\bibfnamefont {S.}~\bibnamefont
  {Beigi}}, \bibinfo {author} {\bibfnamefont {P.~W.}\ \bibnamefont {Shor}},\
  and\ \bibinfo {author} {\bibfnamefont {D.}~\bibnamefont {Whalen}},\
  }\bibfield  {title} {\bibinfo {title} {The quantum double model with
  boundary: Condensations and symmetries},\ }\href
  {https://doi.org/10.1007/s00220-011-1294-x} {\bibfield  {journal} {\bibinfo
  {journal} {Communications in Mathematical Physics}\ }\textbf {\bibinfo
  {volume} {306}},\ \bibinfo {pages} {663} (\bibinfo {year} {2011})},\ \Eprint
  {https://arxiv.org/abs/1006.5479} {arXiv:1006.5479 [quant-ph]} \BibitemShut
  {NoStop}%
\bibitem [{\citenamefont {Kitaev}\ and\ \citenamefont
  {Kong}(2012)}]{KitaevKong2012}%
  \BibitemOpen
  \bibfield  {author} {\bibinfo {author} {\bibfnamefont {A.}~\bibnamefont
  {Kitaev}}\ and\ \bibinfo {author} {\bibfnamefont {L.}~\bibnamefont {Kong}},\
  }\bibfield  {title} {\bibinfo {title} {Models for gapped boundaries and
  domain walls},\ }\href {https://doi.org/10.1007/s00220-012-1500-5} {\bibfield
   {journal} {\bibinfo  {journal} {Communications in Mathematical Physics}\
  }\textbf {\bibinfo {volume} {313}},\ \bibinfo {pages} {351} (\bibinfo {year}
  {2012})},\ \Eprint {https://arxiv.org/abs/1104.5047} {arXiv:1104.5047
  [cond-mat.str-el]} \BibitemShut {NoStop}%
\bibitem [{\citenamefont {Huang}\ \emph {et~al.}(2026)\citenamefont {Huang},
  \citenamefont {Warman}, \citenamefont {Schafer-Nameki},\ and\ \citenamefont
  {Chen}}]{huang2026hybridlatticesurgerynonclifford}%
  \BibitemOpen
  \bibfield  {author} {\bibinfo {author} {\bibfnamefont {S.-J.}\ \bibnamefont
  {Huang}}, \bibinfo {author} {\bibfnamefont {A.}~\bibnamefont {Warman}},
  \bibinfo {author} {\bibfnamefont {S.}~\bibnamefont {Schafer-Nameki}},\ and\
  \bibinfo {author} {\bibfnamefont {Y.}~\bibnamefont {Chen}},\ }\href
  {https://arxiv.org/abs/2510.20890} {\bibinfo {title} {Hybrid lattice surgery:
  Non-clifford gates via non-abelian surface codes}} (\bibinfo {year} {2026}),\
  \Eprint {https://arxiv.org/abs/2510.20890} {arXiv:2510.20890 [quant-ph]}
  \BibitemShut {NoStop}%
\bibitem [{\citenamefont {Manjunath}\ \emph {et~al.}(2026)\citenamefont
  {Manjunath}, \citenamefont {Mattei}, \citenamefont {Tiwari},\ and\
  \citenamefont {Ellison}}]{Ellison_2026}%
  \BibitemOpen
  \bibfield  {author} {\bibinfo {author} {\bibfnamefont {N.}~\bibnamefont
  {Manjunath}}, \bibinfo {author} {\bibfnamefont {V.}~\bibnamefont {Mattei}},
  \bibinfo {author} {\bibfnamefont {A.}~\bibnamefont {Tiwari}},\ and\ \bibinfo
  {author} {\bibfnamefont {T.~D.}\ \bibnamefont {Ellison}},\ }\href
  {https://doi.org/10.48550/arXiv.2603.05502} {\bibinfo {title} {Universal
  quantum computation with group surface codes}} (\bibinfo {year} {2026}),\
  \Eprint {https://arxiv.org/abs/2603.05502} {arXiv:2603.05502 [quant-ph]}
  \BibitemShut {NoStop}%
\bibitem [{\citenamefont {Zhang}\ \emph
  {et~al.}(2025{\natexlab{b}})\citenamefont {Zhang}, \citenamefont {Xu},
  \citenamefont {Zhang}, \citenamefont {Xu}, \citenamefont {Bi},\ and\
  \citenamefont {Luo}}]{ZhangXuZhangXuBiLuo2025}%
  \BibitemOpen
  \bibfield  {author} {\bibinfo {author} {\bibfnamefont {C.}~\bibnamefont
  {Zhang}}, \bibinfo {author} {\bibfnamefont {Y.}~\bibnamefont {Xu}}, \bibinfo
  {author} {\bibfnamefont {J.-H.}\ \bibnamefont {Zhang}}, \bibinfo {author}
  {\bibfnamefont {C.}~\bibnamefont {Xu}}, \bibinfo {author} {\bibfnamefont
  {Z.}~\bibnamefont {Bi}},\ and\ \bibinfo {author} {\bibfnamefont {Z.-X.}\
  \bibnamefont {Luo}},\ }\bibfield  {title} {\bibinfo {title} {Strong-to-weak
  spontaneous breaking of 1-form symmetry and intrinsically mixed topological
  order},\ }\href {https://doi.org/10.1103/PhysRevB.111.115137} {\bibfield
  {journal} {\bibinfo  {journal} {Physical Review B}\ }\textbf {\bibinfo
  {volume} {111}},\ \bibinfo {pages} {115137} (\bibinfo {year}
  {2025}{\natexlab{b}})},\ \Eprint {https://arxiv.org/abs/2409.17530}
  {arXiv:2409.17530 [quant-ph]} \BibitemShut {NoStop}%
\bibitem [{\citenamefont {Sang}\ \emph {et~al.}(2025)\citenamefont {Sang},
  \citenamefont {Lessa}, \citenamefont {Mong}, \citenamefont {Grover},
  \citenamefont {Wang},\ and\ \citenamefont
  {Hsieh}}]{SangLessaMongGroverWangHsieh2025}%
  \BibitemOpen
  \bibfield  {author} {\bibinfo {author} {\bibfnamefont {S.}~\bibnamefont
  {Sang}}, \bibinfo {author} {\bibfnamefont {L.~A.}\ \bibnamefont {Lessa}},
  \bibinfo {author} {\bibfnamefont {R.~S.~K.}\ \bibnamefont {Mong}}, \bibinfo
  {author} {\bibfnamefont {T.}~\bibnamefont {Grover}}, \bibinfo {author}
  {\bibfnamefont {C.}~\bibnamefont {Wang}},\ and\ \bibinfo {author}
  {\bibfnamefont {T.~H.}\ \bibnamefont {Hsieh}},\ }\href
  {https://doi.org/10.48550/arXiv.2507.02292} {\bibinfo {title} {Mixed-state
  phases from local reversibility}} (\bibinfo {year} {2025}),\ \Eprint
  {https://arxiv.org/abs/2507.02292} {arXiv:2507.02292 [quant-ph]} \BibitemShut
  {NoStop}%
\bibitem [{\citenamefont {Song}\ and\ \citenamefont
  {Zhang}(2025)}]{SongZhang2025HigherFormSWSSB}%
  \BibitemOpen
  \bibfield  {author} {\bibinfo {author} {\bibfnamefont {Z.}~\bibnamefont
  {Song}}\ and\ \bibinfo {author} {\bibfnamefont {J.-H.}\ \bibnamefont
  {Zhang}},\ }\bibfield  {title} {\bibinfo {title} {Strong-to-weak spontaneous
  symmetry breaking of higher-form non-invertible symmetries in {Kitaev}'s
  quantum double model},\ }\bibfield  {journal} {\bibinfo  {journal} {arXiv
  preprint}\ }\href {https://doi.org/10.48550/arXiv.2509.24179}
  {10.48550/arXiv.2509.24179} (\bibinfo {year} {2025}),\ \Eprint
  {https://arxiv.org/abs/2509.24179} {arXiv:2509.24179 [quant-ph]} \BibitemShut
  {NoStop}%
\end{thebibliography}%
\end{document}